\documentclass[11pt]{article}

\usepackage[margin=1in]{geometry}
\usepackage{amsmath,amssymb,amsthm,mathtools,bm}
\usepackage{booktabs,array,longtable,multirow,tabularx}
\usepackage{caption}
\usepackage{graphicx}
\usepackage{enumitem}
\usepackage{algorithm}
\usepackage{algpseudocode}
\usepackage[authoryear,round]{natbib}
\usepackage{xcolor}
\usepackage{tikz}
\usetikzlibrary{positioning,arrows.meta}
\usepackage{microtype}
\usepackage{setspace}
\usepackage{hyperref}
\usepackage[nameinlink,noabbrev]{cleveref}

\makeatletter
\providecommand{\theHALG@line}{}
\renewcommand{\theHALG@line}{\thealgorithm.\arabic{ALG@line}}
\makeatother

\hypersetup{
  colorlinks=true,
  linkcolor=blue!55!black,
  citecolor=blue!55!black,
  urlcolor=blue!55!black
}
\newtheorem{assumption}{Assumption}
\newtheorem{theorem}{Theorem}
\newtheorem{proposition}{Proposition}
\newtheorem{corollary}{Corollary}
\newtheorem{lemma}{Lemma}
\crefname{assumption}{Assumption}{Assumptions}
\Crefname{assumption}{Assumption}{Assumptions}
\theoremstyle{remark}
\newtheorem{remark}{Remark}

\providecommand{\argmax}{\operatorname*{arg\,max}}

\providecommand{\Var}{\operatorname{Var}}

\newcommand{\E}{\mathbb{E}}

\newcommand{\R}{\mathbb{R}}
\newcommand{\N}{\mathbb{N}}
\newcommand{\cF}{\mathcal{F}}

\newcommand{\ThetaSet}{\Theta}
\newcommand{\ind}{\mathbf{1}}
\newcommand{\trans}{\mathsf{T}}
\newcommand{\stackhead}[1]{\begin{tabular}[b]{@{}c@{}}#1\end{tabular}}

\newif\ifblind
\ifdefined\BLIND\blindtrue\else\blindfalse\fi

\title{Inference at a Computational Budget for Integrated Likelihood Models}
\ifblind
\author{}
\else
\author{Eduardo Fonseca Mendes\thanks{S\~ao Paulo School of Business Administration (FGV EAESP), Getulio Vargas Foundation, S\~ao Paulo, Brazil. Email: \texttt{eduardo.mendes@fgv.br}.}}
\fi
\date{14 December 2026}

\begin{document}
\ifblind\doublespacing\else\onehalfspacing\fi
\maketitle

\begin{abstract}
We develop inference for maximum likelihood estimates of latent-variable models computed by stochastic gradient algorithms with simulated scores. These algorithms use a small batch of observations per iteration, at a cost free of the sample size $N$, and stop at a fixed budget, often with approximate draws of the latent variables. Hence, the estimate carries a computational error that conventional standard errors ignore. Existing results assume fresh data at each iteration, exact draws or a negligible computational error. We show that the sampling and computational errors are jointly Gaussian for every number of passes over the data, and that an approximate sampler adds a bias that no variance estimate reveals. Moreover, we estimate the covariance after the run, at a cost independent of $N$ and for any averaging window, and correct the sampler bias with coupled Markov chains. A simulation study with up to $10^6$ observations shows that our intervals keep their nominal level down to a tenth of a pass, whereas conventional intervals cover $28\%$ to $36\%$, and that the bias correction restores it from four transitions of the sampler. Finally, in an item factor model with $592{,}359$ respondents, conventional standard errors are up to three times too small.

\end{abstract}

\section{Introduction}
\label{sec:introduction}

Latent variables model unobserved heterogeneity, measurement error and incomplete data. Generalized linear mixed models use random effects for clustered and longitudinal data \citep{boothhobert1999}, and item response, factor and latent class models measure traits or assign classes from categorical answers \citep{samejima1969,lindsayclogggrego1991,cai2010}. In discrete choice, treatment and selection models, latent variables capture heterogeneous preferences and responses \citep{mcfaddentrain2000,aakviketal2005,debtrivedi2006}. In missing-data problems, they are the unobserved part of the data \citep{rubin1976,dempsterlairdrubin1977,ibrahimetal2005}. These models are now fitted to very large data sets with many latent variables, where the estimate comes from an algorithm stopped at a computational budget. In practice, the estimate is then reported with conventional standard errors, as if the computation had reached the maximum likelihood estimator, and these standard errors can be far too small.

Let $Y_1,\ldots,Y_N$ be independent observations (or clusters) and let observation $i$ carry a latent variable $Z_i$ with complete-data density $f_\theta(y,z)$, $\theta\in\ThetaSet\subset\R^d$. The integrated density, the normalized integrated log likelihood and the integrated maximum likelihood estimator (MLE) are
$$
p_\theta(y)=\int f_\theta(y,z)\,\mathrm dz,
\qquad
\ell_N(\theta)=\frac1N\sum_{i=1}^N\log p_\theta(Y_i),
\qquad
\widehat\theta_N\in\argmax_{\theta\in\ThetaSet}\ell_N(\theta).
$$
This integral is rarely available in closed form, and beyond a few latent dimensions quadrature becomes infeasible. 
The MLE is therefore approximated by simulation: simulated maximum likelihood and the method of simulated moments \citep{lee1995,gourierouxmonfort1996,train2009}, Monte Carlo expectation-maximization (EM) and Monte Carlo maximum likelihood \citep{weitanner1990,boothhobert1999,geyer1994,sunggeyer2007}, and stochastic approximation with simulated latent data \citep{delyonetal1999,cai2010}. Each iteration of these methods visits all $N$ observations and approximates an integral for each of them, so its cost grows linearly with $N$. This cost is prohibitive with the very large data sets and several latent variables per observation of modern practice. 

Stochastic gradient descent (SGD) \citep{robbinsmonro1951,nemirovskietal2009} estimates the gradient from a random subsample at a cost per iteration free of $N$, and averaging its iterates (averaged SGD) attains the optimal asymptotic covariance \citep{ruppert1988,polyakjuditsky1992}. With $s_i(\theta,z)=\nabla_\theta\log f_\theta(Y_i,z)$ the complete-data score and $\pi_{\theta,i}(\mathrm dz)=f_\theta(Y_i,z)\,p_\theta(Y_i)^{-1}\mathrm dz$ the conditional law of $Z_i$ given $Y_i$, Fisher's identity \citep[see, e.g.,][]{louis1982} gives
$$
g_i(\theta)=\nabla_\theta\log p_\theta(Y_i)=\int s_i(\theta,z)\,\pi_{\theta,i}(\mathrm dz) = \E_{\pi_{\theta,i}}\{s_i(\theta,Z)\}.
$$
A draw from $\pi_{\theta,i}$ thus gives an unbiased score without evaluating $p_\theta(Y_i)$ \citep{hajivassilioumcfadden1998}. 

The algorithm we propose combines Fisher's identity with mini-batching. At each iteration it draws a batch of $m_N$ observations without replacement, simulates their latent variables at the current parameter value, and moves the parameter along the average of their complete-data scores. It reports the average $\bar\theta_N$ of the last $L_N$ iterates. The budget of a run is the number $m_NL_N$ of observations processed in the averaging window or, relative to the sample size, the number of passes over the data, $\kappa_N=m_NL_N/N$. Exact draws from $\pi_{\theta,i}$, by rejection for example, become impractical as the dimension of $Z_i$ grows \citep[][Section~29.3]{mackay2003}, so the algorithm allows for approximate samplers, such as Markov chain Monte Carlo (MCMC), whose draws bias the score.

In large estimation problems, with a finite computational budget, the recursion stops before reaching $\widehat\theta_N$, so the reported estimate carries two errors:
$$
\bar\theta_N-\theta_*=\underbrace{(\widehat\theta_N-\theta_*)}_{\text{sampling error}}+\underbrace{(\bar\theta_N-\widehat\theta_N)}_{\text{computational error}},
$$
where $\theta_*=\argmax_\theta\E\log p_\theta(Y_1)$ is the pseudo-true value. We do not assume correct specification \citep{white1982}. With $J_*=-\E\{\nabla_\theta g_1(\theta_*)\}$ and $\Omega_*=\E\{g_1(\theta_*)g_1(\theta_*)^{\trans}\}$, the sampling error has asymptotic covariance $V_S/N$, $V_S=J_*^{-1}\Omega_*J_*^{-1}$. Conventional standard errors account for this error only. With exact draws and a scalar parameter, the computational error has asymptotic variance $V_C/(m_NL_N)$ (\Cref{thm:main-distribution}), which is $V_C/(\kappa_NV_S)$ times the sampling variance. In a Gaussian random-intercept model with $Y_i\in\R^4$, latent variance $1/4$, one exact draw per observation and batches that are a vanishing fraction of the sample, $V_C=2V_S$ (Appendix~\ref{subsec:sup-fisher}), and if $\kappa_N\to\kappa$ the nominal $95\%$ interval covers about $33\%$ of the time at $\kappa=0.1$ and $74\%$ after one pass. The problem grows with the data: at a fixed number of observations processed, $\kappa_N$ falls as $N$ grows, so the computational error dominates in the large samples for which the algorithm is used.

We develop inference valid at the budget actually spent and for the sampler actually used, which we call \emph{budget-indexed inference}: from one run and a post-run step whose cost grows more slowly than $N$, we construct confidence sets $C_N$ with $\Pr(\theta_*\in C_N)\to1-\zeta$ for every behavior of $\kappa_N$ and every length of the averaging window. In the terminology of \citet{kristensensalanie2017}, who adjust the bias and standard errors of approximate estimators such as simulated maximum likelihood, $\bar\theta_N$ is an approximate estimator of $\widehat\theta_N$ whose error has a variance and, with approximate draws, a bias, the \emph{sampler bias}, which no widening of the interval corrects.

Our contributions are threefold. First, we show that the sampling and computational errors converge jointly to a Gaussian limit for every behavior of $\kappa_N$ (\Cref{thm:main-distribution}). Setting $\bar\nu_N$ as the score bias ($\bar\nu_N=0$ for exact draws),
$$
\Sigma_N^{-1/2}\bigl(\bar\theta_N-\theta_*-J_*^{-1}\bar\nu_N\bigr)\Rightarrow\mathcal N(0,I_d),
\qquad
\Sigma_N=\frac{V_S}{N}+\frac{V_C}{m_NL_N}.
$$
For exact draws, conventional inference is the limit $\kappa_N\to\infty$, and the example above is the case $\kappa_N\to\kappa$. The theory covers approximate samplers whose score bias is at most of the order of the standard error, $\min(N,m_NL_N)^{-1/2}$. For geometrically ergodic MCMC samplers, a number of transitions logarithmic in the budget suffices (\Cref{prop:main-mcmc}). Second, after the run, we estimate the covariance from a fixed subsample, at a cost that does not grow with $N$, in a finite-recursion form that remains valid for any length of the averaging window (\Cref{thm:main-feasible}). Finally, we estimate the sampler bias $J_*^{-1}\bar\nu_N$ from coupled Markov chains \citep{glynnrhee2014,jacob2020}, without an exact sampler or the mixing rate, and, when the bias varies slowly with $\theta$, we subtract it to restore the nominal level (\Cref{thm:main-feasible}).

\Cref{sec:method} introduces the estimator, \Cref{sec:main-results} gives its asymptotic theory and \Cref{sec:inference} the inference after the run. In \Cref{sec:mc}, we simulate a panel mixed logit with up to $10^6$ observations. Our intervals keep their nominal level, whereas conventional intervals cover $28\%$ to $36\%$ of the time at a tenth of a pass. In a random-intercept model, the bias correction works from four transitions. In \Cref{sec:application}, we fit an item factor model with seven latent variables per person to $592{,}359$ respondents of the International Personality Item Pool (IPIP) \citep{goldberg1992}. Conventional standard errors are up to $3.2$ times too small. \Cref{sec:conclusion} concludes. The appendices contain the proofs, the notation and additional designs.

\paragraph{Related work.} Inference that accounts for a computational budget has received less attention than the computation itself. For averaged SGD, \citet{chenetal2020} introduced plug-in and batch-means estimators of the covariance of the averaged iterate, \citet{zhuchenwu2023} proposed a fully online version, and \citet{leeliaoseoshin2022} avoided estimating the covariance by random scaling. These methods were developed for a stream of fresh observations and a fixed population target. \citet{chenetal2026slim} instead studied repeated passes over a fixed sample in nonlinear moment models and obtained a joint limit of the sampling and computational errors, without latent simulation. \citet{forneron2024} uses the resampled iterates of a Newton-type recursion as bootstrap draws, so their randomness reproduces the sampling uncertainty, whereas here it is an additional error.

For likelihoods with latent variables, simulated maximum likelihood needs a number of draws per observation that grows with the sample size \citep{lee1995}, whereas the method of simulated scores of \citet{hajivassilioumcfadden1998}, the origin of the stochastic score used here, is unbiased for a fixed number of draws. Stochastic approximation with simulated latent data \citep{gukong1998,delyonetal1999,kuhnlavielle2004,cai2010} establishes convergence, but its inference does not account for the computational error. Two concurrent working papers share with ours the lineage of the method of simulated scores and the averaging of iterates. \citet{leeliaoseoshin2026sauss} average mini-batch iterates driven by simulated scores from exact draws, and their intervals account for the algorithmic variance, as ours do. \citet{frazierloaizamayanibbering2026sega} use full-sample gradient ascent, at a cost per iteration that grows with $N$, and run it until the computational error is negligible. We allow for approximate draws, which high-dimensional latent variables require in practice, and we estimate and correct the bias they add.

\section{Estimation at a given budget}
\label{sec:method}

We first describe the algorithm and its sampler, and then the mean and covariance of its stochastic score. The algorithm is a stochastic version of gradient ascent on $\ell_N$, which moves along the full-sample score $h_N(\theta)=\nabla_\theta\ell_N(\theta)=N^{-1}\sum_{i=1}^Ng_i(\theta)$. We replace $h_N$ by an average over a batch of observations, and each $g_i$ by complete-data scores at simulated latent draws. 

\subsection{The algorithm and its sampler}
\label{subsec:estimator}
The algorithm proceeds as follows. At iteration $k+1$, draw a batch $\mathcal B_{k+1}$ of $m_N$ observations uniformly without replacement. For each $i\in\mathcal B_{k+1}$, draw $r_z$ latent variables from a \emph{conditional sampler} $\mathcal Q_{k+1,i}(\theta_k,\cdot)$, which may depend on the past, and average their complete-data scores into a simulated score of $g_i(\theta_k)$,
\begin{equation}
\widehat s_{k+1,i}(\theta)=\frac1{r_z}\sum_{\ell=1}^{r_z}s_i(\theta,Z_{i\ell,k+1}),
\qquad
Z_{i1,k+1},\ldots,Z_{ir_z,k+1}\sim\mathcal Q_{k+1,i}(\theta,\cdot)\ \text{independently}.
\label{eq:main-draw-score}
\end{equation}
The draws are exact when $\mathcal Q_{k+1,i}(\theta,\cdot)=\pi_{\theta,i}$. They are approximate when, for instance, the sampler runs $c$ transitions of a Markov kernel $\mathcal K_{\theta,i}$ with invariant law $\pi_{\theta,i}$ from a state $z^{(0)}_{k+1,i}$, so that $\mathcal Q_{k+1,i}(\theta,\cdot)=\mathcal K^c_{\theta,i}(z^{(0)}_{k+1,i},\cdot)$. The stochastic score and the recursion, started at a pilot estimator $\widetilde\theta_N$, are
\begin{align}
H_{k+1}(\theta)
&=\frac1{m_N}\sum_{i\in\mathcal B_{k+1}}\widehat s_{k+1,i}(\theta),
\label{eq:main-stochastic-score}\\
\theta_{k+1}
&=\Pi_{\mathcal T_N}\{\theta_k+\gamma_{k+1}H_{k+1}(\theta_k)\},
\qquad\theta_0=\widetilde\theta_N,
\label{eq:main-recursion}
\end{align}
with steps $\gamma_k=\gamma_0(k+k_0)^{-\alpha}$, $\alpha\in(1/2,1)$. The pilot is computed before the run, for instance by a short warm-up of the recursion itself, from a subsample or from an approximation to $\ell_N$. The projection onto the trust region $\mathcal T_N=\overline B(\widetilde\theta_N,r)\cap\ThetaSet$, with $B$ and $\overline B$ the open and closed balls, keeps the iterates near the maximizer that the pilot selects (\Cref{ass:main-pilot}), and is well defined because $\ThetaSet$ is closed and convex. After $K_N$ iterations with burn-in $b_N$, the estimator, summarized in \Cref{alg:main-dssml}, is the Polyak--Ruppert average over the averaging window,
\begin{equation}
\bar\theta_N=\frac1{L_N}\sum_{k=a_N}^{K_N}\theta_k,
\qquad a_N=b_N+1,\qquad L_N=K_N-b_N .
\label{eq:main-pr-average}
\end{equation}
In the panel mixed logit of \Cref{sec:mc} and in the application, we also multiply the stochastic score by a matrix $P\succ0$ fixed before the run, the inverse of a pilot estimate of the information. This preconditioner leaves the limits below unchanged and enters only the finite-recursion covariance of \Cref{sec:inference} (Remark~\ref{rem:sup-preconditioner}).

\begin{algorithm}[t]
\caption{Budgeted stochastic integrated-score estimation}
\label{alg:main-dssml}
\begin{algorithmic}[1]
\Require Data $Y_{1:N}$; pilot $\widetilde\theta_N$; radius $r$; batch size $m_N$;
conditional sampler (exact, or $c$ Markov transitions) with $r_z$ draws per observation; steps $\{\gamma_k\}$; iterations $K_N$; burn-in $b_N$.
\State Set $\mathcal T_N=\overline B(\widetilde\theta_N,r)\cap\ThetaSet$ and $\theta_0=\widetilde\theta_N$.
\For{$k=0,\ldots,K_N-1$}
  \State Draw $\mathcal B_{k+1}$ uniformly without replacement, $|\mathcal B_{k+1}|=m_N$.
  \For{$i\in\mathcal B_{k+1}$}
    \State Draw $Z_{i1,k+1},\ldots,Z_{ir_z,k+1}$ independently from $\mathcal Q_{k+1,i}(\theta_k,\cdot)$ and set $\widehat s_{k+1,i}(\theta_k)=r_z^{-1}\sum_{\ell=1}^{r_z}s_i(\theta_k,Z_{i\ell,k+1})$.
  \EndFor
  \State Set $H_{k+1}(\theta_k)=m_N^{-1}\sum_{i\in\mathcal B_{k+1}}\widehat s_{k+1,i}(\theta_k)$.
  \State Update $\theta_{k+1}=\Pi_{\mathcal T_N}\{\theta_k+\gamma_{k+1}H_{k+1}(\theta_k)\}$.
\EndFor
\State Return $\bar\theta_N=L_N^{-1}\sum_{k=a_N}^{K_N}\theta_k$, with $a_N=b_N+1$ and $L_N=K_N-b_N$.
\end{algorithmic}
\end{algorithm}

\subsection{Mean and covariance of the stochastic score}
\label{sec:uncertainty}
The theory rests on two exact properties of the stochastic score without further assumptions: its conditional mean is the integrated score plus a score bias, and its conditional covariance splits into batch-selection and simulation variation.

Let $\cF_k$ be the $\sigma$-field generated by the data, the pilot, and the batches and latent draws of the first $k$ iterations. The sampler's mean score and conditional covariance are
\begin{align*}
g^{\mathcal Q}_{k+1,i}(\theta)&=\E\{\widehat s_{k+1,i}(\theta)\mid\cF_k\}=\int s_i(\theta,z)\,\mathcal Q_{k+1,i}(\theta,\mathrm dz),\\
V^{\mathcal Q}_{k+1,i}(\theta)&=\operatorname{Var}\{\widehat s_{k+1,i}(\theta)\mid\cF_k\}=\frac1{r_z}\operatorname{Var}_{\mathcal Q_{k+1,i}(\theta,\cdot)}\{s_i(\theta,Z)\},
\end{align*}
and the score bias is $\nu_{k+1}(\theta)=N^{-1}\sum_{i=1}^N\{g^{\mathcal Q}_{k+1,i}(\theta)-g_i(\theta)\}$.

Sampling the batch without replacement and the draws independently across observations then gives, for every $\theta$ and $k$,
\begin{equation}
\begin{aligned}
&\E\{H_{k+1}(\theta)\mid\cF_k\}=h_N(\theta)+\nu_{k+1}(\theta),
\qquad
\operatorname{Var}\{H_{k+1}(\theta)\mid\cF_k\}=\frac1{m_N}\Gamma_{N,k+1}(\theta),\\
&\Gamma_{N,k+1}(\theta)=\Bigl(1-\frac{m_N}{N}\Bigr)S^{\mathcal Q}_{N,k+1}(\theta)+\overline V^{\mathcal Q}_{N,k+1}(\theta),
\end{aligned}
\label{eq:main-score-moments}
\end{equation}
where $S^{\mathcal Q}_{N,k+1}$ is the finite-population covariance (dividing by $N-1$) of the mean scores $g^{\mathcal Q}_{k+1,i}$, $i=1,\ldots,N$, around their average $h_N+\nu_{k+1}$, and $\overline V^{\mathcal Q}_{N,k+1}=N^{-1}\sum_{i=1}^NV^{\mathcal Q}_{k+1,i}$. The first term of $\Gamma_{N,k+1}$ is batch-selection variation and the second, uncorrelated with it, is simulation variation. The \emph{innovation} of update $k+1$ is the centered stochastic score $\xi_{k+1}=H_{k+1}(\theta_k)-h_N(\theta_k)-\nu_{k+1}(\theta_k)$, so that the recursion moves along the integrated score, plus the score bias, plus a martingale difference.

For exact draws, Fisher's identity gives $g^{\mathcal Q}_{k+1,i}=g_i$, $\nu_{k+1}=0$ and $V^{\mathcal Q}_{k+1,i}=V_i/r_z$, with $V_i(\theta)=\operatorname{Var}_{\pi_{\theta,i}}\{s_i(\theta,Z)\}$, so that $\Gamma_{N,k+1}$ reduces to $\Gamma_N=(1-m_N/N)S_N+r_z^{-1}\overline V_N$, where $S_N$ is the finite-population covariance of the scores $g_i$ of the observations and $\overline V_N=N^{-1}\sum_{i=1}^NV_i$.

\section{Asymptotic theory}
\label{sec:main-results}

This section derives the distribution of the estimator $\bar\theta_N$. All limits are taken as $N\to\infty$, and $C$ denotes constants that do not depend on $N$.

\subsection{Assumptions}
\label{subsec:main-assumption-discussion}

The assumptions describe the integrated likelihood near its maximizer, the starting point of the recursion, the step schedule, the moments of the stochastic score and the bias of the sampler. In Appendix~\ref{app:sup-verification}, we give primitive conditions that imply the assumptions and verify them for the logit random-effects models of \Cref{sec:mc}. 

\begin{assumption}[Sampling and local geometry]
\label{ass:main-geometry}
(a) $\widehat\theta_N\to_p\theta_*$, where $\theta_*$ is an interior point of $\ThetaSet$, and $\sqrt N(\widehat\theta_N-\theta_*)\Rightarrow\mathcal N(0,V_S)$ with $V_S=J_*^{-1}\Omega_*J_*^{-1}$, $J_*\succ0$, $\Omega_*\succ0$. (b) There are fixed $r_*,\lambda_*,\lambda^*,C_h>0$ with $C_hr_*\le\lambda_*/2$ such that, with probability tending to one, $B(\widehat\theta_N,r_*)\subset\operatorname{int}\ThetaSet$, the sample observed information $J_N=-\nabla h_N(\widehat\theta_N)$ satisfies $\lambda_*I\preceq J_N\preceq\lambda^*I$, $J_N\to_pJ_*$, and
$$
\|h_N(\theta)+J_N(\theta-\widehat\theta_N)\|\le C_h\|\theta-\widehat\theta_N\|^2
\qquad\text{for all }\theta\in B(\widehat\theta_N,r_*).
$$
\end{assumption}

Part (a) is the regularity of an extremum estimator \citep{white1982,neweymcfadden1994}. Part (b) says that $\ell_N$ is strongly concave near $\widehat\theta_N$ and that the score is linear up to a quadratic remainder. It holds with probability tending to one when the Hessian of $\log p_\theta$ is Lipschitz near $\theta_*$ with an integrable constant. This is the local linearization of averaged stochastic gradient descent \citep{polyakjuditsky1992,chenetal2020}, required uniformly in $N$ because the objective is the sample likelihood, whose maximizer moves with $N$. The condition $C_hr_*\le\lambda_*/2$ turns local strong concavity into a one-step contraction.

\begin{assumption}[Pilot and trust region]
\label{ass:main-pilot}
There are fixed $0<r_0<r$ with $r_0+r<r_*$ such that $\Pr\{\|\widetilde\theta_N-\widehat\theta_N\|\le r_0\}\to1$.
\end{assumption}

The pilot must put the trust region inside the basin of \Cref{ass:main-geometry}(b), and the projection then keeps every iterate there, so the limits below are unconditional. Unlike the start of a one-step estimator \citep[Section~5.7]{vandervaart1998}, the pilot need not be consistent: the recursion contracts from any point of the basin, at the cost of the burn-in. It must, however, select the maximizer, since latent-variable likelihoods typically have several stationary points, as factor models do through sign and rotation indeterminacies (\Cref{sec:application}). Global conditions such as a Lyapunov function \citep[Theorem~2]{polyakjuditsky1992}, a separation condition \citep{chenetal2026slim} or strong concavity \citep{frazierloaizamayanibbering2026sega} allow any start but exclude such likelihoods, and limit theorems on the event of convergence \citep{fort2015,dereichkassing2023} hold conditionally on an event whose probability cannot be estimated from one run.

\begin{assumption}[Schedule]
\label{ass:main-schedule}
$\gamma_k=\gamma_0(k+k_0)^{-\alpha}$ with $\alpha\in(1/2,1)$ and $\gamma_1\lambda^*\le1$; $m_N\le N$; $K_N\to\infty$; $b_N/K_N\to\bar b\in(0,1)$; and the contraction accumulated during burn-in is large relative to the logarithm of the sample size, $\log N/K_N^{1-\alpha}\to0$.
\end{assumption}

The range of $\alpha$ is that of \citet{polyakjuditsky1992}, and the burn-in fraction keeps the initial transient out of the window. The burn-in condition $\log N/K_N^{1-\alpha}\to0$ is new, and it is the price of \Cref{ass:main-pilot}. Classical results fix the starting point. Here the pilot error is of order one for a pilot from an approximation to $\ell_N$, and of order $n_0^{-1/2}$ for one from a subsample of $n_0$ observations. This error must be forgotten on the scale $N^{-1/2}$. The linearized recursion multiplies it by $\prod_{\ell\le k}(I-\gamma_\ell J_N)$, whose norm is at most $\exp(-B)$ in the window, where $B=\lambda_{\min}(J_N)\sum_{j\le a_N}\gamma_j$ is the number of log units of the initial error that the burn-in removes. An error $\delta$ is forgotten once $B\ge\log(\sqrt N\delta)$, which grows with $N$ unless $n_0\propto N$. Since $B\asymp K_N^{1-\alpha}$, this condition makes $\exp(-B)$ smaller than every power of $N$.

\begin{assumption}[Scores and sampler]
\label{ass:main-scores}
Given the past and the batch, the simulated scores are independent across observations. The sampler may depend on the past, but the bound in (a) must then be measurable with respect to the data and the pilot.
\begin{enumerate}[label=(\alph*)]
\item (Moments.) For some $q\ge4$,
$$
\sup_{k\le K_N}\frac1N\sum_{i=1}^N\sup_{\theta\in B(\widehat\theta_N,r_*)}
\Bigl[\|g^{\mathcal Q}_{k,i}(\theta)\|^q+\E\bigl\{\|\widehat s_{k,i}(\theta)-g^{\mathcal Q}_{k,i}(\theta)\|^q\bigm|\cF_{k-1}\bigr\}\Bigr]=O_p(1).
$$
\item (Covariance.) $\Gamma_{N,k}(\theta)$ is stochastically equicontinuous at $\widehat\theta_N$ uniformly in $k$, that is
$$
\sup_k\sup_{\|\theta-\widehat\theta_N\|\le r_N}\|\Gamma_{N,k}(\theta)-\Gamma_{N,k}(\widehat\theta_N)\|\to_p0
\qquad\text{for every }r_N\downarrow0,
$$
and $L_N^{-1}\sum_{k=a_N}^{K_N}\Gamma_{N,k+1}(\widehat\theta_N)\to_p\Gamma$ for a nonrandom matrix $\Gamma\succ0$.
\end{enumerate}
\end{assumption}

For exact draws, (a) reads with $g_i$ and $V_i/r_z$ in place of $g^{\mathcal Q}_{k,i}$ and $V^{\mathcal Q}_{k,i}$, and $\Gamma$ in (b) is the limit of $\Gamma_N(\widehat\theta_N)$. Part (a) asks for the fourth moments usual for averaged stochastic gradient iterates \citep{chenetal2020}, uniformly near $\widehat\theta_N$. For the draw-based score it suffices to bound a single draw. Part (b) is the continuity of the noise covariance in \citet{polyakjuditsky1992}. For exact draws, $\Gamma=(1-\varpi)\Omega_*+r_z^{-1}\mathcal I_{\rm mis}$ when $m_N/N\to\varpi$, by \eqref{eq:main-score-moments}, where $\mathcal I_{\rm mis}=\E\{V_1(\theta_*)\}$ is the missing information.

\begin{assumption}[Score bias]
\label{ass:main-bias}
\begin{enumerate}[label=(\alph*)]
\item (Envelope.) There is a deterministic $\varepsilon_N\ge0$, $\varepsilon_N\to0$, with $\sup_{k\le K_N}\sup_{\theta\in\mathcal T_N}\|\nu_k(\theta)\|\le\varepsilon_N$ almost surely and $K_N\varepsilon_N^q\to0$, with $q$ as in \Cref{ass:main-scores}(a).
\item (Continuity.) The sampler does not change with $k$ and is a function of $\theta$, measurable with respect to the data and the pilot, so that $\nu_k=\nu$. There is a deterministic $\mathrm{Lip}_N\to0$ such that, with probability tending to one, $\|\nu(\theta)-\nu(\theta')\|\le\mathrm{Lip}_N\|\theta-\theta'\|$ for all $\theta,\theta'\in\mathcal T_N$.
\end{enumerate}
\end{assumption}

\Cref{ass:main-bias} allows the stochastic score to be biased, which separates our setting from unbiased stochastic gradients. Exact draws satisfy it with $\varepsilon_N=\mathrm{Lip}_N=0$. Part (a) is the analogue for the score of the bias of the approximator in \citet{kristensensalanie2017}. Its envelope is uniform over the trust region and the run, and deterministic, so it does not depend on the computational randomness. It asks only that the bias vanish, and the limit theorem adds a rate. If $\sqrt{\min(N,m_NL_N)}\,\varepsilon_N=O(1)$, the sampler bias is at most of the order of the standard error and centers the limit (\Cref{thm:main-distribution}). If the rate is $o(1)$, the bias is negligible. The condition $K_N\varepsilon_N^q\to0$ bounds the largest error of the iterates, which keeps the projection inactive (\Cref{lem:sup-maximal}). For restarted Markov chains, $\varepsilon_N$ decays geometrically in the number of transitions (\Cref{prop:main-mcmc}). We use part (b) only after the run, to estimate and subtract the sampler bias (\Cref{subsec:main-mcmc}). The limit is centered at the average bias along the trajectory, whereas the estimate of \Cref{subsec:main-mcmc} evaluates the bias at $\bar\theta_N$, and part (b) makes the two close.

\subsection{The limit distribution}
\label{subsec:main-limit}

We prove all claims of this section in Appendix~\ref{app:sup-main-proofs}. The theorem rests on a Polyak--Juditsky-type expansion around $\widehat\theta_N$. With probability tending to one, the projection is inactive on the averaging window and
\begin{equation}
\bar\theta_N-\widehat\theta_N
=J_N^{-1}\Bigl\{\frac1{L_N}\sum_{k=a_N}^{K_N}\xi_{k+1}+\bar\nu_N\Bigr\}+R_N,
\qquad
\|R_N\|=o_p\{(m_NL_N)^{-1/2}+\varepsilon_N\},
\label{eq:main-expansion}
\end{equation}
where $\bar\nu_N=L_N^{-1}\sum_{k=a_N}^{K_N}\nu_{k+1}(\theta_k)$ is the window average of the score bias. The innovations $\xi_{k+1}$ of \Cref{sec:uncertainty} are martingale differences with conditional covariance $\Gamma_{N,k+1}(\theta_k)/m_N$, so their average is of order $(m_NL_N)^{-1/2}$. We take the limit of the innovation average given the data to account for the sample reuse. Finally, we show the result using a martingale central limit theorem conditional on the data and the pilot.

\begin{theorem}[Distribution of the estimator]
\label{thm:main-distribution}
Under \Cref{ass:main-geometry,ass:main-pilot,ass:main-schedule,ass:main-scores} and~\ref{ass:main-bias}(a), let $V_C=J_*^{-1}\Gamma J_*^{-1}$, $\Sigma_N=N^{-1}V_S+(m_NL_N)^{-1}V_C$, and $n^\star_N=\min(N,m_NL_N)$.
\begin{enumerate}[label=(\alph*)]
\item If $\sqrt{m_NL_N}\,\varepsilon_N=O(1)$, then $\sqrt N(\widehat\theta_N-\theta_*)\Rightarrow\mathcal N(0,V_S)$ and $\sqrt{m_NL_N}(\bar\theta_N-\widehat\theta_N-J_N^{-1}\bar\nu_N)\Rightarrow\mathcal N(0,V_C)$ given $\cF_0$ in probability.\footnote{For random vectors $U_N$, we write $U_N\Rightarrow\mathcal N(0,V)$ given $\cF_0$ in probability if $\sup_{x\in\R^d}|\Pr(U_N\le x\mid\cF_0)-\Phi_V(x)|\to_p0$, where $\Phi_V$ is the $\mathcal N(0,V)$ distribution function and $\le$ is componentwise.} The two converge jointly to independent limits.
\item If $\sqrt{n^\star_N}\,\varepsilon_N=O(1)$, then $\Sigma_N^{-1/2}(\bar\theta_N-\theta_*-J_*^{-1}\bar\nu_N)\Rightarrow\mathcal N(0,I_d)$, whatever the behavior of $\kappa_N$.
\item Under the condition of (b), $\Sigma_N^{-1/2}(\bar\theta_N-\theta_*)\Rightarrow\mathcal N(0,I_d)$ if $\sqrt{n^\star_N}\,\|\bar\nu_N\|\to_p0$. The converse holds when $\bar\nu_N=\nu^\circ_N+o_p\{(n^\star_N)^{-1/2}\}$ for a deterministic $\nu^\circ_N$.
\end{enumerate}
\end{theorem}

For exact draws, $\varepsilon_N=0$ and $\bar\nu_N=0$, so all conditions hold and the three limits are free of the sampler bias. Part (a) holds given the data and the pilot, not only on average over data sets. We can therefore read it as a statement about reruns on the data at hand. With independent seeds and a negligible sampler bias, the reruns scatter around the MLE with the computational covariance $V_C/(m_NL_N)$. By (b), the estimator $\bar\theta_N$ is centered at $\theta_*+J_*^{-1}\bar\nu_N$, and its covariance adds this computational covariance to the sampling covariance $V_S/N$. The theorem needs no joint limit of $(N,m_N,L_N)$. When the sampler bias is negligible, multiplying by the rate of the larger error gives $\sqrt N(\bar\theta_N-\theta_*)\Rightarrow\mathcal N(0,V_S+\kappa^{-1}V_C)$ when $\kappa_N\to\kappa\in(0,\infty]$, with $\kappa^{-1}=0$ for $\kappa=\infty$, the regime of conventional inference, and $\sqrt{m_NL_N}(\bar\theta_N-\theta_*)\Rightarrow\mathcal N(0,V_C)$ when $\kappa_N\to0$. By (c), the sampler bias can be ignored only when it is small relative to $1/\sqrt{\min(N,m_NL_N)}$.

The size of $V_C$ tells when conventional standard errors fail. Consider a scalar parameter, exact draws with $r_z=1$, and batches that are a small fraction of the sample. The variance of $\bar\theta_N$ is then the conventional one, $V_S/N=\Omega_*/(NJ_*^2)$, times $1+(1+\mathcal I_{\rm mis}/\Omega_*)/\kappa_N$, with $\mathcal I_{\rm mis}$ the missing information of \Cref{ass:main-scores}. Under correct specification $\Omega_*=J_*$, and $1+\mathcal I_{\rm mis}/\Omega_*$ is the ratio of complete-data to observed information \citep{louis1982}. Conventional standard errors are therefore adequate only when the number of passes is large relative to this ratio, which differs across coordinates when there are several parameters.

\section{Inference at a given budget}
\label{sec:inference}

The limit of \Cref{thm:main-distribution}(b) has two unknowns: the covariance $\Sigma_N$, which the variability of the stochastic score reveals, and the sampler bias $J_*^{-1}\bar\nu_N$, which it does not. We first show that restarted Markov chains satisfy our assumptions and estimate their score bias with coupled chains \citep{glynnrhee2014,jacob2020}, at a cost that grows more slowly than the budget. We then estimate the covariance, at a cost that does not grow with $N$, and combine the two for inference in every regime of $\kappa_N$.

\subsection{Markov chain samplers and their bias}
\label{subsec:main-mcmc}

Markov chain Monte Carlo is traditionally used in stochastic approximation methods \citep{gukong1998,kuhnlavielle2004,cai2010} as it handles distributions that have no closed form, whatever their dimension. The standard approach is to construct a Markov chain on each latent variable $Z_i$ and continue that chain from its last state at every update. With mini-batches an observation returns about once per pass, so its last state was drawn under an earlier $\theta$. We instead restart the chain at every update, from a state chosen at the current parameter value.

\Cref{ass:main-bias} asks the score bias to vanish uniformly over the run and to vary smoothly with $\theta$. Restarted chains satisfy it, with a bias that decays geometrically in the number of transitions. In this section we use the operator notation typical of Markov chains. For a kernel $\mathcal K$, a law $\pi$ and a function $\varphi$ of the latent variable, $\mathcal K\varphi(z)=\int\varphi(z')\,\mathcal K(z,\mathrm dz')$ is the mean of $\varphi$ after one transition from $z$, $\mathcal K^t$ denotes $t$ transitions, and $\pi\varphi=\E_\pi\varphi(Z)$. A chain restarted at $z^{(0)}_i$ and run for $c$ transitions has bias $\nu_i(c,\theta)=\mathcal K^c_{\theta,i}s_i(z^{(0)}_i)-\pi_{\theta,i}s_i$, whose average over the observations is the score bias $\nu$ of \Cref{sec:uncertainty}.

\begin{proposition}[Finite-transition MCMC]
\label{prop:main-mcmc}
Suppose \Cref{ass:main-scores} holds for exact draws, and let the draws of update $k$ come from $c$ transitions of a kernel $\mathcal K_{\theta,i}$ with invariant law $\pi_{\theta,i}$, restarted at $z^{(0)}_{k,i}$, so that $\mathcal Q_{k,i}(\theta,\cdot)=\mathcal K^c_{\theta,i}(z^{(0)}_{k,i},\cdot)$. Suppose that there are a function $\mathcal V\ge1$ with $\|s_i(\theta,\cdot)\|^q\le C\mathcal V$ and a rate $\rho\in(0,1)$ such that, for all $z$, $t\ge0$, $p\in\{1/q,2/q\}$ and $|\varphi|\le\mathcal V^p$,
$$
\max_{i\le N}\sup_{\theta\in B(\widehat\theta_N,r_*)}|\mathcal K^t_{\theta,i}\varphi(z)-\pi_{\theta,i}\varphi|\le C\rho^t\mathcal V(z),
\qquad
\max_{k,i}\sup_{t\ge0,\,\theta\in B(\widehat\theta_N,r_*)}\mathcal K^t_{\theta,i}\mathcal V(z^{(0)}_{k,i})\le\overline{\mathcal V}_N,
$$
for a data-measurable $\overline{\mathcal V}_N=O_p(1)$. If $K_N\rho^{qc}\to0$, then Assumptions~\ref{ass:main-scores} and~\ref{ass:main-bias}(a) hold with $\varepsilon_N=C\rho^c$ and with $\Gamma$ equal to its exact-draw value, and $\sup_k\|\Gamma_{N,k}(\widehat\theta_N)-\Gamma\|\to_p0$. With $c\ge(1/2+\eta)\log n^\star_N/|\log\rho|$, moreover, $\sqrt{n^\star_N}\,\varepsilon_N\to0$.
\end{proposition}
The convergence and restart bounds hold for chains that are geometrically ergodic in $\mathcal V$-norm, which follows from a drift condition \citep[Theorem~16.0.1]{meyntweedie2009}, and are started where $\mathcal V$ is bounded. If, moreover, the kernel, the score and the restart are smooth in $\theta$, and the restart depends only on $\theta$, the data and the pilot, the sampler also satisfies \Cref{ass:main-bias}(b), with $\mathrm{Lip}_N=C(1+c)\rho^{c-1}$. The independent Metropolis--Hastings sampler restarted at the conditional mode is an example. An importance weight bounded by $\overline w$, together with mild smoothness and moment conditions, gives both properties, with a rate set by $\overline w$ (see \Cref{prop:sup-mcmc-lipschitz} and Appendix~\ref{app:sup-imh}).

We adapt the unbiased estimation method of \citet{jacob2020} to estimate the score bias. Their construction corrects the bias of a finite Markov chain run using the telescoping argument of \citet{glynnrhee2014}. We use their correction term, with its sign reversed, to estimate $\nu_i(c,\theta)$. We start two chains at $z_i^{(0)}(\theta)$, advance one by a transition, and couple their subsequent updates so that each follows $\mathcal K_{\theta,i}$ and they stay together after meeting. To obtain exact meetings, we use maximal coupling of their proposal or conditional draws, which preserves the respective distributions while maximizing the probability that the draws coincide \citep[Section~4]{jacob2020}. Since $Z'_{t-1}$ has the same marginal distribution as $Z_{t-1}$, the expected score differences telescope to the bias. Let $\tau_i=\inf\{t\geq1:Z_t=Z'_{t-1}\}$ be the first time they meet. The telescoping identity and its coupled estimator are
$$
\nu_i(c,\theta)=\sum_{t>c}\E\bigl\{s_i(\theta,Z'_{t-1})-s_i(\theta,Z_t)\bigr\},
\qquad
\widehat\nu_i(c,\theta)=\sum_{t=c+1}^{\tau_i-1}\bigl\{s_i(\theta,Z'_{t-1})-s_i(\theta,Z_t)\bigr\}.
$$
We implement this estimator in \Cref{alg:main-coupled}, stopping at meeting because all subsequent differences vanish. 
The estimate is zero if $\tau_i\leq c+1$. 
For our independent Metropolis--Hastings sampler, we share a proposal and an acceptance uniform between the chains.
Maximal couplings of proposals or tractable full conditionals also allow random-walk Metropolis, Metropolis-adjusted Langevin, and Gibbs or Metropolis-within-Gibbs samplers \citep[Sections~4.2--4.4]{jacob2020}. 
In \Cref{prop:main-bias-diagnostic}, we show that the validation average estimates $\bar\nu_N$ with error negligible at the scale required for inference and verify the sampler conditions in Appendix~\ref{app:sup-imh}.

\begin{algorithm}[t]
\caption{Coupled estimate of the score bias}
\label{alg:main-coupled}
\begin{algorithmic}[1]
\Require Estimate $\bar\theta_N$; kernels $\mathcal K_{\bar\theta_N,i}$ with restarts $z_i^{(0)}(\bar\theta_N)$; transitions $c$ fixed before the run; validation size $n_v$; copies $R_v$.
\Require Couplings that preserve the marginal transitions and keep equal states together.
\State Use random numbers independent of those used in the estimation run and in other coupled copies.
\State Draw a validation set $\mathcal S\subseteq\{1,\ldots,N\}$ of size $n_v$ uniformly without replacement.
\For{$i\in\mathcal S$ and $r=1,\ldots,R_v$}
  \State Set $Z_0=Z'_0=z_i^{(0)}(\bar\theta_N)$ and $\widehat\nu_{i,r}=0$.
  \State Draw $Z_1\sim\mathcal K_{\bar\theta_N,i}(Z_0,\cdot)$ and set $t=1$.
  \While{$Z_t\ne Z'_{t-1}$}
    \If{$t>c$}
      \State $\widehat\nu_{i,r}\leftarrow\widehat\nu_{i,r}+s_i(\bar\theta_N,Z'_{t-1})-s_i(\bar\theta_N,Z_t)$.
    \EndIf
    \State Draw $(Z_{t+1},Z'_t)$ using the chosen coupling of $\mathcal K_{\bar\theta_N,i}(Z_t,\cdot)$ and $\mathcal K_{\bar\theta_N,i}(Z'_{t-1},\cdot)$.
    \State Set $t\leftarrow t+1$.
  \EndWhile
\EndFor
\State Return $\widehat\nu_N=(n_vR_v)^{-1}\sum_{i\in\mathcal S}\sum_{r=1}^{R_v}\widehat\nu_{i,r}$.
\end{algorithmic}
\end{algorithm}

\begin{proposition}[Estimated score bias]
\label{prop:main-bias-diagnostic}
Suppose that the conditions of \Cref{thm:main-distribution}(b) hold and that \Cref{ass:main-bias}(b) holds with $\sqrt{n^\star_N}\,\mathrm{Lip}_N\{(\gamma_{a_N}/m_N)^{1/2}+\varepsilon_N\}\to0$. Let the kernels be as in \Cref{prop:main-mcmc}, with $c$ fixed before the run and restarts $z^{(0)}_i(\theta)$ that satisfy its bound for $\theta\in\mathcal T_N$, and suppose that, for $\theta\in\mathcal T_N$ and every $i$, the coupled chains of \Cref{alg:main-coupled} stay together once they meet and $\Pr(\tau_i>t)\le C\rho^t$ for $t\ge1$, with $\rho$ enlarged if necessary. If
$$
\frac{n^\star_N\rho^{2c}}{n_v}+\frac{n^\star_N\rho^{c(1-2/q)}}{n_vR_v}\to0,
$$
then $\sqrt{n^\star_N}\,\|\widehat\nu_N-\bar\nu_N\|\to_p0$.
\end{proposition}
In \Cref{prop:main-bias-diagnostic} we ask for two things, a Lipschitz condition and a large enough validation set. The Lipschitz condition carries the bias at $\bar\theta_N$ to its average $\bar\nu_N$ along the run, and it needs no tuning. For restarted chains $\mathrm{Lip}_N$ is of order $c\rho^{c-1}$, so the condition holds when $c$ grows like $\log n^\star_N$, the regime of \Cref{prop:main-mcmc}. A sampler bias of the order of the standard error needs only $n_v\to\infty$ and $n_vR_v$ of larger order than $(n^\star_N)^{1/2+1/q}$, that is $(n^\star_N)^{3/4}$ for $q=4$, well below the $n^\star_N$ observations that the run processes. In practice we take one copy per observation ($R_v=1$) and as many observations ($n_v$) as the budget allows, up to all $N$. We add copies when $N$ is small or when the restart, such as the conditional mode, is costly to find. Each copy, one run of the coupled chains, costs about $2\E\tau_i$ transitions, about three in our application, where a validation set of all persons costs about $6\%$ of the run (\Cref{sec:application}). The spread of the estimates across observations gives the Monte Carlo standard error of $\widehat\nu_N$, and a value comparable to the standard error of the estimate calls for more copies.

\subsection{The covariance after the run}
\label{subsec:feasible}
The covariance $\Sigma_N=N^{-1}V_S+(m_NL_N)^{-1}V_C$ of \Cref{thm:main-distribution}(b) depends on the information $J_*$, the covariance $\Omega_*$ of the scores and the covariance $\Gamma$ of the stochastic score, through $V_S=J_*^{-1}\Omega_*J_*^{-1}$ and $V_C=J_*^{-1}\Gamma J_*^{-1}$. We first estimate $J_*$, $\Omega_*$ and $\Gamma$ by plug-ins, and then combine them through the recursion of the run.

\paragraph{Plug-ins.}
We fix a random subset of $n_M$ observations. For each of them, we draw $Z_{i1},\ldots,Z_{iM}$ independently from $\mathcal Q_{K_N,i}(\bar\theta_N,\cdot)$, the sampler of the last update evaluated at $\bar\theta_N$. We set $\widehat g_i=M^{-1}\sum_{\ell=1}^Ms_i(\bar\theta_N,Z_{i\ell})$ and $\widehat D_i=M^{-1}\sum_{\ell=1}^M\nabla_\theta s_i(\bar\theta_N,Z_{i\ell})$, and we let $\widehat V_i$ be the sample covariance of the $s_i(\bar\theta_N,Z_{i\ell})$, with divisor $M-1$. They estimate $g_i(\bar\theta_N)$, the conditional mean Hessian $\E_{\pi_{\bar\theta_N,i}}\{\nabla_\theta s_i(\bar\theta_N,Z)\}$ and $V_i(\bar\theta_N)$, where $V_i(\theta)=\operatorname{Var}_{\pi_{\theta,i}}\{s_i(\theta,Z)\}$ is the conditional covariance of \Cref{sec:uncertainty}. By Louis' identity \citep{louis1982}, $\nabla_\theta g_i=\E_{\pi_{\theta,i}}\{\nabla_\theta s_i\}+V_i$. Averaging over the subset, we set
$$
\begin{aligned}
\widehat J&=-\frac1{n_M}\sum_i(\widehat D_i+\widehat V_i),
&
\widehat\Omega&=\frac1{n_M-1}\sum_i(\widehat g_i-\widehat g_{\rm av})(\widehat g_i-\widehat g_{\rm av})^{\trans}-\frac1M\widehat V_{\rm av},\\
\widehat\Gamma&=\Bigl(1-\frac{m_N}{N}\Bigr)\widehat\Omega+\frac1{r_z}\widehat V_{\rm av},
&
\widehat V_S&=\widehat J^{-1}\widehat\Omega\widehat J^{-1},
\end{aligned}
$$
where $\widehat g_{\rm av}$ and $\widehat V_{\rm av}$ are the averages of $\widehat g_i$ and $\widehat V_i$ over the subset. The term $M^{-1}\widehat V_{\rm av}$ removes the simulation noise of the $\widehat g_i$ from $\widehat\Omega$, and $\widehat\Gamma$ replaces $S_N$ and $\overline V_N$ in $\Gamma_N$ by their plug-ins. The plug-ins cost $n_MM$ draws, whatever $N$. For exact draws, they are consistent as $n_M\to\infty$ with $M$ fixed (Proposition~\ref{prop:sup-plugin}).

\paragraph{Finite-recursion covariance.}
The computational part $(m_NL_N)^{-1}V_C$ of $\Sigma_N$ is a long-window limit, in which every innovation of the window enters $\bar\theta_N$ with weight $J_*^{-1}/L_N$. The recursion forgets an innovation over about $1/\gamma_{a_N}$ iterations, so the limit applies when $L_N\gamma_{a_N}\to\infty$. In a short window, with $L_N\gamma_{a_N}=O(1)$, the innovations of the burn-in still reach the average and the last innovations of the window enter it with smaller weights. We therefore compute the covariance of the window average for the steps actually run. Near $\widehat\theta_N$, the error $\Delta_k=\theta_k-\widehat\theta_N$ follows the linear recursion $\Delta_k=(I-\gamma_kJ)\Delta_{k-1}+\gamma_k\xi_k$, started at zero, with uncorrelated innovations of covariance $\Gamma/m_N$. The window average $L_N^{-1}\sum_{k=a_N}^{K_N}\Delta_k$ has covariance
\begin{equation}
\mathcal C_N(J,\Gamma)=\sum_{s=1}^{K_N}\Psi_s\frac{\Gamma}{m_N}\Psi_s^{\trans},
\qquad
\Psi_s=\frac{\gamma_s}{L_N}\sum_{k=\max(s,a_N)}^{K_N}\ \prod_{\ell=s+1}^{k}(I-\gamma_\ell J),
\label{eq:main-finite-cov}
\end{equation}
where $\Psi_s$ is the weight of innovation $s$ in the average. We estimate $\Sigma_N$ by $\widehat\Sigma_N=N^{-1}\widehat V_S+\mathcal C_N(\widehat J,\widehat\Gamma)$.

\begin{proposition}[Covariance estimator]
\label{prop:main-covariance}
Under \Cref{ass:main-schedule}, $m_NL_N\,\mathcal C_N(J,\Gamma)\to J^{-1}\Gamma J^{-1}$ uniformly over compact sets of $(J,\Gamma)$ with $J\succ0$ and $\gamma_1\lambda_{\max}(J)\le1$. If, moreover, \Cref{ass:main-geometry,ass:main-scores} hold and $\widehat J\to_pJ_*$, $\widehat\Omega\to_p\Omega_*$ and $\widehat\Gamma\to_p\Gamma$, then $\Sigma_N^{-1/2}\widehat\Sigma_N\Sigma_N^{-1/2}\to_pI_d$.
\end{proposition}

Note that $\Sigma_N$ tends to zero at a rate that depends on $\kappa_N$, so the second claim is relative. Each estimated standard error, divided by the true one, tends to one at every number of passes. Under \Cref{ass:main-schedule}, $L_N\gamma_{a_N}\to\infty$, and by the first claim $\widehat\Sigma_N$ is first-order equivalent to the long-window form. \Cref{thm:main-feasible}(c) covers $L_N\gamma_{a_N}=O(1)$, where only the finite form is valid. Moreover, $\mathcal C_N$ requires only the steps of the run and $d\times d$ matrices, so its cost does not depend on $N$.

\subsection{Inference}
\label{subsec:main-inference}

\begin{theorem}[Feasible inference at any budget]
\label{thm:main-feasible}
Suppose that the conditions of \Cref{thm:main-distribution}(b) hold, and that $\widehat J\to_pJ_*$, $\widehat\Omega\to_p\Omega_*$ and $\widehat\Gamma\to_p\Gamma$.
\begin{enumerate}[label=(\alph*)]
\item If $\sqrt{n^\star_N}\,\varepsilon_N\to0$, then
$$
(\bar\theta_N-\theta_*)^{\trans}\widehat\Sigma_N^{-1}(\bar\theta_N-\theta_*)\Rightarrow\chi^2_d,
\qquad
\frac{\bar\theta_{N,j}-\theta_{*,j}}{\widehat\Sigma_{N,jj}^{1/2}}\Rightarrow\mathcal N(0,1)\quad(j=1,\ldots,d).
$$
\item Under the conditions of \Cref{prop:main-bias-diagnostic}, the same limits hold with $\check\theta_N$ in place of $\bar\theta_N$.
\item Let the window have any length $L_N\ge1$, that is, replace $b_N/K_N\to\bar b$ in \Cref{ass:main-schedule} by $b_N\ge\bar bK_N$, and suppose that $\sup_{a_N/2<k\le K_N}\|\Gamma_{N,k}(\widehat\theta_N)-\Gamma\|\to_p0$. Then (a) and (b) hold with $n^\circ_N=\min\{N,m_N\max(L_N,1/\gamma_{a_N})\}$ in place of $n^\star_N$ and, in the conditions of \Cref{prop:main-bias-diagnostic}, $\gamma_{\lceil a_N/2\rceil}$ in place of $\gamma_{a_N}$.
\end{enumerate}
All parts hold whatever the behavior of $\kappa_N$, and (a) holds for exact draws, for which $\varepsilon_N=0$.
\end{theorem}

Let $z_{1-\zeta/2}$ and $\chi^2_{d,1-\zeta}$ denote the $1-\zeta/2$ quantile of the standard normal distribution and the $1-\zeta$ quantile of the $\chi^2_d$ distribution. We construct the confidence intervals $\bar\theta_{N,j}\pm z_{1-\zeta/2}\widehat\Sigma_{N,jj}^{1/2}$ and the Wald confidence region $\{\theta:(\bar\theta_N-\theta)^{\trans}\widehat\Sigma_N^{-1}(\bar\theta_N-\theta)\le\chi^2_{d,1-\zeta}\}$. By \Cref{thm:main-feasible}, they have asymptotic coverage $1-\zeta$ for any sequence $\kappa_N$ and any length of the averaging window, and so do those centered at $\check\theta_N$ under part (b).

In part (b) we consider bias of the same order as the standard error, $\sqrt{n^\star_N}\,\varepsilon_N=O(1)$. If $\bar\theta_{N,j}$ has standardized bias $\delta$, its bias divided by its standard error, the nominal $1-\zeta$ interval centered at $\bar\theta_N$ has asymptotic coverage $\Phi(z_{1-\zeta/2}-\delta)-\Phi(-z_{1-\zeta/2}-\delta)$ (\Cref{prop:sup-coverage}). For a nominal $95\%$ interval, the coverage falls below $94\%$ when $|\delta|>0.3$, while the bias-corrected interval has correct asymptotic coverage. We estimate $\delta$ by $(\widehat J^{-1}\widehat\nu_N)_j/\widehat\Sigma_{N,jj}^{1/2}$. When the estimate is large, we recommend increasing the number of transitions $c$, since the higher-order terms of the expansion are then no longer negligible.

In part (c) we show that inference remains valid for an averaging window of any length, including the last iterate, $L_N=1$. The recursion itself averages its noise. Each iterate carries the noise of about the last $1/\gamma_{a_N}$ iterations, so even a short window averages the noise of $m_N\max(L_N,1/\gamma_{a_N})$ observations. The rate of convergence is $(n^\circ_N)^{1/2}$, which equals $(n^\star_N)^{1/2}$ when $L_N\ge1/\gamma_{a_N}$. In shorter windows, the estimator loses the efficiency gain of Polyak--Ruppert averaging. We therefore recommend long windows, and part (c) guarantees valid inference when the budget allows only a short one. The condition on $\Gamma_{N,k}$ holds for exact draws and for the restarted chains of \Cref{prop:main-mcmc}.

\section{Monte Carlo evidence}
\label{sec:mc}

In this section, we assess how informative Theorems~\ref{thm:main-distribution} and~\ref{thm:main-feasible} are in practice. The theorems are asymptotic, while in practice one stops the run when the iterates appear to have stabilized. Their fluctuations depend on the steps and the batch size but not on $N$, so such a rule stops after about the same number of iterations at every $N$, and the number of passes over the data falls as $N$ grows. A budget fixed in advance with $m_N$ chosen before the run reproduces this regime. We ask whether the intervals of \Cref{thm:main-feasible} keep their coverage below one pass, how the cost grows with $N$ against the methods in use, and whether the bias correction handles a sampler with few transitions. The panel mixed logit, a realistic model whose MLE requires simulation for large $N$, answers the first two questions (\Cref{subsec:mc-mnl}). The logistic random intercept, whose scalar latent variable lets quadrature give the MLE of every data set, answers the third (\Cref{subsec:mc-approx}). Appendix~\ref{sec:sup-mc-design} gives implementation details and further designs.

Both designs use the same algorithm. Each observation in the batch draws from an independent Metropolis--Hastings kernel with a Student-$t_5$ proposal, starting at the conditional mode, for $c$ transitions. The steps are $\gamma_k=\gamma_0(k+k_0)^{-0.6}$, with the scale $\gamma_0$ set from a pilot.

We compare intervals of the form estimate $\pm\,z_{0.975}$ times a standard error by their empirical coverage of the true value. The standard approach in the literature is to use the \emph{statistical-only} interval, treating the estimate as the MLE with standard deviation $(\widehat V_S/N)^{1/2}$. The \emph{finite-recursion} interval uses $\widehat\Sigma_N$ of \Cref{subsec:feasible}, which accounts for the computational error. Where the MLE is available, we also compare the variance of the computational error, the estimate minus the MLE, with its finite-recursion estimate.

\subsection{Panel mixed logit}
\label{subsec:mc-mnl}

We generate panels of $N$ households from the mixed multinomial logit \citep{train2009}. Household $i$ makes $T_i$ choices among $J=4$ alternatives and, given $u_i\sim\mathcal N(0,I_2)$, chooses alternative $j$ in situation $t$ with probability $\exp(V_{itj})/\sum_{k=1}^{J}\exp(V_{itk})$, where
$$
V_{itj}=x_{itj}^{\trans}\beta+\sigma_1x_{itj,2}u_{i1}+\sigma_2x_{itj,5}u_{i2},
$$
and $x_{itj}$ contains six attributes: the price, the contract length, whether the supplier is local or well known, and time-of-day and seasonal tariffs.
The coefficients of the contract length and the time-of-day tariff are random, so the likelihood of a household is a two-dimensional integral and the quadrature MLE is available as a benchmark at $N=10^4$. We use the stated-choice data on electricity suppliers of \citet{hubertrain2001}, from which we draw $T_i$ from the observed panel lengths and the attributes of each choice situation from the observed choice situations, with replacement. We set the parameters to the quadrature MLE on the real data, $\beta=(-0.740,-0.176,1.846,1.252,-7.395,-6.913)^{\trans}$ and $(\sigma_1,\sigma_2)=(0.323,2.351)$, and estimate $\theta=(\beta^{\trans},\log\sigma_1,\log\sigma_2)^{\trans}$. We consider $N\in\{10^4,10^5,10^6\}$, with $500$ replications for each $N$.

In each replication, we set $m_N=50$ households per iteration and $L_N=2000$ retained iterations after a burn-in of $2000$. Thus, the averaging window covers $\kappa_N=m_NL_N/N=10^5/N$ passes over the data, from $10$ at $N=10^4$ to $0.1$ at $N=10^6$, and the whole run twice as many. The quadrature MLE on the first $2000$ to $4000$ households serves as the pilot and supplies the start, $\gamma_0$, $k_0$ and a preconditioner. With $c=64$ transitions, the design tests \Cref{thm:main-feasible} without the bias correction. The theory predicts that the finite-recursion interval keeps its nominal coverage at every $N$, while the statistical-only interval loses coverage as $\kappa_N$ falls.

\begin{table}[t]
\centering
\small\setlength{\tabcolsep}{4pt}
\caption{Coverage in the design of \Cref{subsec:mc-mnl}, with $\kappa_N=m_NL_N/N$ passes over the data in the averaging window. Stat.\ and Finite: coverage (\%) of the truth by the nominal $95\%$ statistical-only and finite-recursion intervals, averaged over the six coefficients ($\beta$) and the two log standard deviations ($\lambda$). Ratio: median ratio of the finite-recursion to the statistical-only standard error. At $N=10^4$, with the quadrature MLE in $100$ replications, SD ratio is the median ratio of the standard deviation of the estimate minus the MLE to that of the MLE minus the truth, and Calib.\ the median ratio of the variance of the estimate minus the MLE to its finite-recursion estimate. Each row has $500$ replications, so the Monte Carlo standard error of a coverage near $95\%$ is about one point.}
\label{tab:mc-mnl}
\begin{tabular}{rrrrrrrrrr}
\toprule
 & & & & \multicolumn{3}{c}{$\beta$} & \multicolumn{3}{c}{$\lambda$} \\
\cmidrule(lr){5-7}\cmidrule(lr){8-10}
$N$ & $\kappa_N$ & \stackhead{SD\\ratio} & Calib. & Stat. & Finite & Ratio & Stat. & Finite & Ratio \\
\midrule
$10^{4}$ & 10.0 & 0.38 & 0.75 & 93 & 95 & 1.06 & 91 & 95 & 1.13 \\
$10^{5}$ & 1.0 & -- & -- & 75 & 95 & 1.47 & 70 & 95 & 1.93 \\
$10^{6}$ & 0.1 & -- & -- & 36 & 96 & 3.57 & 28 & 95 & 5.35 \\
\bottomrule
\end{tabular}
\end{table}

\Cref{tab:mc-mnl} shows that the finite-recursion interval keeps its nominal level at every budget. Its empirical coverage is $95\%$ to $96\%$ in every cell, from ten passes to a tenth of a pass. The burn-in contraction, which \Cref{ass:main-schedule} controls, is between $11.2$ and $11.4$ at every $N$. In contrast, the coverage of the statistical-only interval falls with the number of passes. At $\kappa_N=0.1$ it is $36\%$ for the coefficients and $28\%$ for the log standard deviations, for which the finite-recursion standard errors are $3.6$ and $5.3$ times as large. 
\Cref{thm:main-distribution} predicts this pattern. With $r$ the ratio of the finite-recursion to the statistical-only standard error, the statistical-only interval has coverage $2\Phi(1.96/r)-1$, and $r$ grows as $\kappa_N$ falls. For the log standard deviations, the ratios in \Cref{tab:mc-mnl} give $69\%$ and $29\%$ at $\kappa_N=1$ and $0.1$, against $70\%$ and $28\%$ observed. The log standard deviations carry more missing information, so they lose more coverage.

The predicted computational error matches the realized one. We rerun the estimator $100$ times on the real panel of $361$ households that calibrates the design, where the quadrature MLE is exact, with $m_N\in\{20,5,1\}$ and $L_N=2000$, so that $\kappa_N$ ranges from $110.8$ to $5.5$. With the data held fixed, the reruns are draws of the computational error (\Cref{thm:main-distribution}(a)), and their standard deviation is $0.93$ to $0.98$ times the predicted computational standard error. At $N=10^4$, where the MLE is available, the computational error is also centered.

Further designs give the same conclusions with random coefficients in up to ten dimensions, under ten changes of the tuning, and under misspecification, where the sandwich interval covers the pseudo-true value.

\begin{table}[t]
\centering
\small\setlength{\tabcolsep}{4pt}
\caption{Comparison with simulated maximum likelihood (SML, $R=200$ antithetic draws per observation, sandwich standard errors) and Monte Carlo Newton--Raphson (MCNR, $R=4$ draws of $32$ transitions, four steps) in the design of \Cref{tab:mc-mnl}, with $500$ replications per row. Time: median single-thread time of estimation and standard errors, excluding the pilot. RMSE: root mean squared error, averaged over the six coefficients ($\beta$) and the two log standard deviations ($\lambda$). Cover: coverage (\%) of the truth by the nominal $95\%$ interval that includes the method's own computational error and, in parentheses, by the interval that ignores it (statistical-only for ours, inverse Louis information without the noise of the last step for MCNR).}
\label{tab:mc-mnl-competitors}
\begin{tabular}{rlrrrrr}
\toprule
$N$ & Method & Time (s) & RMSE $\beta$ & RMSE $\lambda$ & Cover $\beta$ & Cover $\lambda$ \\
\midrule
$10^{4}$ & Proposed & 25 & 0.031 & 0.013 & 95 (93) & 95 (91) \\
 & MCNR & 10 & 0.034 & 0.014 & 95 (91) & 95 (89) \\
 & SML & 134 & 0.035 & 0.012 & 91 & 95 \\
\addlinespace
$10^{5}$ & Proposed & 25 & 0.017 & 0.007 & 95 (75) & 95 (70) \\
 & MCNR & 95 & 0.011 & 0.005 & 96 (92) & 94 (87) \\
 & SML & 1342 & 0.022 & 0.005 & 66 & 85 \\
\addlinespace
\bottomrule
\end{tabular}
\end{table}

We compare our estimator with simulated maximum likelihood (SML) with $200$ draws per household and with Monte Carlo Newton--Raphson (MCNR) with $4$ draws and four steps, on the same data sets and from the same pilot, with settings fixed in advance and $500$ replications (\Cref{tab:mc-mnl-competitors}). 
At a fixed budget, the cost of our estimator does not grow with $N$.
Whenever a pass over the data is cheap ($N=10^4$), MCNR is the fastest method, at $10$ seconds against our $25$, and our estimator has the smallest root mean squared error for the coefficients. At $N=10^5$ ours still takes $25$ seconds, while the times of MCNR and SML grow tenfold, from $10$ to $95$ seconds and from $134$ to $1342$. Below one pass, the regime of \Cref{tab:mc-mnl}, our intervals keep their nominal coverage, while a single step of either competitor already takes a full pass.

At $N=10^5$ our estimator and MCNR, which both average over conditional draws, keep nominal coverage. As expected, the SML interval covers the true coefficients in $66\%$ of the replications, since its simulation bias stays fixed as $N$ grows. At matched accuracy, our estimator and MCNR are about a hundred times faster than SML. With a window of $8000$ iterations, ours reaches a root mean squared error of $0.013$ for the coefficients in $55$ seconds, against $67$ seconds for MCNR with two draws and $5300$ seconds for SML with $800$ draws (Appendix~\ref{subsec:sup-mnl-more}).

\subsection{Random intercept and the sampler bias}
\label{subsec:mc-approx}

We generate $N$ independent clusters of $T=8$ binary responses from
$$
\Pr(Y_{ij}=1\mid U_i)=\Lambda(\beta_1+\beta_2A_i+\beta_3t_j+U_i),\qquad U_i\sim\mathcal N(0,\sigma^2),
$$
where $\Lambda$ is the logistic distribution function, $A_i\sim\operatorname{Bernoulli}(1/2)$ is a cluster-level covariate and $t_j=-1+2(j-1)/7$ is a time trend. We set $\beta=(-0.75,0.80,-0.50)^{\trans}$ and $\sigma=0.75$, so that $\theta=(\beta^{\trans},\log\sigma)^{\trans}$ has dimension four, and consider $N\in\{500,2000,8000,{32{,}000}\}$, with $300$ data sets for each $N$.

We run the sampler with $c\in\{1,2,3,4,6,8\}$ transitions. Its bias does not depend on $N$, so by \Cref{thm:main-feasible}(b) the uncorrected interval loses coverage as $N$ grows, while the bias-corrected interval keeps it. We start each run from a warm-up of $2000$ single-observation iterations, which gives $\gamma_0$, and set $k_0=50$, $m_N=5$, $L_N=N/5$ and a burn-in of $2500$, so that $\kappa_N=1$ at every $N$. We estimate the sampler bias with coupled chains on all observations and compute $\widehat J$ by quadrature, so that the coupled estimate is the only simulated part of the correction. The bias-corrected interval is centered at the corrected estimate of \Cref{subsec:main-inference}.

\begin{table}[t]
\centering
\small\setlength{\tabcolsep}{4pt}
\caption{Sampler bias and its correction in the design of \Cref{subsec:mc-approx}, for $\log\sigma$, by the number $c$ of transitions, with 300 replications per cell. $\widehat\delta$: median estimated standardized bias. Width: median ratio of the standard error to that at the largest $c$ on the same data set. Error: median of the estimate minus the MLE over the finite-recursion standard error, before (U) and after (C) the bias correction. Coverage (\%) of the truth by the nominal $95\%$ finite-recursion interval centered at the estimate (U) or at the bias-corrected estimate (C). With the warm-up and the burn-in, a run makes 30.0, 8.2, 2.8 and 1.5 passes in total. The Monte Carlo standard error of a coverage near $95\%$ is about 1.3 points. Rows $c=1$ and $2$ are in \Cref{tab:sup-E2-full}.}
\label{tab:mc-E2-shift-correction}
\begin{tabular}{rrrrrrrr}
\toprule
$N$ & $c$ & $\widehat\delta$ & Width & \multicolumn{2}{c}{Error} & \multicolumn{2}{c}{Coverage} \\
\cmidrule(lr){5-6}\cmidrule(lr){7-8}
 & & & & U & C & U & C \\
\midrule
500 & 3 & -0.93 & 1.18 & -0.88 & 0.14 & 93 & 97 \\
 & 4 & -0.30 & 1.04 & -0.32 & -0.01 & 95 & 97 \\
 & 6 & -0.04 & 0.99 & 0.01 & 0.06 & 95 & 95 \\
 & 8 & -0.00 & 1.00 & -0.03 & -0.02 & 98 & 98 \\
\midrule
2000 & 3 & -1.44 & 1.14 & -1.26 & 0.15 & 76 & 95 \\
 & 4 & -0.50 & 1.04 & -0.53 & -0.05 & 95 & 97 \\
 & 6 & -0.06 & 1.01 & -0.07 & 0.00 & 97 & 97 \\
 & 8 & -0.00 & 1.00 & 0.05 & 0.05 & 93 & 93 \\
\midrule
8000 & 3 & -2.09 & 1.17 & -2.00 & 0.23 & 47 & 97 \\
 & 4 & -0.68 & 1.06 & -0.63 & 0.10 & 91 & 96 \\
 & 6 & -0.09 & 1.02 & -0.19 & -0.09 & 95 & 95 \\
 & 8 & -0.01 & 1.00 & 0.03 & 0.04 & 95 & 95 \\
\midrule
32000 & 3 & -3.37 & 1.21 & -3.06 & 0.19 & 11 & 97 \\
 & 4 & -1.16 & 1.06 & -1.10 & 0.05 & 80 & 95 \\
 & 6 & -0.14 & 1.01 & -0.27 & -0.13 & 96 & 96 \\
 & 8 & -0.02 & 1.00 & -0.00 & 0.02 & 97 & 98 \\
\bottomrule
\end{tabular}
\end{table}

\Cref{tab:mc-E2-shift-correction} shows that the bias-corrected interval keeps nominal coverage, at most $10\%$ wider than at $c=8$, from four transitions at every $N$, while the uncorrected interval needs six. The correction thus saves a third of the transitions. At $c=4$, the median estimated standardized bias of $\log\sigma$ grows from $-0.30$ to $-1.16$ as $N$ grows from $500$ to $32{,}000$, and the coverage of the uncorrected interval falls from $95\%$ to $80\%$, while the bias-corrected interval covers $95\%$ to $97\%$. At $c=3$ the bias-corrected interval still covers, but it is $14\%$ to $21\%$ wider.

The coupled estimate tracks the realized bias, as \Cref{thm:main-feasible}(b) predicts. At $N=32{,}000$ its median is $-1.16$ at $c=4$ and $-3.37$ at $c=3$, against realized medians of $-1.10$ and $-3.06$. It also tells how many transitions to use. At $c=4$ the median $|\widehat\delta|$ is at most $1.16$ and the correction is accurate, while values of $2$ to $34$ at $c\le2$ call for more transitions, as we recommend in \Cref{subsec:main-inference}. Finally, with averaging windows of one to $1000$ iterations, the variance of the computational error is $0.83$ to $1.40$ times its finite-recursion prediction, in line with \Cref{thm:main-feasible}(c), while the long-window form overstates it more than $700$-fold for a single iteration (Appendix~\ref{app:sup-benchmarks}).

\section{Application to personality data}
\label{sec:application}

In this section, we illustrate the method on a large item factor model. We estimate how the five personality traits are related in a large online sample, accounting for acquiescence and response speed. With seven latent variables per person, the integrated likelihood is intractable and the conditional draws are approximate. Such models are fitted by stochastic algorithms of the type we study, with standard errors from the information at the final estimate \citep{cai2010}, and \citet{urbanbauer2021} analyze the same data with a variational approximation. We report estimates with standard errors that include the computational error, show that the bias correction works in runs with fewer transitions, and use a short run to tell how long a run must be for conventional standard errors to be adequate. Appendix~\ref{app:sup-ipip} gives the data cleaning, the implementation details, the sampler diagnostics and a run on a larger sample, which confirms our conclusions.

The data are the responses to the $50$ items of the IPIP Big-Five factor markers \citep{goldberg1992}, ten for each trait, collected online between 2016 and 2018 by the Open-Source Psychometrics Project. Each item is rated in five ordered categories, and the time taken to answer it is recorded. We remove incomplete, repeated, invariant and implausibly fast or slow records, which leaves $N=592{,}359$ persons.

Acquiescence, the tendency to agree with an item whatever its content, can distort the correlations between scales. Note that it is identified, since each scale has items keyed in both directions \citep{maydeuolivarescoffman2006}. Person $i$ has seven latent variables $z_i=(\eta_{i1},\ldots,\eta_{i5},\eta^{\rm acq}_i,\eta^{\rm sp}_i)\sim\mathcal N_7(0,\Sigma_\eta)$, i.e., the traits extraversion (E), neuroticism (N), agreeableness (A), conscientiousness (C) and openness (O), an acquiescence intercept and a speed. Item $j$ measures trait $f(j)$. The responses follow a graded response model \citep{samejima1969}, and the log response times a lognormal model \citep{vanderlinden2006},
$$
\Pr(Y_{ij}\ge k\mid z_i)=\Lambda\bigl(a_j\eta_{i,f(j)}+\eta^{\rm acq}_i-b_{j,k-1}\bigr),\qquad
\log T_{ij}=\beta_j-\eta^{\rm sp}_i+e_{ij},\quad e_{ij}\sim\mathcal N(0,\omega_j^{-2}),
$$
for $k=2,\ldots,5$, independently given $z_i$. The traits have unit variances and free correlations, the acquiescence intercept is uncorrelated with the other latent variables, and the speed covaries freely with the traits. The model has $250$ item parameters, $100$ time parameters and $17$ covariance parameters. The likelihood of a person is a seven-dimensional integral, and a product grid with ten nodes per dimension already has $10^7$ nodes. We allow for misspecification and use the sandwich form of the statistical variance.

We use the independent Metropolis--Hastings sampler of \Cref{sec:mc}, restarted at the conditional mode, with $c=32$ transitions. A short recursion on $20{,}000$ persons gives the pilot, the preconditioner and the step scale. We start each run from this pilot and set $m_N=100$ persons per iteration and a burn-in of $17{,}000$ iterations ($2.9$ passes). We then average over $L_N=592$, $5{,}924$ or $59{,}236$ iterations, so that $\kappa_N=0.1$, $1$ or $10$. The burn-in is the same for all windows, since it must shrink the pilot error on the scale $N^{-1/2}$ (\Cref{ass:main-schedule}). In thread time, i.e., the wall-clock time multiplied by the number of threads, the runs take $3.1$, $4.6$ and $15.4$ hours. The covariance estimate uses a fixed subset of $10{,}000$ persons and adds $6\%$ to $15\%$ to the run. We estimate the sampler bias with coupled chains on all persons. The pairs meet after two transitions on average, and the estimate takes $0.9$ thread-hour, about $6\%$ of the run at ten passes. At $c=32$, the estimated standardized bias is at most $0.1$ in absolute value.

\begin{table}[t]
\centering
\small\setlength{\tabcolsep}{4pt}
\caption{Standard errors in the application of \Cref{sec:application}, by parameter group. Ratio: median over the parameters of the group of the total standard error, from the finite-recursion covariance, over the conventional one, in the runs at $0.1$, $1$ and $10$ passes over the data. Passes: median over the group of the number of passes over the data in the averaging window, after the burn-in, needed for the conventional standard error to be within $10\%$ of the total one. We compute it from the finite-recursion covariance on a grid of window lengths, with the moments of each of the three runs. Reruns: median over the group of the standard deviation of the estimate across $30$ independent reruns from the same pilot, divided by the computational standard error predicted from the reported run.}
\label{tab:sup-ipip-se}
\begin{tabular}{lrrrrrrrrr}
\toprule
 & & \multicolumn{3}{c}{Ratio} & \multicolumn{3}{c}{Passes} & \multicolumn{2}{c}{Reruns} \\
\cmidrule(lr){3-5}\cmidrule(lr){6-8}\cmidrule(lr){9-10}
Group & Size & $0.1$ & $1$ & $10$ & $0.1$ & $1$ & $10$ & $0.1$ & $1$ \\
\midrule
Loadings & 50 & 1.91 & 1.50 & 1.09 & 8.4 & 8.4 & 8.4 & 1.06 & 0.95 \\
Thresholds & 200 & 1.63 & 1.34 & 1.05 & 5.0 & 5.0 & 5.0 & 0.97 & 1.01 \\
Time intensities & 50 & 3.15 & 2.29 & 1.29 & 29.4 & 29.0 & 31.9 & 0.92 & 0.79 \\
Time precisions & 50 & 1.60 & 1.31 & 1.05 & 4.6 & 4.6 & 4.6 & 0.98 & 0.99 \\
Trait correlations & 10 & 1.76 & 1.41 & 1.07 & 6.5 & 6.5 & 6.5 & 1.04 & 0.89 \\
Acquiescence s.d. & 1 & 2.34 & 1.75 & 1.13 & 13.6 & 13.8 & 13.7 & 1.28 & 1.09 \\
Speed s.d. & 1 & 1.69 & 1.35 & 1.05 & 4.9 & 4.9 & 5.0 & 1.13 & 0.86 \\
Trait--speed covariances & 5 & 1.71 & 1.38 & 1.06 & 5.6 & 5.6 & 5.6 & 0.96 & 0.96 \\
\bottomrule
\end{tabular}
\end{table}

\begin{table}[t]
\centering
\small\setlength{\tabcolsep}{4pt}
\caption{The coupled estimate of the sampler bias in the IPIP application as a function of the number of transitions $c$, at the estimate of the run at $10$ passes, from one set of coupled chains on all persons. Unmet: percentage of coupled pairs that have not met after $c$ transitions. The other columns give the largest estimated standardized bias $|\widehat\delta_{N,j}|$ over the parameters of each group. The run uses $c=32$.}
\label{tab:sup-ipip-shiftcurve}
\begin{tabular}{rrrrrrrrrr}
\toprule
$c$ & Unmet & Loading & Threshold & \stackhead{Time\\int.} & \stackhead{Time\\prec.} & \stackhead{Trait\\corr.} & \stackhead{Acq.\\sd} & \stackhead{Speed\\sd} & \stackhead{Trait--\\speed} \\
\midrule
1 & 17.4 & 228 & 69.7 & 8.0 & 6.0 & 159 & 248 & 13.0 & 19.3 \\
2 & 13.5 & 177 & 54.1 & 6.9 & 4.6 & 123 & 192 & 10.1 & 14.8 \\
4 & 8.1 & 106 & 32.7 & 5.1 & 2.9 & 74.1 & 116 & 6.1 & 8.8 \\
8 & 2.9 & 37.9 & 12.0 & 2.7 & 1.1 & 26.8 & 41.6 & 2.2 & 3.1 \\
16 & 0.4 & 5.0 & 1.5 & 0.14 & 0.17 & 3.6 & 5.3 & 0.33 & 0.40 \\
32 & 0.006 & 0.10 & 0.04 & 0.005 & 0.007 & 0.05 & 0.07 & 0.001 & 0.02 \\
\bottomrule
\end{tabular}
\end{table}

In the run at ten passes, the largest trait correlations are those of extraversion with agreeableness ($0.37$) and with openness ($0.22$), and those of neuroticism with conscientiousness ($-0.31$) and with extraversion ($-0.25$). Persons high on openness or neuroticism answer faster, whereas conscientious persons answer more slowly.

Conventional (statistical-only) standard errors are too small at the budgets used in practice (\Cref{tab:sup-ipip-se}). Across the eight groups of parameters, the median ratio of the total (finite-recursion) to the conventional standard error is $1.60$ to $3.15$ at $0.1$ pass, $1.31$ to $2.29$ at one pass and $1.05$ to $1.29$ at ten passes. By the formula of \Cref{subsec:mc-mnl}, the conventional intervals for the median parameter of each group then have asymptotic coverage $47\%$ to $78\%$ at $0.1$ pass, $61\%$ to $87\%$ at one pass and $87\%$ to $94\%$ at ten passes, whereas the intervals from the total standard errors keep the nominal level. Even after ten passes, almost four hours on four threads, the total standard errors of the time intensities are $1.29$ times the conventional ones. Note that, with a sample of this size, all intervals for covariance parameters keep their conclusion about zero at all budgets.

We check the predicted computational error by rerunning the estimator $30$ times from the same pilot at $0.1$ and $1$ pass. With the data fixed, the reruns are draws of the computational error (\Cref{thm:main-distribution}(a)). By group, the median ratio of their standard deviation to the predicted computational standard error lies between $0.79$ and $1.28$.

The coupled estimate measures the sampler bias, and the correction removes it. \Cref{tab:sup-ipip-shiftcurve} gives the largest estimated standardized bias by group and number of transitions, in standard errors of the run at ten passes. It falls from $248$ at one transition to $5.3$ at $16$ and $0.1$ at $32$, and it is largest for the loadings, the trait correlations and the acquiescence standard deviation. To test the correction, we run the estimator at one pass with $16$ transitions, where the largest estimated standardized bias is $3.6$, and compare it with a reference run with $64$ transitions (\Cref{tab:sup-ipip-correction}). Without the correction, $14\%$ of the estimates differ from the reference by more than $1.96$ computational standard errors, among them $58\%$ of the loadings and $40\%$ of the trait correlations. With the correction, $5\%$ do, as expected for an unbiased estimator, with $6\%$ of the loadings and none of the trait correlations. With $12$ transitions, the largest estimated standardized bias is $10$, beyond the range of \Cref{thm:main-feasible}(b), and $16\%$ of the loadings and $30\%$ of the trait correlations remain beyond $1.96$ after the correction. The estimated standardized bias flags such cases without a reference run, and one then increases $c$ (\Cref{subsec:main-inference}).

Finally, a short run tells how long a run must be. From the finite-recursion covariance with the moments of the run, we compute for each parameter the number of passes in the averaging window after which the conventional standard error is within $10\%$ of the total one. As \Cref{subsec:main-limit} predicts, this number differs by group (\Cref{tab:sup-ipip-se}). In the run at one pass, it is $4.6$ to $6.5$ for the thresholds, the time precisions, the trait correlations and the speed parameters, $8.4$ for the loadings, $13.8$ for the acquiescence standard deviation and $29$ for the time intensities. The run at $0.1$ pass, which takes $3.1$ thread-hours, gives almost the same numbers.

\section{Discussion}
\label{sec:conclusion}

Our results extend the inference for averaged stochastic gradient descent of \citet{chenetal2020} from fresh data to a fixed sample with latent variables, and the method of simulated scores of \citet{hajivassilioumcfadden1998} to approximate draws. The theory covers independent observations, an interior parameter with a nonsingular information, a pilot in the basin of the relevant maximizer, a growing burn-in and a budget fixed before the run. There are at least two directions worth exploring in future research. The first is chains that persist across iterations, the usual choice in stochastic approximation with Markov chain Monte Carlo, which need a controlled-Markov analysis \citep{andrieuetal2005,fort2015}. The second is likelihoods that couple observations, as with crossed random effects, which need another batch scheme.

\bibliographystyle{apalike}
\bibliography{references_joe_jbes}

\clearpage
\appendix
\singlespacing
\setcounter{section}{0}
\renewcommand{\thesection}{S\arabic{section}}
\renewcommand{\thesubsection}{S\arabic{section}.\arabic{subsection}}
\makeatletter
\def\theHsection{S\arabic{section}}
\def\theHsubsection{S\arabic{section}.\arabic{subsection}}
\makeatother
\numberwithin{equation}{section}
\renewcommand{\theequation}{S\arabic{section}.\arabic{equation}}
\def\theHequation{S\arabic{section}.\arabic{equation}}
\setcounter{table}{0}
\renewcommand{\thetable}{S\arabic{table}}
\def\theHtable{S\arabic{table}}
\setcounter{figure}{0}
\renewcommand{\thefigure}{S\arabic{figure}}
\def\theHfigure{S\arabic{figure}}
\setcounter{algorithm}{0}
\renewcommand{\thealgorithm}{S\arabic{algorithm}}
\def\theHalgorithm{S\arabic{algorithm}}
\setcounter{assumption}{0}\numberwithin{assumption}{section}\renewcommand{\theassumption}{S\arabic{section}.\arabic{assumption}}\def\theHassumption{S\arabic{section}.\arabic{assumption}}
\setcounter{theorem}{0}\numberwithin{theorem}{section}\renewcommand{\thetheorem}{S\arabic{section}.\arabic{theorem}}\def\theHtheorem{S\arabic{section}.\arabic{theorem}}
\setcounter{proposition}{0}\numberwithin{proposition}{section}\renewcommand{\theproposition}{S\arabic{section}.\arabic{proposition}}\def\theHproposition{S\arabic{section}.\arabic{proposition}}
\setcounter{corollary}{0}\numberwithin{corollary}{section}\renewcommand{\thecorollary}{S\arabic{section}.\arabic{corollary}}\def\theHcorollary{S\arabic{section}.\arabic{corollary}}
\setcounter{lemma}{0}\numberwithin{lemma}{section}\renewcommand{\thelemma}{S\arabic{section}.\arabic{lemma}}\def\theHlemma{S\arabic{section}.\arabic{lemma}}
\setcounter{remark}{0}\numberwithin{remark}{section}\renewcommand{\theremark}{S\arabic{section}.\arabic{remark}}\def\theHremark{S\arabic{section}.\arabic{remark}}
\setcounter{example}{0}\numberwithin{example}{section}\renewcommand{\theexample}{S\arabic{section}.\arabic{example}}\def\theHexample{S\arabic{section}.\arabic{example}}

\begin{center}
{\Large\bfseries Appendix}
\end{center}

\paragraph{Organization.}

We fix the notation and map the proofs in Section~\ref{sec:sup-notation}. Section~\ref{app:sup-main-proofs} proves the results of the paper in their order, and Section~\ref{app:sup-auxiliary} gives the supporting lemmas and the further results that the proofs and the paper cite. In Section~\ref{app:sup-verification} we verify the assumptions for our models and samplers. Section~\ref{sec:sup-mc-design} gives the Monte Carlo designs and further experiments, including a check against the exact maximum likelihood estimator (MLE) on a real panel, and Section~\ref{app:sup-ipip} gives the details of the application. Numbers that begin with S refer to these appendices. We prove every result for a general conditional sampler with score-bias envelope $\varepsilon_N\ge0$, and the exact-draw results are the case $\varepsilon_N=0$.

\section{Notation and map of the proofs}
\label{sec:sup-notation}

In this section, we fix the notation of the proofs and give a map of them. Norms are Euclidean (the operator norm for matrices), and for symmetric matrices, $A\preceq B$ means that $B-A$ is positive semidefinite. \Cref{tab:sup-main-notation} lists the symbols of the paper and where each is defined.

\begin{table}[t]
\centering
\caption{Notation of the paper and where each symbol is defined.}
\label{tab:sup-main-notation}
\small
\begin{tabularx}{\textwidth}{@{}l>{\raggedright\arraybackslash}Xl@{}}
\toprule
Symbol & Meaning & Defined in \\
\midrule
\multicolumn{3}{@{}l}{\emph{Model}}\\
$N$, $Y_i$, $Z_i$, $\theta\in\Theta\subset\R^d$ & number of observations, data, latent variable, parameter & \Cref{sec:introduction}\\
$f_\theta$, $p_\theta$, $\pi_{\theta,i}$ & complete-data and integrated densities, conditional law of $Z_i$ & \Cref{sec:introduction}\\
$s_i$, $g_i$, $V_i$ & complete-data score, integrated score, conditional score covariance & \Cref{sec:introduction,sec:method}\\
$\ell_N$, $h_N$, $\widehat\theta_N$, $J_N$ & integrated log likelihood, its gradient, integrated MLE, observed information & \Cref{sec:introduction,sec:method}\\
$\theta_*$, $J_*$, $\Omega_*$, $V_S$ & pseudo-true value, expected information, score variance, sandwich covariance & \Cref{sec:introduction}\\
$\lambda$ & $\log\sigma$ in the examples and designs, distinct from $\lambda_*$, $\lambda^*$, $\lambda_{\min}$, $\lambda_{\max}$ & \Cref{app:sup-models}\\
\multicolumn{3}{@{}l}{\emph{Algorithm}}\\
$\widetilde\theta_N$, $r$, $\mathcal T_N$ & pilot, trust radius, trust region & \Cref{subsec:estimator}\\
$P$ & preconditioner, fixed before the run & \Cref{subsec:estimator}\\
$m_N$, $r_z$, $c$, $\mathcal K_{\theta,i}$, $\mathcal Q_{k,i}$ & batch size, draws per observation, transitions, kernel, sampler & \Cref{subsec:estimator}\\
$\gamma_k$; $K_N$, $b_N$, $L_N$, $a_N$ & steps; iterations, burn-in, window length, first retained index & \eqref{eq:main-pr-average}\\
$\widehat s_{k,i}$, $H_k$, $\theta_k$, $\bar\theta_N$, $\Delta_k$ & simulated score, stochastic score, iterate, window average, $\theta_k-\widehat\theta_N$ & \Cref{subsec:estimator}\\
$\kappa_N$, $\kappa$ & passes $m_NL_N/N$ in the window, its limit & \Cref{sec:introduction}\\
$\cF_k$, $\E_N$ & past $\sigma$-field; expectation given the data and the pilot & \Cref{sec:uncertainty}\\
$g^{\mathcal Q}_{k,i}$, $\nu_k$, $\xi_k$, $\Gamma_{N,k}$ & sampler mean score, score bias, innovation, covariance of the stochastic score & \Cref{sec:uncertainty}\\
\multicolumn{3}{@{}l}{\emph{Limit theory}}\\
$\mathcal I_{\rm mis}$, $\varpi$ & missing information; $\lim m_N/N$ & \Cref{ass:main-scores}\\
$\Gamma$, $V_C$, $\Sigma_N$ & limit of $\Gamma_{N,k}$, computational covariance, total covariance & \Cref{thm:main-distribution}\\
$\varepsilon_N$, $\bar\nu_N$, $\nu^\circ_N$, $R_N$ & bias envelope, window average of the bias, its deterministic part, remainder & \Cref{ass:main-bias}, \eqref{eq:main-expansion}\\
$\mathrm{Lip}_N$; $\mathcal V$, $\rho$ & Lipschitz constant of the bias; drift function and geometric rate & \Cref{ass:main-bias}(b), \Cref{prop:main-mcmc}\\
$\mathcal K\varphi$, $\mathcal K^t$, $\pi\varphi$ & $\int\varphi(z')\,\mathcal K(\cdot,\mathrm dz')$, $t$ transitions, $\E_\pi\varphi(Z)$ & \Cref{subsec:main-mcmc}\\
$r_*$, $\lambda_*$, $\lambda^*$, $C_h$, $r_0$, $\bar b$, $q$ & constants of the assumptions & \Cref{ass:main-geometry,ass:main-pilot,ass:main-schedule,ass:main-scores}\\
\multicolumn{3}{@{}l}{\emph{Inference}}\\
$n_M$, $M$, $\widehat J$, $\widehat\Omega$, $\widehat\Gamma$, $\widehat V_S$ & plug-in subset and draws, plug-ins & \Cref{subsec:feasible}\\
$\mathcal C_N(J,\Gamma)$, $\widehat\Sigma_N$ & finite-recursion covariance, estimate of $\Sigma_N$ & \Cref{subsec:feasible}\\
$\widehat\nu_i(c,\theta)$, $\tau_i$, $n_v$, $R_v$, $\widehat\nu_N$ & coupled estimate, meeting time, validation set and copies, estimated bias & \Cref{subsec:main-mcmc}\\
$\widehat\delta_{N,j}$, $\check\theta_N$ & standardized bias, bias-corrected estimator & \Cref{subsec:main-inference}\\
\bottomrule
\end{tabularx}
\end{table}

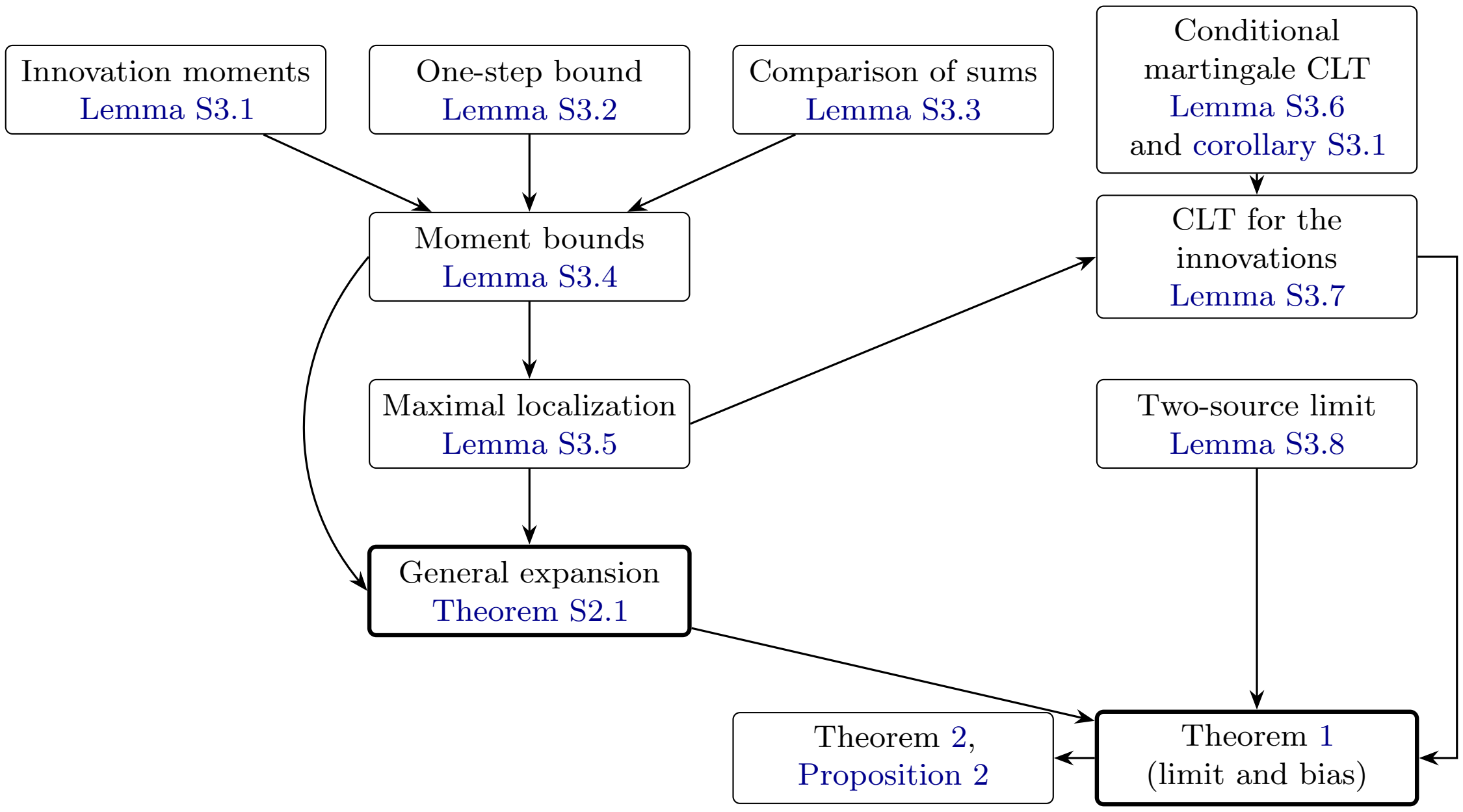
\begin{figure}[ht]
\centering
\begin{tikzpicture}[
  res/.style={draw, rounded corners=2pt, align=center, font=\footnotesize, minimum height=9mm, text width=30mm, fill=white},
  main/.style={res, very thick},
  arr/.style={-{Stealth[length=2mm]}, semithick}]
\node[res] (innov) at (0,0) {Innovation moments\\ \Cref{lem:sup-innovation}};
\node[res] (onestep) at (3.7,0) {One-step bound\\ \Cref{lem:sup-onestep}};
\node[res] (sums) at (7.4,0) {Comparison of sums\\ \Cref{lem:sup-sums}};
\node[res] (cmclt) at (11.1,0) {Conditional\\ martingale CLT\\ \Cref{lem:sup-condmclt-scalar,lem:sup-condmclt}};
\node[res] (moments) at (3.7,-1.7) {Moment bounds\\ \Cref{lem:sup-moments}};
\node[res] (clt) at (11.1,-1.7) {CLT for the innovations\\ \Cref{lem:sup-clt}};
\node[res] (maximal) at (3.7,-3.4) {Maximal localization\\ \Cref{lem:sup-maximal}};
\node[res] (two) at (11.1,-3.4) {Two-source limit\\ \Cref{lem:sup-twosource}};
\node[main] (exp) at (3.7,-5.1) {General expansion\\ \Cref{thm:sup-expansion}};
\node[main] (t2) at (11.1,-6.8) {Theorem~\ref{thm:main-distribution}\\ (limit and bias)};
\node[res] (t3) at (7.4,-6.8) {Theorem~\ref{thm:main-feasible},\\ \Cref{prop:main-bias-diagnostic}};
\draw[arr] (innov) -- (moments);
\draw[arr] (onestep) -- (moments);
\draw[arr] (sums) -- (moments);
\draw[arr] (moments) -- (maximal);
\draw[arr] (moments.west) to[bend right=40] (exp.west);
\draw[arr] (maximal) -- (exp);
\draw[arr] (cmclt) -- (clt);
\draw[arr] (maximal.east) -- (clt.west);
\draw[arr] (clt.east) -- ++(4mm,0) |- (t2.east);
\draw[arr] (two) -- (t2);
\draw[arr] (exp) -- (t2);
\draw[arr] (t2) -- (t3);
\end{tikzpicture}
\caption{Map of the proofs: the core chain of results. Boxes with a thick border are the main limit results. The finite-recursion and any-window results (\Cref{prop:main-covariance}, \Cref{thm:sup-any-window}) use the recursion bounds of the first two rows and the conditional martingale central limit theorem (CLT).}
\label{fig:sup-proof-map}
\end{figure}

\paragraph{Map of the proofs.} All limit theorems of the paper rest on the general expansion of \Cref{thm:sup-expansion}. The expansion writes the window average as the MLE plus an average of stochastic-score errors and a small remainder. Its proof uses five bounds on the recursion, and two central limit theorems then give the limit distributions. \Cref{fig:sup-proof-map} shows this chain of results. We prove the expansion in Section~\ref{app:sup-general-expansion}, and the lemmas in Sections~\ref{app:sup-lemmas}--\ref{app:sup-limits}.

\paragraph{Sequences and normalization.} All quantities of the budget are sequences indexed by $N$, i.e., the batch size $m_N$, the number of iterations $K_N$, the burn-in $b_N$, the first retained index $a_N=b_N+1$ and the window length $L_N=K_N-b_N$. The number of latent draws per observation $r_z$ is fixed. The results hold along any joint path of $(N,m_N,L_N)$ that satisfies the assumptions. The integrated log likelihood $\ell_N$ and the full-sample score $h_N$ are averages over the $N$ observations, whereas the stochastic score $H_{k+1}$ is an average over the $m_N$ observations of the batch. The pseudo-true value is $\theta_*$, and the population information and score variance at $\theta_*$ are $J_*$ and $\Omega_*$, respectively. The limit of the stochastic-score covariance is $\Gamma$. Then $V_S=J_*^{-1}\Omega_*J_*^{-1}$ and $V_C=J_*^{-1}\Gamma J_*^{-1}$. A plain $J$ denotes a generic positive definite matrix, as in the finite-recursion covariance $\mathcal C_N(J,\Gamma)$.

\paragraph{Recursion and information convention.} The recursion starts at the pilot, $\theta_0=\widetilde\theta_N$, and update $k+1$ uses the batch $\mathcal B_{k+1}$ and the draws of iteration $k+1$,
$$
\theta_{k+1}=\Pi_{\mathcal T_N}\{\theta_k+\gamma_{k+1}H_{k+1}(\theta_k)\},
\qquad
\bar\theta_N=\frac1{L_N}\sum_{k=a_N}^{K_N}\theta_k .
$$
Each object attached to update $k+1$ (the batch, the kernel, the score bias and the innovation) carries the index $k+1$ and is evaluated at the current iterate $\theta_k$. The integrated score is $h_N=\nabla\ell_N$, and the observed information is $J_N=-\nabla h_N(\widehat\theta_N)\succ0$. We write $\Delta_k=\theta_k-\widehat\theta_N$ for the recursion error. In a neighborhood of $\widehat\theta_N$,
$$
h_N(\theta)=-J_N(\theta-\widehat\theta_N)+R_h(\theta),\qquad\|R_h(\theta)\|\le C_h\|\theta-\widehat\theta_N\|^2 .
$$
We use this sign convention throughout. In particular, the sampler bias is $+J_N^{-1}\bar\nu_N$.

\paragraph{Filtration.} Let $\cF_{N,0}$ be generated by the data and the pilot, and $\cF_{N,k}$ by $\cF_{N,0}$, the batches $\mathcal B_1,\ldots,\mathcal B_k$ and the latent draws of iterations $1,\ldots,k$. We write $\E_N$, $\Pr_N$ and $\Var_N$ for conditional expectation, probability and variance given $\cF_{N,0}$, that is, over the computational randomness.

\paragraph{The sampler.} At update $k+1$, the sampler returns, for each observation $i\in\mathcal B_{k+1}$, a simulated score $\widehat s_{k+1,i}(\theta_k)$ that may depend on $\cF_{N,k}$. Given $\cF_{N,k}$ and the batch, the simulated scores are independent across observations. The mean score of the sampler, its conditional covariance and its bias are
\begin{align*}
&g^{\mathcal Q}_{k+1,i}(\theta)=\E_N\{\widehat s_{k+1,i}(\theta)\mid\cF_{N,k}\},
\qquad
V^{\mathcal Q}_{k+1,i}(\theta)=\Var_N\{\widehat s_{k+1,i}(\theta)\mid\cF_{N,k}\},\\
&\nu_{k+1}(\theta)=\frac1N\sum_{i=1}^N\{g^{\mathcal Q}_{k+1,i}(\theta)-g_i(\theta)\},
\end{align*}
and $\Gamma_{N,k+1}(\theta)$ is computed from $g^{\mathcal Q}_{k+1,i}$ and $V^{\mathcal Q}_{k+1,i}$ as in \Cref{sec:uncertainty}. The proofs use only these moments, the $q$th moments of Assumption~\ref{ass:main-scores}(a) and the bias. Hence we write them for a single simulated score per observation. The draw-based score \eqref{eq:main-draw-score} averages $r_z$ draws that are independent given $\cF_{N,k}$ and the batch. It is therefore one draw from the product kernel $\mathcal Q^{\otimes r_z}_{k+1,i}$, with mean $\int s_i\,\mathrm d\mathcal Q_{k+1,i}$ and covariance $r_z^{-1}\Var_{\mathcal Q_{k+1,i}}(s_i)$. By Minkowski's inequality, its central $q$th moment is at most that of one draw. Exact draws are the case $\mathcal Q_{k+1,i}(\theta,\cdot)=\pi_{\theta,i}$, with $g^{\mathcal Q}_{k+1,i}=g_i$ and $V^{\mathcal Q}_{k+1,i}=V_i/r_z$. The innovation
$$
\xi_{k+1}=H_{k+1}(\theta_k)-h_N(\theta_k)-\nu_{k+1}(\theta_k)
$$
satisfies $\E_N(\xi_{k+1}\mid\cF_{N,k})=0$ and $\Var_N(\xi_{k+1}\mid\cF_{N,k})=\Gamma_{N,k+1}(\theta_k)/m_N$. At a fixed point, we write $H_{k+1}(\theta)$ for the stochastic score computed with the sampler at $\theta$, and $\xi_{k+1}(\theta)=H_{k+1}(\theta)-h_N(\theta)-\nu_{k+1}(\theta)$. We apply all lemmas at the $\cF_{N,k}$-measurable point $\theta=\theta_k$. The average bias over the window is $\bar\nu_N=L_N^{-1}\sum_{k=a_N}^{K_N}\nu_{k+1}(\theta_k)$, and $\Gamma$ is the probability limit of $L_N^{-1}\sum_{k=a_N}^{K_N}\Gamma_{N,k+1}(\widehat\theta_N)$. For exact draws, $\nu_{k+1}\equiv0$, $\varepsilon_N=0$ and $\Gamma_{N,k+1}=\Gamma_N$ for all $k$. Hence all results below cover the exact case with $\varepsilon_N=0$.

\paragraph{Constants and events.} Fix $\eta>0$. By Assumptions~\ref{ass:main-geometry}, \ref{ass:main-pilot} and~\ref{ass:main-scores}, there are $M_0<\infty$ and an event $\mathcal E_N\in\cF_{N,0}$ with $\Pr\{\mathcal E_N\}\ge1-\eta$ for all $N$ sufficiently large, on which the conclusions of Assumption~\ref{ass:main-geometry}(b) hold, $\|\widetilde\theta_N-\widehat\theta_N\|\le r_0$, and the empirical moment bounds of Assumption~\ref{ass:main-scores} hold with constant $M_0$. On $\mathcal E_N$, $C$ denotes a generic constant that depends only on $M_0$, $q$, $\alpha$, $\gamma_0$, $k_0$, $\lambda_*$, $\lambda^*$, $C_h$, $r_*$, $r$, $r_0$, and that may change values each time it appears. We prove a statement $X_N=o_p(x_N)$ by showing $\Pr\{\|X_N\|>\delta x_N,\ \mathcal E_N\}\to0$ for each $\delta>0$ and then letting $\eta\downarrow0$.

The kernels $\mathcal Q_{k+1,i}$ may depend on the past through $\cF_{N,k}$. Hence we read the bounds in Assumption~\ref{ass:main-scores} as follows. There is an $\cF_{N,0}$-measurable $O_p(1)$ variable that bounds the empirical moments of Assumption~\ref{ass:main-scores}(a) for every $k$, and the bias bound $\sup_{k}\sup_{\theta\in\mathcal T_N}\|\nu_{k+1}(\theta)\|\le\varepsilon_N$ of Assumption~\ref{ass:main-bias}(a) holds on $\mathcal E_N$. We include both in the definition of $\mathcal E_N$. Exact draws satisfy the bias bound with $\varepsilon_N=0$. For exact draws, and for kernels that are $\cF_{N,0}$-measurable functions of $\theta$ (e.g., the restarted chains of Section~\ref{app:sup-models}), this reading is the assumption as stated. Note that the proofs use Assumption~\ref{ass:main-scores} only on $\mathcal E_N$. When we use Assumption~\ref{ass:main-bias}(b), we also include in $\mathcal E_N$ the event on which its Lipschitz bound holds, which is $\cF_{N,0}$-measurable.

\paragraph{Geometry of the trust region.} On $\mathcal E_N$, $\widehat\theta_N\in\operatorname{int}\ThetaSet$ and $\|\widetilde\theta_N-\widehat\theta_N\|\le r_0<r$. Hence $\widehat\theta_N\in\mathcal T_N$. Moreover, $\mathcal T_N\subset\overline B(\widehat\theta_N,r+r_0)\subset B(\widehat\theta_N,r_*)\subset\operatorname{int}\ThetaSet$. It follows that $\mathcal T_N=\overline B(\widetilde\theta_N,r)$ and $B(\widehat\theta_N,d_0)\subset\mathcal T_N$ with $d_0=r-r_0>0$. All iterates lie in $\mathcal T_N$, the pilot by construction and later iterates by the projection. The window average $\bar\theta_N$ is a convex combination of iterates, and therefore it also lies in the convex set $\mathcal T_N$.

\paragraph{Asymptotic notation and symbols.} For random vectors $X_N$ and positive numbers $x_N,y_N$, $X_N=O_p(x_N)$ and $X_N=o_p(x_N)$ denote the usual stochastic orders, $x_N\lesssim y_N$ means $x_N\le Cy_N$, and $x_N\asymp y_N$ means both $x_N\lesssim y_N$ and $y_N\lesssim x_N$. The moment exponent is $q\ge4$ (Assumption~\ref{ass:main-scores}). Note that $\alpha q/2>1$, since $\alpha>1/2$. This is the only link between $q$ and $\alpha$ in the proofs. For a symmetric matrix $J$ and $0\le s\le k$, we write $\mathcal J_{s,k}(J)=\prod_{\ell=s+1}^k(I-\gamma_\ell J)$ for the product of the step factors, with $\mathcal J_{k,k}(J)=I$. The factors are polynomials in $J$, and therefore they commute.

\section{Proofs of the main results}
\label{app:sup-main-proofs}

We prove the results of Sections~\ref{sec:main-results} and~\ref{sec:inference} in their order. The proofs use the supporting results of Section~\ref{app:sup-auxiliary} and, for our models and samplers, the verification of Section~\ref{app:sup-verification}.

\subsection{Mean and covariance of the stochastic score}
\label{app:sup-covariance}

\begin{proof}[Proof of \eqref{eq:main-score-moments}]
Fix $\theta$ and $k$, condition on $\cF_k$ throughout, and write $H=H_{k+1}(\theta)$, $\mathcal B=\mathcal B_{k+1}$, $g^{\mathcal Q}_i=g^{\mathcal Q}_{k+1,i}(\theta)$, $V^{\mathcal Q}_i=V^{\mathcal Q}_{k+1,i}(\theta)$ and $h^{\mathcal Q}=N^{-1}\sum_{i=1}^Ng^{\mathcal Q}_i=h_N(\theta)+\nu_{k+1}(\theta)$.

\textit{Step 1: given the batch.} Given $\mathcal B$, the simulated scores $\widehat s_{k+1,i}(\theta)$, $i\in\mathcal B$, are independent with means $g^{\mathcal Q}_i$ and covariances $V^{\mathcal Q}_i$, so
$$
\E(H\mid\mathcal B)=\frac1{m_N}\sum_{i\in\mathcal B}g^{\mathcal Q}_i,
\qquad
\operatorname{Var}(H\mid\mathcal B)=\frac1{m_N^2}\sum_{i\in\mathcal B}V^{\mathcal Q}_i .
$$

\textit{Step 2: over the batch.} The batch is a simple random sample of $m_N$ of the $N$ observations, so $\Pr(i\in\mathcal B)=m_N/N$ and \citep[Chapter~2]{cochran1977}
\begin{align*}
\E\{\E(H\mid\mathcal B)\}&=h^{\mathcal Q}=h_N(\theta)+\nu_{k+1}(\theta),
\qquad
\operatorname{Var}\{\E(H\mid\mathcal B)\}=\Bigl(1-\frac{m_N}N\Bigr)\frac{S^{\mathcal Q}_{N,k+1}}{m_N},\\
\E\{\operatorname{Var}(H\mid\mathcal B)\}&=\frac1{m_N^2}\sum_{i=1}^N\frac{m_N}NV^{\mathcal Q}_i=\frac{\overline V^{\mathcal Q}_{N,k+1}}{m_N} .
\end{align*}

\textit{Step 3: total variance.}
$$
\operatorname{Var}(H)=\operatorname{Var}\{\E(H\mid\mathcal B)\}+\E\{\operatorname{Var}(H\mid\mathcal B)\}
=\frac1{m_N}\Bigl\{\Bigl(1-\frac{m_N}N\Bigr)S^{\mathcal Q}_{N,k+1}+\overline V^{\mathcal Q}_{N,k+1}\Bigr\}.
$$
The two terms are the covariances of $\E(H\mid\mathcal B)-h^{\mathcal Q}$ and $H-\E(H\mid\mathcal B)$, which are uncorrelated. For exact draws $g^{\mathcal Q}_i=g_i$ and $V^{\mathcal Q}_i=V_i/r_z$, which gives the exact-draw $\Gamma_N$ of \Cref{sec:uncertainty}.
\end{proof}

\subsection{The Polyak--Juditsky-type expansion}
\label{app:sup-general-expansion}

The expansion \eqref{eq:main-expansion} is \Cref{thm:sup-expansion} below, stated for a general sampler with bias envelope $\varepsilon_N$. Step~7 of its proof gives the statements for exact draws. The conditional mean and covariance of the innovations are given by \eqref{eq:main-score-moments}, their trace is bounded by Assumption~\ref{ass:main-scores}(a) (\Cref{lem:sup-innovation}), and the inactivity of the projection is \Cref{lem:sup-maximal}.

The algebra of the proof borrows from \citet{polyakjuditsky1992} and its nonasymptotic version in \citet{chenetal2020}. The novelty is the combination of features we handle.
The original proofs assume a fixed objective, unbiased stochastic gradients, a fixed starting point, a globally stable recursion and a stream of fresh observations. Our setting relaxes each of these assumptions. First, our objective is the sample log likelihood $\ell_N$, whose maximizer $\widehat\theta_N$ and curvature $J_N$ change with $N$. Hence the linearization and the bounds on the weights must hold uniformly in $N$. Second, the simulated scores are biased. The window average of the score bias therefore enters the leading term as $J_N^{-1}\bar\nu_N$, the bias envelope enters the curvature term as $\varepsilon_N^2$, and the remainder is $o_p\{(m_NL_N)^{-1/2}+\varepsilon_N\}$. Third, the pilot is at a distance of order one from $\widehat\theta_N$, and its error must be forgotten on the scale $N^{-1/2}$. This is the burn-in condition of Assumption~\ref{ass:main-schedule}. Fourth, the likelihood is only locally concave near $\widehat\theta_N$. Hence we project the recursion onto the trust region, and the averaging identity holds once the projection is inactive on the window (\Cref{lem:sup-maximal}). Finally, the sample is reused. The innovations are therefore martingale differences only given the data, and the limit of their average requires a martingale central limit theorem conditional on the data (Section~\ref{app:sup-condmclt}). 
Earlier work treats these features one at a time. \citet{chenetal2026slim} treat revisited samples and inconsistent starting points, \citet{kushneryin2003} projected recursions with asymptotically negligible bias, and \citet{karimietal2019} give nonasymptotic bounds for biased gradients. Our version of the expansion combines them and keeps a bias of the order of the standard error as an explicit term. It uses the likelihood only through \Cref{ass:main-geometry}. Hence it holds for the maximizer of any sample-average objective whose gradients for the observations are simulated, possibly with bias.

\begin{theorem}[General expansion]
\label{thm:sup-expansion}
Under Assumptions~\ref{ass:main-geometry}, \ref{ass:main-pilot}, \ref{ass:main-schedule}, \ref{ass:main-scores} and~\ref{ass:main-bias}(a), with probability tending to one the projection is inactive on the retained window and
$$
\bar\theta_N-\widehat\theta_N=J_N^{-1}\Bigl\{\frac1{L_N}\sum_{k=a_N}^{K_N}\xi_{k+1}+\bar\nu_N\Bigr\}+R_N,
\qquad\|R_N\|=o_p\{(m_NL_N)^{-1/2}+\varepsilon_N\}.
$$
\end{theorem}

\begin{proof}
Write $a=a_N$, $K=K_N$, $L=L_N$, $m=m_N$ and $\varepsilon=\varepsilon_N$, and let $\mathcal A_N$ be the event that the projection is inactive on the retained window. By \Cref{lem:sup-maximal}, $\Pr(\mathcal A_N)\to1$.

\textit{Step 1: one update.} On $\mathcal A_N$, for $a\le k\le K$, $\Delta_{k+1}=\Delta_k+\gamma_{k+1}H_{k+1}(\theta_k)$. Inserting
$$
H_{k+1}(\theta_k)=h_N(\theta_k)+\nu_{k+1}(\theta_k)+\xi_{k+1},
\qquad
h_N(\theta_k)=-J_N\Delta_k+R_h(\theta_k),
$$
gives
\begin{align}
\Delta_{k+1}&=(I-\gamma_{k+1}J_N)\Delta_k+\gamma_{k+1}\bigl\{\xi_{k+1}+\nu_{k+1}(\theta_k)+R_h(\theta_k)\bigr\},\notag\\
J_N\Delta_k&=\xi_{k+1}+\nu_{k+1}(\theta_k)+R_h(\theta_k)-\frac{\Delta_{k+1}-\Delta_k}{\gamma_{k+1}} .
\label{eq:sup-exp-step}
\end{align}

\textit{Step 2: the window average.} Since $\bar\theta_N-\widehat\theta_N=L^{-1}\sum_{k=a}^K\Delta_k$, the average of \eqref{eq:sup-exp-step} over the window is
$$
\begin{gathered}
J_N(\bar\theta_N-\widehat\theta_N)=\frac1L\sum_{k=a}^K\xi_{k+1}+\bar\nu_N+R_{N,1}-R_{N,2},\\
R_{N,1}=\frac1L\sum_{k=a}^KR_h(\theta_k),
\qquad
R_{N,2}=\frac1L\sum_{k=a}^K\frac{\Delta_{k+1}-\Delta_k}{\gamma_{k+1}} .
\end{gathered}
$$
Shifting the index of the first sum,
\begin{align}
\sum_{k=a}^K\frac{\Delta_{k+1}-\Delta_k}{\gamma_{k+1}}
&=\sum_{k=a+1}^{K+1}\frac{\Delta_k}{\gamma_k}-\sum_{k=a}^K\frac{\Delta_k}{\gamma_{k+1}}\notag\\
&=\frac{\Delta_{K+1}}{\gamma_{K+1}}-\frac{\Delta_a}{\gamma_{a+1}}-\sum_{k=a+1}^K\Bigl(\frac1{\gamma_{k+1}}-\frac1{\gamma_k}\Bigr)\Delta_k .
\label{eq:sup-exp-abel}
\end{align}
Multiplying by $J_N^{-1}$, with $\|J_N^{-1}\|\le\lambda_*^{-1}$ (Assumption~\ref{ass:main-geometry}(b)),
$$
\begin{gathered}
\bar\theta_N-\widehat\theta_N=J_N^{-1}\Bigl\{\frac1L\sum_{k=a}^K\xi_{k+1}+\bar\nu_N\Bigr\}+R_N,\\
R_N=J_N^{-1}(R_{N,1}-R_{N,2}),
\qquad
\|R_N\|\le\frac{\|R_{N,1}\|+\|R_{N,2}\|}{\lambda_*} .
\end{gathered}
$$
It remains to bound $\E_N\|R_{N,1}\|$ and $\E_N\|R_{N,2}\|$ on $\mathcal E_N$.

\textit{Step 3: the errors on the window.} By \Cref{lem:sup-moments} with $s=1,2$, on $\mathcal E_N$,
$$
\E_N\|\Delta_k\|^s\le C\bigl\{p_k^s+(\gamma_k/m)^{s/2}+\varepsilon^s\bigr\},
\qquad
p_k=\exp\Bigl(-\frac{\lambda_*}{4q}\sum_{j=1}^k\gamma_j\Bigr)r_0 .
$$
Since $b_N/K\to\bar b\in(0,1)$ (Assumption~\ref{ass:main-schedule}),
\begin{equation}
a\asymp L\asymp K,
\qquad
\gamma_a\asymp\gamma_{K+1}\asymp K^{-\alpha},
\qquad
\sum_{j=1}^a\gamma_j\asymp K^{1-\alpha},
\qquad
L\gamma_a\asymp L\gamma_{K+1}\asymp K^{1-\alpha}\to\infty .
\label{eq:sup-exp-schedule}
\end{equation}
For $k\ge a$, with $c>0$ a constant,
$$
p_k\le r_0\exp\Bigl(-\frac c2K^{1-\alpha}\Bigr)\exp\Bigl(-\frac c2K^{1-\alpha}\Bigr)=o(N^{-1/2})\,o(K^{-\alpha/2})=o\bigl\{(\gamma_{K+1}/m)^{1/2}\bigr\}.
$$
The first factor is $o(N^{-1/2})$ by the burn-in condition of Assumption~\ref{ass:main-schedule}, the second is $o(K^{-\alpha/2})$, and $m\le N$. Since $\gamma_k\ge\gamma_{K+1}$, uniformly for $a\le k\le K+1$,
\begin{equation}
\E_N\|\Delta_k\|\le C\bigl\{(\gamma_k/m)^{1/2}+\varepsilon\bigr\},
\qquad
\E_N\|\Delta_k\|^2\le C\bigl(\gamma_k/m+\varepsilon^2\bigr).
\label{eq:sup-exp-moments}
\end{equation}

\textit{Step 4: the boundary terms of \eqref{eq:sup-exp-abel}.} By \eqref{eq:sup-exp-moments}, \eqref{eq:sup-exp-schedule} and $\gamma_{a+1}\ge\gamma_a/2^\alpha$,
\begin{align*}
\frac{\E_N\|\Delta_a\|}{L\gamma_{a+1}}
&\le\frac C{L\gamma_a}\Bigl\{\Bigl(\frac{\gamma_a}m\Bigr)^{1/2}+\varepsilon\Bigr\}
=C\Bigl\{\frac1{(mL)^{1/2}}\,\frac1{(L\gamma_a)^{1/2}}+\frac\varepsilon{L\gamma_a}\Bigr\}\\
&=(mL)^{-1/2}\,O\bigl(K^{-(1-\alpha)/2}\bigr)+\varepsilon\,O\bigl(K^{-(1-\alpha)}\bigr).
\end{align*}
The same bound holds for $\E_N\|\Delta_{K+1}\|/(L\gamma_{K+1})$, since $L\gamma_{K+1}\asymp K^{1-\alpha}$.

\textit{Step 5: the sum of \eqref{eq:sup-exp-abel}.} By the mean value theorem,
$$
0\le\frac1{\gamma_{k+1}}-\frac1{\gamma_k}=\frac{(k+1+k_0)^\alpha-(k+k_0)^\alpha}{\gamma_0}\le\frac\alpha{\gamma_0}(k+k_0)^{\alpha-1}\le Ck^{\alpha-1}.
$$
On the window $k\asymp K$ and $\gamma_k\asymp K^{-\alpha}$, so by \eqref{eq:sup-exp-moments}
\begin{align*}
\frac1L\sum_{k=a+1}^K\Bigl(\frac1{\gamma_{k+1}}-\frac1{\gamma_k}\Bigr)\E_N\|\Delta_k\|
&\le\frac CL\sum_{k=a+1}^KK^{\alpha-1}\bigl(K^{-\alpha/2}m^{-1/2}+\varepsilon\bigr)
\le C\bigl(K^{\alpha/2-1}m^{-1/2}+K^{\alpha-1}\varepsilon\bigr)\\
&=(mL)^{-1/2}\,O\bigl(K^{-(1-\alpha)/2}\bigr)+\varepsilon\,O\bigl(K^{-(1-\alpha)}\bigr).
\end{align*}

\textit{Step 6: the curvature term.} By $\|R_h(\theta)\|\le C_h\|\theta-\widehat\theta_N\|^2$ and \eqref{eq:sup-exp-moments},
$$
\E_N\|R_{N,1}\|\le\frac{C_h}L\sum_{k=a}^K\E_N\|\Delta_k\|^2\le C\Bigl(\frac{\gamma_a}m+\varepsilon^2\Bigr)
=(mL)^{-1/2}\,O\bigl(K^{1/2-\alpha}m^{-1/2}\bigr)+\varepsilon\,O(\varepsilon),
$$
since $(\gamma_a/m)(mL)^{1/2}=\gamma_aL^{1/2}m^{-1/2}\asymp K^{1/2-\alpha}m^{-1/2}$.

\textit{Step 7: conclusion.} By \eqref{eq:sup-exp-abel} and Steps~4--6, on $\mathcal E_N$,
\begin{align*}
\E_N\|R_{N,1}\|+\E_N\|R_{N,2}\|
&\le C\Bigl[(mL)^{-1/2}\bigl\{K^{-(1-\alpha)/2}+K^{1/2-\alpha}m^{-1/2}\bigr\}+\varepsilon\bigl\{K^{-(1-\alpha)}+\varepsilon\bigr\}\Bigr]\\
&=o(x_N),
\qquad x_N=(mL)^{-1/2}+\varepsilon,
\end{align*}
because $\alpha\in(1/2,1)$ and $\varepsilon\to0$. Since $\mathcal E_N\in\cF_{N,0}$, Markov's inequality gives, for every $\delta>0$,
$$
\Pr(\|R_N\|>\delta x_N)\le\Pr(\mathcal A_N^c)+\Pr(\mathcal E_N^c)+\E\Bigl\{\ind_{\mathcal E_N}\frac{\E_N\|R_{N,1}\|+\E_N\|R_{N,2}\|}{\lambda_*\delta x_N}\Bigr\}\le\eta+o(1),
$$
and $\eta$ is arbitrary. Hence $\|R_N\|=o_p(x_N)$. For exact draws $\varepsilon=0$ and $\nu_{k+1}\equiv0$. The innovations are martingale differences. Hence, by \Cref{lem:sup-innovation}
$$
\E_N\Bigl\|\frac1L\sum_{k=a}^K\xi_{k+1}\Bigr\|^2=\frac1{L^2}\sum_{k=a}^K\E_N\|\xi_{k+1}\|^2\le\frac C{mL},
$$
which gives $\bar\theta_N-\widehat\theta_N=O_p\{(mL)^{-1/2}\}$.
\end{proof}

\subsection{Proof of Theorem 1}
\label{app:sup-thm2}

\begin{proof}[Proof of Theorem~\ref{thm:main-distribution}]
\textit{Step 1: the two errors.} Let
$$
\mathcal X_N=\sqrt N(\widehat\theta_N-\theta_*),
\quad
\mathcal M_N=\Bigl(\frac{m_N}{L_N}\Bigr)^{1/2}\sum_{k=a_N}^{K_N}\xi_{k+1},
\quad
\mathcal Y_N=J_N^{-1}\mathcal M_N,
\quad
n^\star_N=\min(N,m_NL_N).
$$
Since $L_N^{-1}\sum_k\xi_{k+1}=(m_NL_N)^{-1/2}\mathcal M_N$, \Cref{thm:sup-expansion} gives
\begin{align}
\bar\theta_N-\theta_*
&=(\widehat\theta_N-\theta_*)+(\bar\theta_N-\widehat\theta_N)\notag\\
&=N^{-1/2}\mathcal X_N+(m_NL_N)^{-1/2}\mathcal Y_N+J_N^{-1}\bar\nu_N+R_N,
\qquad
\|R_N\|=o_p\bigl\{(m_NL_N)^{-1/2}+\varepsilon_N\bigr\}.
\label{eq:sup-thm2-identity}
\end{align}

\textit{Step 2: the joint limit in (a).} $\mathcal X_N$ is $\cF_{N,0}$-measurable, so \Cref{lem:sup-clt} with $W_N=\mathcal X_N$ and Assumption~\ref{ass:main-geometry}(a) give, for all $u,v\in\R^d$,
$$
\E\exp(\mathrm iu^{\trans}\mathcal M_N+\mathrm iv^{\trans}\mathcal X_N)
=e^{-u^{\trans}\Gamma u/2}\,\E\exp(\mathrm iv^{\trans}\mathcal X_N)+o(1)
=e^{-u^{\trans}\Gamma u/2}\,e^{-v^{\trans}V_Sv/2}+o(1).
$$
By L\'evy's continuity theorem, $(\mathcal X_N,\mathcal M_N)\Rightarrow(\mathcal X,\mathcal M)$ with $\mathcal X\sim\mathcal N(0,V_S)$ and $\mathcal M\sim\mathcal N(0,\Gamma)$ independent. Since $J_N\to_pJ_*$, Slutsky's theorem gives
\begin{equation}
(\mathcal X_N,\mathcal Y_N)\Rightarrow(\mathcal X,\mathcal Y),
\qquad
\mathcal Y=J_*^{-1}\mathcal M\sim\mathcal N(0,V_C),
\qquad
V_C=J_*^{-1}\Gamma J_*^{-1},
\label{eq:sup-thm2-joint}
\end{equation}
with $\mathcal X$ and $\mathcal Y$ independent. If $\sqrt{m_NL_N}\,\varepsilon_N=O(1)$, \eqref{eq:sup-thm2-identity} gives
\begin{equation}
\begin{gathered}
\sqrt{m_NL_N}\bigl(\bar\theta_N-\widehat\theta_N-J_N^{-1}\bar\nu_N\bigr)=\mathcal Y_N+\mathcal R_N,\\
\|\mathcal R_N\|=\sqrt{m_NL_N}\,\|R_N\|=o_p\bigl(1+\sqrt{m_NL_N}\,\varepsilon_N\bigr)=o_p(1).
\end{gathered}
\label{eq:sup-thm2-comp}
\end{equation}

\textit{Step 3: the conditional limit in (a).} Fix $u\in\R^d$ and let
$$
\varphi_N(v)=\E\bigl\{e^{\mathrm iv^{\trans}\mathcal M_N}\bigm|\cF_{N,0}\bigr\},
\quad
\psi_N(u)=\E\bigl\{e^{\mathrm iu^{\trans}(\mathcal Y_N+\mathcal R_N)}\bigm|\cF_{N,0}\bigr\},
\quad
u_N=J_N^{-1}u,
\quad
u_*=J_*^{-1}u .
$$
Since $J_N$ is symmetric and $\cF_{N,0}$-measurable, $u^{\trans}\mathcal Y_N=u_N^{\trans}\mathcal M_N$, and $u_*^{\trans}\Gamma u_*=u^{\trans}V_Cu$. With $|e^{\mathrm ix}-e^{\mathrm iy}|\le\min(2,|x-y|)$,
\begin{align*}
\bigl|\psi_N(u)-e^{-u^{\trans}V_Cu/2}\bigr|
&\le\bigl|\psi_N(u)-\varphi_N(u_N)\bigr|+\bigl|\varphi_N(u_N)-\varphi_N(u_*)\bigr|+\bigl|\varphi_N(u_*)-e^{-u_*^{\trans}\Gamma u_*/2}\bigr|\\
&\le\E\bigl\{\min(2,\|u\|\,\|\mathcal R_N\|)\bigm|\cF_{N,0}\bigr\}+\|u_N-u_*\|\,\E\bigl(\|\mathcal M_N\|\bigm|\cF_{N,0}\bigr)\\
&\qquad+\bigl|\varphi_N(u_*)-e^{-u_*^{\trans}\Gamma u_*/2}\bigr| .
\end{align*}
The first term tends to zero in probability because its expectation does, by \eqref{eq:sup-thm2-comp} and bounded convergence. The second does because $\E(\|\mathcal M_N\|^2\mid\cF_{N,0})\le C$ on $\mathcal E_N$ (Step~1 of the proof of \Cref{lem:sup-clt}) and $J_N\to_pJ_*$. The third does by \Cref{lem:sup-clt}. Since $\Pr(\mathcal E_N^c)\le\eta$ with $\eta$ arbitrary, $\psi_N(u)\to_p\varphi(u)=e^{-u^{\trans}V_Cu/2}$ for every $u$.

Let $F_N$ be the conditional law of $\mathcal Y_N+\mathcal R_N$ given $\cF_{N,0}$ and, for $\delta>0$ and $j\le d$,
$$
I_N(\delta,j)=\int_{-\delta}^{\delta}\bigl|\psi_N(te_j)-\varphi(te_j)\bigr|\,\mathrm dt,
\qquad
\E I_N(\delta,j)=\int_{-\delta}^{\delta}\E\bigl|\psi_N(te_j)-\varphi(te_j)\bigr|\,\mathrm dt\to0,
$$
by Fubini's theorem and bounded convergence. Every subsequence has a further subsequence along which, almost surely, $\psi_N(u)\to\varphi(u)$ for all $u\in\mathbb Q^d$ and $I_N(\delta,j)\to0$ for all rational $\delta>0$ and all $j$. Along it, the truncation inequality \citep[Section~26]{billingsley1995} gives
$$
F_N\bigl\{|x_j|\ge2/\delta\bigr\}\le\frac1\delta\int_{-\delta}^{\delta}\bigl\{1-\operatorname{Re}\psi_N(te_j)\bigr\}\,\mathrm dt
\le\frac1\delta\int_{-\delta}^{\delta}\bigl\{1-\varphi(te_j)\bigr\}\,\mathrm dt+\frac{I_N(\delta,j)}\delta .
$$
The first term tends to zero as $\delta\downarrow0$ and the second as $N\to\infty$. Hence the laws $F_N$ are tight. Every limit point has characteristic function $\varphi$ on $\mathbb Q^d$, hence everywhere, so $F_N\Rightarrow\mathcal N(0,V_C)$, and P\'olya's theorem gives $\sup_x|F_N(x)-\Phi_{V_C}(x)|\to0$, since $\Phi_{V_C}$ is continuous. The supremum therefore tends to zero in probability along the whole sequence, which is (a).

\textit{Step 4: part (b).} Since $\Sigma_N\succeq N^{-1}V_S$ and $\Sigma_N\succeq(m_NL_N)^{-1}V_C$, with $V_S\succ0$ and $V_C\succ0$ (Assumptions~\ref{ass:main-geometry}(a) and~\ref{ass:main-scores}(b)),
\begin{equation}
\|\Sigma_N^{-1/2}\|=\lambda_{\min}(\Sigma_N)^{-1/2}\le\min\Bigl\{\frac N{\lambda_{\min}(V_S)},\frac{m_NL_N}{\lambda_{\min}(V_C)}\Bigr\}^{1/2}\le C\sqrt{n^\star_N} .
\label{eq:sup-thm2-scale}
\end{equation}
Since $(m_NL_N)^{-1/2}=N^{-1/2}\kappa_N^{-1/2}$ and $N\Sigma_N=V_S+\kappa_N^{-1}V_C$, \eqref{eq:sup-thm2-identity} gives
\begin{align*}
\Sigma_N^{-1/2}\bigl(\bar\theta_N-\theta_*-J_*^{-1}\bar\nu_N\bigr)
&=(N\Sigma_N)^{-1/2}\bigl(\mathcal X_N+\kappa_N^{-1/2}\mathcal Y_N\bigr)+\Sigma_N^{-1/2}R_N+\Sigma_N^{-1/2}(J_N^{-1}-J_*^{-1})\bar\nu_N\\
&=G^S_N\mathcal X_N+G^C_N\mathcal Y_N+T_{N,1}+T_{N,2},
\end{align*}
with $G^S_N=(N\Sigma_N)^{-1/2}$ and $G^C_N=\kappa_N^{-1/2}(N\Sigma_N)^{-1/2}$. These matrices are bounded by $\|V_S^{-1/2}\|$ and $\|V_C^{-1/2}\|$, and
$$
G^S_NV_SG^{S\trans}_N+G^C_NV_CG^{C\trans}_N=(N\Sigma_N)^{-1/2}\bigl(V_S+\kappa_N^{-1}V_C\bigr)(N\Sigma_N)^{-1/2}=I_d,
$$
so $G^S_N\mathcal X_N+G^C_N\mathcal Y_N\Rightarrow\mathcal N(0,I_d)$ by \eqref{eq:sup-thm2-joint} and \Cref{lem:sup-twosource}(a). If $\sqrt{n^\star_N}\,\varepsilon_N=O(1)$, then by \eqref{eq:sup-thm2-scale}, $n^\star_N\le m_NL_N$ and $\|\bar\nu_N\|\le\varepsilon_N$ (Assumption~\ref{ass:main-bias}(a)),
\begin{align*}
\|T_{N,1}\|&\le C\sqrt{n^\star_N}\,\|R_N\|=o_p\Bigl\{\Bigl(\frac{n^\star_N}{m_NL_N}\Bigr)^{1/2}+\sqrt{n^\star_N}\,\varepsilon_N\Bigr\}=o_p(1),\\
\|T_{N,2}\|&\le C\sqrt{n^\star_N}\,\varepsilon_N\,\|J_N^{-1}-J_*^{-1}\|=O(1)\,o_p(1),
\end{align*}
and Slutsky's theorem gives (b). For exact draws $\varepsilon_N=0$.

\textit{Step 5: part (c).} Split the standardized error into the statistic of (b) and the standardized sampler bias,
\begin{equation}
\Sigma_N^{-1/2}(\bar\theta_N-\theta_*)=\mathcal Z_N+\mathcal D_N,
\qquad
\mathcal Z_N=\Sigma_N^{-1/2}\bigl(\bar\theta_N-\theta_*-J_*^{-1}\bar\nu_N\bigr),
\qquad
\mathcal D_N=\Sigma_N^{-1/2}J_*^{-1}\bar\nu_N .
\label{eq:sup-thm2-split}
\end{equation}
Since $\lambda_{\max}(\Sigma_N)\le\|V_S\|/N+\|V_C\|/(m_NL_N)\le(\|V_S\|+\|V_C\|)/n^\star_N$ and $\|J_*^{-1}x\|\ge\|x\|/\|J_*\|$, \eqref{eq:sup-thm2-scale} gives, for every $x\in\R^d$,
\begin{equation}
\begin{gathered}
\frac{\sqrt{n^\star_N}\,\|x\|}{\|J_*\|(\|V_S\|+\|V_C\|)^{1/2}}\le\|\Sigma_N^{-1/2}J_*^{-1}x\|\le C\|J_*^{-1}\|\sqrt{n^\star_N}\,\|x\| ,\\
c\sqrt{n^\star_N}\,\|\bar\nu_N\|\le\|\mathcal D_N\|\le C\sqrt{n^\star_N}\,\|\bar\nu_N\| .
\end{gathered}
\label{eq:sup-thm2-shift}
\end{equation}
\emph{Sufficiency.} If $\sqrt{n^\star_N}\,\|\bar\nu_N\|\to_p0$, then $\mathcal D_N\to_p0$, and Slutsky's theorem and (b) give the claim.

\emph{Necessity.} Let $\bar\nu_N=\nu^\circ_N+o_p\{(n^\star_N)^{-1/2}\}$ with $\nu^\circ_N$ deterministic, let $\mathcal Z_N+\mathcal D_N\Rightarrow\mathcal N(0,I_d)$, and let $\mathcal D^\circ_N=\Sigma_N^{-1/2}J_*^{-1}\nu^\circ_N$. By \eqref{eq:sup-thm2-shift} with $x=\bar\nu_N-\nu^\circ_N$, $\mathcal D_N-\mathcal D^\circ_N\to_p0$. Moreover
$$
\sqrt{n^\star_N}\,\|\nu^\circ_N\|\le\sqrt{n^\star_N}\,\|\bar\nu_N\|+\sqrt{n^\star_N}\,\|\bar\nu_N-\nu^\circ_N\|\le\sqrt{n^\star_N}\,\varepsilon_N+o_p(1),
$$
and the left side is deterministic, so $\sqrt{n^\star_N}\|\nu^\circ_N\|\le\sqrt{n^\star_N}\varepsilon_N+1$ for large $N$, and $\|\mathcal D^\circ_N\|\le B$ for a constant $B$. For every $u\in\R^d$, by bounded convergence and (b),
\begin{align*}
e^{\mathrm iu^{\trans}\mathcal D^\circ_N}\,\E e^{\mathrm iu^{\trans}\mathcal Z_N}
&=\E e^{\mathrm iu^{\trans}(\mathcal Z_N+\mathcal D_N)}+o(1)\to e^{-\|u\|^2/2},\\
\E e^{\mathrm iu^{\trans}\mathcal Z_N}&\to e^{-\|u\|^2/2}\ne0,
\end{align*}
so $e^{\mathrm iu^{\trans}\mathcal D^\circ_N}\to1$. Take $u=te_j$ with $0<t\le\pi/(2B)$, so that $x_N=t(\mathcal D^\circ_N)_j\in[-\pi/2,\pi/2]$. Then
$$
|e^{\mathrm ix_N}-1|=2|\sin(x_N/2)|\ge\frac2\pi|x_N|,
$$
so $x_N\to0$. Hence $\mathcal D^\circ_N\to0$, $\mathcal D_N\to_p0$, and $\sqrt{n^\star_N}\,\|\bar\nu_N\|\to_p0$ by \eqref{eq:sup-thm2-shift}.
\end{proof}

\subsection{The regimes of the number of passes}
\label{app:sup-cor1}

\begin{proof}[Proof of the regimes after \Cref{thm:main-distribution}]
Let $\sqrt{n^\star_N}\,\varepsilon_N=O(1)$ and $\sqrt{n^\star_N}\,\|\bar\nu_N\|\to_p0$, the negligible sampler bias of Theorem~\ref{thm:main-distribution}(c). Multiplying \eqref{eq:sup-thm2-identity} by $\sqrt N$ and by $\sqrt{m_NL_N}$, with $\sqrt N(m_NL_N)^{-1/2}=\kappa_N^{-1/2}$,
\begin{align}
\sqrt N(\bar\theta_N-\theta_*)&=\mathcal X_N+\kappa_N^{-1/2}\mathcal Y_N+\sqrt N\bigl(J_N^{-1}\bar\nu_N+R_N\bigr),
\label{eq:sup-reg-N}\\
\sqrt{m_NL_N}(\bar\theta_N-\theta_*)&=\kappa_N^{1/2}\mathcal X_N+\mathcal Y_N+\sqrt{m_NL_N}\bigl(J_N^{-1}\bar\nu_N+R_N\bigr).
\label{eq:sup-reg-mL}
\end{align}

\textit{Step 1: $\kappa_N\to\kappa\in(0,\infty]$.} Then $n^\star_N=N\min(1,\kappa_N)\ge cN$ for large $N$, and in \eqref{eq:sup-reg-N}
$$
\sqrt N\,\|J_N^{-1}\bar\nu_N\|\le\frac{\sqrt N}{\lambda_*}\|\bar\nu_N\|\le C\sqrt{n^\star_N}\,\|\bar\nu_N\|\to_p0,
\qquad
\sqrt N\,\|R_N\|=o_p\bigl(\kappa_N^{-1/2}+\sqrt N\varepsilon_N\bigr)=o_p(1).
$$
Since $\kappa_N^{-1/2}\to\kappa^{-1/2}$, with $\kappa^{-1/2}=0$ for $\kappa=\infty$, \eqref{eq:sup-thm2-joint} and the continuous mapping theorem give
$$
\sqrt N(\bar\theta_N-\theta_*)=\mathcal X_N+\kappa_N^{-1/2}\mathcal Y_N+o_p(1)\Rightarrow\mathcal X+\kappa^{-1/2}\mathcal Y\sim\mathcal N\bigl(0,V_S+\kappa^{-1}V_C\bigr).
$$

\textit{Step 2: $\kappa_N\to0$.} Then $n^\star_N=m_NL_N$ for large $N$, and in \eqref{eq:sup-reg-mL}
$$
\begin{gathered}
\kappa_N^{1/2}\mathcal X_N\to_p0,
\qquad
\sqrt{m_NL_N}\,\|J_N^{-1}\bar\nu_N\|\le C\sqrt{n^\star_N}\,\|\bar\nu_N\|\to_p0,\\
\sqrt{m_NL_N}\,\|R_N\|=o_p\bigl(1+\sqrt{n^\star_N}\,\varepsilon_N\bigr)=o_p(1),
\end{gathered}
$$
so $\sqrt{m_NL_N}(\bar\theta_N-\theta_*)=\mathcal Y_N+o_p(1)\Rightarrow\mathcal N(0,V_C)$.
\end{proof}

\subsection{Proof of Proposition 1}
\label{app:sup-approx}

\begin{proof}[Proof of Proposition~\ref{prop:main-mcmc}]
Write $z_i=z^{(0)}_{k+1,i}$ and $\mathcal K=\mathcal K_{\theta,i}$. Since $\|s_i\|^q\le C\mathcal V$, every coordinate of $s_i$ satisfies $|s_{ij}|\le C\mathcal V^{1/q}$ and every entry of $s_is_i^{\trans}$ satisfies $|s_{ij}s_{il}|\le\|s_i\|^2\le C\mathcal V^{2/q}$. The convergence bound with $p=1/q$ and $p=2/q$ therefore gives, uniformly in $i$ and $\theta\in B(\widehat\theta_N,r_*)$,
\begin{equation}
\bigl\|\mathcal K^cs_i(z)-\pi_{\theta,i}s_i\bigr\|\le C\rho^c\mathcal V(z),
\qquad
\bigl\|\mathcal K^c(s_is_i^{\trans})(z)-\pi_{\theta,i}(s_is_i^{\trans})\bigr\|\le C\rho^c\mathcal V(z).
\label{eq:sup-mcmc-draw}
\end{equation}
By the restart bound with $t=0$ and $t=c$, $\mathcal V(z_i)\le\overline{\mathcal V}_N$ and $\mathcal K^c\mathcal V(z_i)\le\overline{\mathcal V}_N$.

\textit{Step 1: the bias (Assumption~\ref{ass:main-bias}(a)).} Since $g^{\mathcal Q}_{k+1,i}(\theta)=\mathcal K^cs_i(z_i)$ and $g_i(\theta)=\pi_{\theta,i}s_i$, \eqref{eq:sup-mcmc-draw} gives
$$
\begin{gathered}
\delta_{k+1,i}(\theta)=g^{\mathcal Q}_{k+1,i}(\theta)-g_i(\theta),
\qquad
\|\delta_{k+1,i}(\theta)\|\le C\rho^c\,\overline{\mathcal V}_N,\\
\sup_k\sup_{\theta\in B(\widehat\theta_N,r_*)}\|\nu_{k+1}(\theta)\|\le\frac1N\sum_{i=1}^N\sup_{k,\theta}\|\delta_{k+1,i}(\theta)\|\le C\rho^c\,\overline{\mathcal V}_N .
\end{gathered}
$$
The event $\{\overline{\mathcal V}_N\le M_0\}$ is $\cF_{N,0}$-measurable and has probability at least $1-\eta$ for large $M_0$, and hence it can be included in $\mathcal E_N$ (Section~\ref{sec:sup-notation}). On it,
$$
\varepsilon_N=CM_0\rho^c,
\qquad
K_N\varepsilon_N^q=(CM_0)^qK_N\rho^{qc}\to0 .
$$

\textit{Step 2: moments (Assumption~\ref{ass:main-scores}(a)).} By Jensen's inequality and the restart bound,
\begin{align*}
\|g^{\mathcal Q}_{k+1,i}(\theta)\|^q&\le\mathcal K^c\|s_i\|^q(z_i)\le C\,\mathcal K^c\mathcal V(z_i)\le C\,\overline{\mathcal V}_N,\\
\E\bigl\{\|\widehat s_{k+1,i}(\theta)-g^{\mathcal Q}_{k+1,i}(\theta)\|^q\bigm|\cF_{N,k}\bigr\}&\le2^{q-1}\bigl\{\mathcal K^c\|s_i\|^q(z_i)+\|g^{\mathcal Q}_{k+1,i}(\theta)\|^q\bigr\}\le C\,\overline{\mathcal V}_N,
\end{align*}
where the second line bounds one draw, which suffices by Minkowski's inequality (Section~\ref{sec:sup-notation}). The average over $i$ of the supremum over $k$ and $\theta$ is at most $C\overline{\mathcal V}_N=O_p(1)$.

\textit{Step 3: covariance (Assumption~\ref{ass:main-scores}(b)).} Compare $\Gamma_{N,k+1}=(1-m_N/N)S^{\mathcal Q}_{N,k+1}+\overline V^{\mathcal Q}_{N,k+1}$ with its exact-draw value $\Gamma_N=(1-m_N/N)S_N+r_z^{-1}\overline V_N$. For the simulation part, since $r_zV^{\mathcal Q}_{k+1,i}=\mathcal K^c(s_is_i^{\trans})(z_i)-g^{\mathcal Q}_{k+1,i}g^{\mathcal Q\trans}_{k+1,i}$ and $V_i=\pi_{\theta,i}(s_is_i^{\trans})-g_ig_i^{\trans}$,
$$
r_z\|V^{\mathcal Q}_{k+1,i}-V_i/r_z\|\le\bigl\|\mathcal K^c(s_is_i^{\trans})(z_i)-\pi_{\theta,i}(s_is_i^{\trans})\bigr\|+\|\delta_{k+1,i}\|\bigl(2\|g^{\mathcal Q}_{k+1,i}\|+\|\delta_{k+1,i}\|\bigr)\le C\rho^c\,\overline{\mathcal V}_N\bigl(1+\overline{\mathcal V}_N\bigr),
$$
using $g_i=g^{\mathcal Q}_{k+1,i}-\delta_{k+1,i}$ and Step~2.
For the batch part, $g^{\mathcal Q}_{k+1,i}-h^{\mathcal Q}_{k+1}=(g_i-h_N)+(\delta_{k+1,i}-\nu_{k+1})$, so
\begin{align*}
S^{\mathcal Q}_{N,k+1}-S_N=\frac1{N-1}\sum_{i=1}^N\Bigl\{&(g_i-h_N)(\delta_{k+1,i}-\nu_{k+1})^{\trans}+(\delta_{k+1,i}-\nu_{k+1})(g_i-h_N)^{\trans}\\
&+(\delta_{k+1,i}-\nu_{k+1})(\delta_{k+1,i}-\nu_{k+1})^{\trans}\Bigr\},
\end{align*}
and, with $\|\delta_{k+1,i}-\nu_{k+1}\|\le2C\rho^c\overline{\mathcal V}_N$ and $N^{-1}\sum_i\|g_i-h_N\|=O_p(1)$ (Assumption~\ref{ass:main-scores}(a) for exact draws),
$$
\sup_k\sup_{\theta\in B(\widehat\theta_N,r_*)}\|\Gamma_{N,k+1}(\theta)-\Gamma_N(\theta)\|=O_p(\rho^c)\to0 .
$$
Hence, for every $r_N\downarrow0$,
\begin{align*}
\sup_k\sup_{\|\theta-\widehat\theta_N\|\le r_N}\|\Gamma_{N,k}(\theta)-\Gamma_{N,k}(\widehat\theta_N)\|
&\le\sup_{\|\theta-\widehat\theta_N\|\le r_N}\|\Gamma_N(\theta)-\Gamma_N(\widehat\theta_N)\|+O_p(\rho^c)\to_p0,\\
\sup_k\|\Gamma_{N,k}(\widehat\theta_N)-\Gamma\|&\le\|\Gamma_N(\widehat\theta_N)-\Gamma\|+O_p(\rho^c)\to_p0,
\end{align*}
by Assumption~\ref{ass:main-scores}(b) for exact draws. The second line gives the window-average limit and the covariance condition of \Cref{thm:sup-any-window}.

\textit{Step 4: the rule for $c$.} With $n^\star_N=\min(N,m_NL_N)$ and $c\ge(1/2+\eta)\log n^\star_N/|\log\rho|$,
$$
\rho^c=e^{-c|\log\rho|}\le(n^\star_N)^{-1/2-\eta},
\qquad
\sqrt{n^\star_N}\,\varepsilon_N\le CM_0(n^\star_N)^{-\eta}\to0,
\qquad
K_N\rho^{qc}\le K_N(n^\star_N)^{-q(1/2+\eta)} .
$$
The last bound tends to zero only if $K_N=o\{(n^\star_N)^{q(1/2+\eta)}\}$, which is why $K_N\rho^{qc}\to0$ is stated separately.
\end{proof}

The two hypotheses follow from a drift condition. If $\mathcal K_{\theta,i}$ is $\psi$-irreducible and aperiodic, $\mathcal V$ is unbounded off petite sets and $\mathcal K_{\theta,i}\mathcal V\le\rho_0\mathcal V+b_0$ with $\rho_0<1$, $b_0<\infty$, then the drift condition (V4) of \citet{meyntweedie2009} holds for $\mathcal V$ (their Lemma~15.2.8), and, by Jensen's inequality as in their Lemma~15.2.9, for $\mathcal V^p$, $p\in(0,1]$. So the chain is $\mathcal V^p$-uniformly ergodic (their Theorem~16.0.1), which for $p\in\{1/q,2/q\}$ gives
$$
|\mathcal K^t_{\theta,i}\varphi(z)-\pi_{\theta,i}\varphi|\le R\rho^t\mathcal V(z)^p\|\varphi\|_{\mathcal V^p}\le R\rho^t\mathcal V(z)\|\varphi\|_{\mathcal V^p},
\qquad
\mathcal K^t_{\theta,i}\mathcal V(z)\le\rho_0^t\mathcal V(z)+\frac{b_0}{1-\rho_0},
$$
the second by iterating the drift. These are the convergence bound and, when $\mathcal V$ is bounded at the restarts, the restart bound. Theorem~16.0.1 gives $R$ and $\rho$ for each chain, and their uniformity in $\theta$ and $i$ is a condition. For the independence sampler restarted at a point that is Lipschitz in $\theta$, such as the conditional mode, \Cref{lem:sup-imh-conditions} derives both from a bounded importance weight and $\pi_{\theta,i}\mathcal V\le C$ alone. The uniformity of the constants over a growing triangular array remains a condition (\Cref{rem:sup-mcmc-b-designs}).

\paragraph{Bias continuity.}
\label{app:sup-bias-lipschitz}
The next result verifies Assumption~\ref{ass:main-bias}(b) for restarted chains.

\begin{proposition}[Lipschitz bias of restarted chains]
\label{prop:sup-mcmc-lipschitz}
Under the conditions of \Cref{prop:main-mcmc}, let the chains restart at $z^{(0)}_i(\theta)$, a function of $\theta$ that depends only on the data and the pilot, with $c$ fixed before the run, and suppose that, with probability tending to one and uniformly in $i$ and $\theta,\theta'\in B(\widehat\theta_N,r_*)$: (i) $|\mathcal K^t_{\theta,i}\varphi-\pi_{\theta,i}\varphi|\le C\rho^t\mathcal V^p\|\varphi\|_{\mathcal V^p}$ for all $t\ge0$ and $p\in\{1/q,2/q\}$; (ii) $\|(\mathcal K_{\theta,i}-\mathcal K_{\theta',i})\psi\|_{\mathcal V^{2/q}}\le C\|\theta-\theta'\|\,\|\psi\|_{\mathcal V^{1/q}}$ and $\pi_{\theta,i}\mathcal V^{2/q}\le C$; (iii) $\|s_i(\theta,\cdot)-s_i(\theta',\cdot)\|_{\mathcal V^{1/q}}\le C\|\theta-\theta'\|$; and (iv) $\mathcal V\le C$ at the restart, and $\|\mathcal K^c_{\theta,i}s_i(\theta,\cdot)\{z^{(0)}_i(\theta')\}-\mathcal K^c_{\theta,i}s_i(\theta,\cdot)\{z^{(0)}_i(\theta)\}\|\le C\rho^c\|\theta-\theta'\|+C(1+c)^2\|\theta-\theta'\|^2$. Then \Cref{ass:main-bias}(b) holds with $\mathrm{Lip}_N=C(1+c)\rho^{c-1}$.
\end{proposition}

Condition (i) is $\mathcal V^p$-uniform ergodicity, which follows from the drift condition after the proof of \Cref{prop:main-mcmc}. The bound in (iv) holds trivially for a restart that is constant in $\theta$, whose left side is zero, and Section~\ref{app:sup-imh} verifies (i)--(iv) for the independence sampler restarted at any point that is Lipschitz in $\theta$, such as the conditional mode. Step~1 of the proof is the perturbation identity for invariant laws \citep{schweitzer1968,kartashov1986}, which \citet{rudolfschweizer2018} treat in weighted norms. Step~2 adds the cancellation that yields the factor $c\rho^{c-1}$.

\paragraph{Notation.} Fix an observation $i$ and drop it from the notation: $\mathcal K_\theta=\mathcal K_{\theta,i}$, $\pi_\theta=\pi_{\theta,i}$, $z_\theta=z^{(0)}_i(\theta)$ and $s_\theta=s_i(\theta,\cdot)$, with values in $\R^d$. For $p\in(0,1]$ and $\varphi:\mathcal Z\to\R$ let $\|\varphi\|_{\mathcal V^p}=\sup_z|\varphi(z)|/\mathcal V(z)^p$. For a vector-valued $\varphi$ take the largest coordinate, which changes the constants of \Cref{prop:sup-mcmc-lipschitz}, stated with the Euclidean norm, by a factor of at most $\sqrt d$. Let
$$
\mathcal K^\circ_{t,\theta}\varphi=\mathcal K^t_\theta\varphi-\pi_\theta\varphi\qquad(t\ge0),
$$
a function of the starting point with the constant $\pi_\theta\varphi$ subtracted, and $F_c(\theta,z)=(\mathcal K^\circ_{c,\theta}s_\theta)(z)$, so that $\nu_i(c,\theta)=F_c(\theta,z_\theta)$. In this notation (i) reads $|\mathcal K^\circ_{t,\theta}\varphi|\le C\rho^t\mathcal V^p\|\varphi\|_{\mathcal V^p}$, and (iv) reads $\mathcal V(z_\theta)\le C$ and $\|F_c(\theta,z_{\theta'})-F_c(\theta,z_\theta)\|\le C\rho^c\|\theta-\theta'\|+C(1+c)^2\|\theta-\theta'\|^2$, uniformly in $i$ and $\theta,\theta'\in B(\widehat\theta_N,r_*)$ on an $\cF_{N,0}$-measurable event of probability tending to one. Since $\|s_\theta\|^q\le C\mathcal V$, $\|s_\theta\|_{\mathcal V^{1/q}}\le C$.

\begin{proof}[Proof of \Cref{prop:sup-mcmc-lipschitz}]
Let $\theta,\theta'\in B(\widehat\theta_N,r_*)$ and $\Delta\theta=\|\theta-\theta'\|$.

\textit{Step 1: the difference of the invariant laws.} Let $\|\varphi\|_{\mathcal V^{1/q}}<\infty$. Since $\mathcal K_{\theta'}\mathcal K^\circ_{k,\theta'}\varphi=\mathcal K^\circ_{k+1,\theta'}\varphi$ and $\mathcal K^\circ_{0,\theta'}\varphi=\varphi-\pi_{\theta'}\varphi$,
$$
(I-\mathcal K_{\theta'})\sum_{k=0}^n\mathcal K^\circ_{k,\theta'}\varphi=\sum_{k=0}^n\bigl(\mathcal K^\circ_{k,\theta'}\varphi-\mathcal K^\circ_{k+1,\theta'}\varphi\bigr)=\varphi-\pi_{\theta'}\varphi-\mathcal K^\circ_{n+1,\theta'}\varphi,
$$
and $\|\mathcal K^\circ_{n+1,\theta'}\varphi\|_{\mathcal V^{1/q}}\le C\rho^{n+1}\|\varphi\|_{\mathcal V^{1/q}}\to0$ by (i). Apply $\pi_\theta$, which integrates $\mathcal V^{2/q}$ by (ii) and satisfies $\pi_\theta(I-\mathcal K_{\theta'})=\pi_\theta(\mathcal K_\theta-\mathcal K_{\theta'})$ because $\pi_\theta\mathcal K_\theta=\pi_\theta$:
\begin{equation}
\pi_\theta\varphi-\pi_{\theta'}\varphi=\pi_\theta(\varphi-\pi_{\theta'}\varphi)=\sum_{k\ge0}\pi_\theta(\mathcal K_\theta-\mathcal K_{\theta'})\mathcal K^\circ_{k,\theta'}\varphi .
\label{eq:sup-lip-invariant}
\end{equation}
The difference $\mathcal K_\theta-\mathcal K_{\theta'}$ annihilates constants, since $\mathcal K_\theta1=\mathcal K_{\theta'}1=1$.

\textit{Step 2: a fixed starting point.} Fix $z$ with $\mathcal V(z)\le C$ and let $G_z(\theta)=F_c(\theta,z)=\mathcal K^c_\theta s_\theta(z)-\pi_\theta s_\theta$. Telescoping over the $c$ transitions,
$$
\mathcal K^c_\theta s_\theta-\mathcal K^c_{\theta'}s_{\theta'}=\sum_{j=0}^{c-1}\mathcal K^j_\theta(\mathcal K_\theta-\mathcal K_{\theta'})\mathcal K^{c-1-j}_{\theta'}s_{\theta'}+\mathcal K^c_\theta(s_\theta-s_{\theta'}).
$$
Let $u_j=(\mathcal K_\theta-\mathcal K_{\theta'})\mathcal K^{c-1-j}_{\theta'}s_{\theta'}=(\mathcal K_\theta-\mathcal K_{\theta'})\mathcal K^\circ_{c-1-j,\theta'}s_{\theta'}$ and split $\mathcal K^j_\theta u_j=\mathcal K^\circ_{j,\theta}u_j+\pi_\theta u_j$. With $\pi_\theta s_\theta-\pi_{\theta'}s_{\theta'}=\pi_\theta(s_\theta-s_{\theta'})+(\pi_\theta-\pi_{\theta'})s_{\theta'}$ and \eqref{eq:sup-lip-invariant} for $\varphi=s_{\theta'}$, reindexed by $k=c-1-j$,
\begin{align*}
G_z(\theta)-G_z(\theta')
&=\sum_{j=0}^{c-1}(\mathcal K^\circ_{j,\theta}u_j)(z)+\sum_{k=0}^{c-1}\pi_\theta(\mathcal K_\theta-\mathcal K_{\theta'})\mathcal K^\circ_{k,\theta'}s_{\theta'}\\
&\qquad+\{\mathcal K^\circ_{c,\theta}(s_\theta-s_{\theta'})\}(z)-\sum_{k\ge0}\pi_\theta(\mathcal K_\theta-\mathcal K_{\theta'})\mathcal K^\circ_{k,\theta'}s_{\theta'}\\
&=\underbrace{\sum_{j=0}^{c-1}(\mathcal K^\circ_{j,\theta}u_j)(z)}_{T_1}+\underbrace{\{\mathcal K^\circ_{c,\theta}(s_\theta-s_{\theta'})\}(z)}_{T_2}\\
&\qquad-\underbrace{\sum_{k\ge c}\pi_\theta(\mathcal K_\theta-\mathcal K_{\theta'})\mathcal K^\circ_{k,\theta'}s_{\theta'}}_{T_3} .
\end{align*}
By (i), (ii) and $\|s_{\theta'}\|_{\mathcal V^{1/q}}\le C$, $\|u_j\|_{\mathcal V^{2/q}}\le C\Delta\theta\,\|\mathcal K^\circ_{c-1-j,\theta'}s_{\theta'}\|_{\mathcal V^{1/q}}\le C\rho^{c-1-j}\Delta\theta$, so
\begin{align*}
\|T_1\|&\le\sum_{j=0}^{c-1}C\rho^j\mathcal V(z)^{2/q}\|u_j\|_{\mathcal V^{2/q}}\le Cc\rho^{c-1}\Delta\theta,\\
\|T_2\|&\le C\rho^c\mathcal V(z)^{1/q}\|s_\theta-s_{\theta'}\|_{\mathcal V^{1/q}}\le C\rho^c\Delta\theta
\qquad\text{by (i) and (iii)},\\
\|T_3\|&\le\sum_{k\ge c}\pi_\theta\mathcal V^{2/q}\,C\Delta\theta\,\|\mathcal K^\circ_{k,\theta'}s_{\theta'}\|_{\mathcal V^{1/q}}\le C\Delta\theta\sum_{k\ge c}\rho^k=\frac{C\rho^c}{1-\rho}\Delta\theta .
\end{align*}
Hence $\|G_z(\theta)-G_z(\theta')\|\le C(1+c)\rho^{c-1}\Delta\theta$.

\textit{Step 3: the Lipschitz bound.} Since $\nu_i(c,\theta)=F_c(\theta,z_\theta)$,
$$
\nu_i(c,\theta')-\nu_i(c,\theta)=\bigl\{G_{z_{\theta'}}(\theta')-G_{z_{\theta'}}(\theta)\bigr\}+\bigl\{F_c(\theta,z_{\theta'})-F_c(\theta,z_\theta)\bigr\},
$$
and Step~2 with $z=z_{\theta'}$, where $\mathcal V(z_{\theta'})\le C$, and (iv) give
$$
\|\nu_i(c,\theta')-\nu_i(c,\theta)\|\le C(1+c)\rho^{c-1}\Delta\theta+C(1+c)^2\Delta\theta^2 .
$$
For $\theta,\theta'\in\mathcal T_N$ and an integer $n\ge1$, let $\theta_l=\theta+(l/n)(\theta'-\theta)$, $l=0,\ldots,n$. The segment lies in the convex set $\mathcal T_N\subset B(\widehat\theta_N,r_*)$ (Section~\ref{sec:sup-notation}). Hence the last display applies to each piece, with the kernel at its left endpoint:
$$
\|\nu_i(c,\theta')-\nu_i(c,\theta)\|\le\sum_{l=1}^n\|\nu_i(c,\theta_l)-\nu_i(c,\theta_{l-1})\|\le C(1+c)\rho^{c-1}\|\theta'-\theta\|+\frac{C(1+c)^2\|\theta'-\theta\|^2}n .
$$
Letting $n\to\infty$ gives the constant $C(1+c)\rho^{c-1}$, uniformly in $i$. It follows that the bound holds for $\nu(c,\cdot)=N^{-1}\sum_i\nu_i(c,\cdot)$. The kernels and the restart are the same at every $k$ and depend only on the data and the pilot. On the intersection of the event of the hypotheses with $\{\|\widetilde\theta_N-\widehat\theta_N\|\le r_0\}$, which has probability tending to one, the constant is deterministic. Hence Assumption~\ref{ass:main-bias}(b) holds with $\mathrm{Lip}_N=C(1+c)\rho^{c-1}\to0$, because $c\to\infty$ under the conditions of \Cref{prop:main-mcmc}.
\end{proof}

\subsection{Proofs of Propositions 2 and 3}
\label{app:sup-shift-correction}

\paragraph{The coupled estimates for one observation.} Up to its sign, $\widehat\nu_i(c,\theta)$ is the bias-correction term of the unbiased estimators of \citet{glynnrhee2014} and \citet[Section~2.1]{jacob2020}, with their $k=m=c$. The next lemma restates their Propositions~1 and~3 for it. Their Proposition~3, with $h=s_i$ and $\eta=1/q$, gives the bound $C\kappa^c$, $\kappa=\delta^{1-2/q}$, under a geometric drift condition, with $\delta$ the rate of the meeting time. Here we prove it under the bounds of \Cref{prop:main-mcmc} instead.

\begin{lemma}[Coupled estimates for one observation]
\label{lem:sup-coupled-unit}
Under the conditions of \Cref{prop:main-bias-diagnostic} on the kernels and the coupled chains, for $\theta\in\mathcal T_N$ and every $i$,
$$
\E\,\widehat\nu_i(c,\theta)=\nu_i(c,\theta),
\qquad
\E\|\widehat\nu_i(c,\theta)\|^2\le\sigma^2_N=C\rho^{c(1-2/q)}.
$$
\end{lemma}

\begin{proof}
Fix $i$ and $\theta\in\mathcal T_N$, and write $\varphi=s_i(\theta,\cdot)$, $\mathcal K=\mathcal K_{\theta,i}$, $z^{(0)}=z^{(0)}_i(\theta)$ and $d_t=\varphi(Z'_{t-1})-\varphi(Z_t)$ for $t\ge1$. Then
$$
\widehat\nu_i(c,\theta)=\sum_{t=c+1}^{\tau_i-1}d_t=\sum_{t>c}d_t\ind(\tau_i>t),
\qquad
\Pr(\tau_i>t)\le C\rho^t.
$$

\textit{Step 1: unbiasedness.} With $h=\varphi$ (coordinatewise), $X=Z$, $Y=Z'$ and $X_0=Y_0=z^{(0)}$, the hypotheses are Assumptions~1--3 of \citet{jacob2020}: $\sup_t\E\|\varphi(Z_t)\|^q\le C\sup_t\mathcal K^t\mathcal V(z^{(0)})\le C$ with $q\ge4$, by $\|s_i\|^q\le C\mathcal V$ and the bound on the restarts of \Cref{prop:main-mcmc} on the event $\{\overline{\mathcal V}_N\le M_0\}$, $\E\varphi(Z_t)=\mathcal K^t\varphi(z^{(0)})\to\pi_{\theta,i}\varphi$ by the convergence bound of \Cref{prop:main-mcmc}, geometric meeting times, and faithfulness. Their unbiased estimator and its relation to ours are
$$
U_c=\varphi(Z_c)+\sum_{t=c+1}^{\tau_i-1}\bigl\{\varphi(Z_t)-\varphi(Z'_{t-1})\bigr\},
\qquad
\E U_c=\pi_{\theta,i}\varphi,
\qquad
\widehat\nu_i(c,\theta)=\varphi(Z_c)-U_c .
$$
Hence, for the kernel $\mathcal Q_i(\theta,\cdot)=\mathcal K^c(z^{(0)},\cdot)$,
$$
\E\,\widehat\nu_i(c,\theta)=\E\varphi(Z_c)-\E U_c=\mathcal K^c\varphi(z^{(0)})-\pi_{\theta,i}\varphi=g^{\mathcal Q}_i(\theta)-g_i(\theta)=\nu_i(c,\theta).
$$

\textit{Step 2: the second moment.} By H\"older's inequality with exponents $q/2$ and $q/(q-2)$, $\E\{\|d_t\|^2\ind(\tau_i>t)\}\le(\E\|d_t\|^q)^{2/q}\Pr(\tau_i>t)^{1-2/q}$, and $(\E\|d_t\|^q)^{1/q}\le2C^{1/q}$. By Minkowski's inequality,
$$
\bigl(\E\|\widehat\nu_i(c,\theta)\|^2\bigr)^{1/2}\le\sum_{t>c}(\E\|d_t\|^q)^{1/q}\Pr(\tau_i>t)^{1/2-1/q}
\le C\sum_{t>c}\rho^{t(1/2-1/q)}=\frac{C\rho^{(c+1)(1/2-1/q)}}{1-\rho^{1/2-1/q}},
$$
and squaring gives the second claim, with a constant uniform in $\theta$ and $i$.
\end{proof}

\paragraph{Meeting times.} For the independence sampler, a common proposal and a common uniform give a faithful coupling with $\Pr(\tau_i>t)\le\rho^{t-1}$ (\Cref{lem:sup-imh-coupling}). For Metropolis--Hastings kernels, maximal couplings of the proposals are faithful \citep[Section~4.2]{jacob2020}. Their Proposition~4 gives geometric meeting times for a kernel with a geometric drift condition in $\mathcal V$ whose coupled chains meet with probability bounded away from zero on a level set of $\mathcal V$. Its constant depends on the restart through $\mathcal V\{z^{(0)}_i(\theta)\}$, which \Cref{prop:main-mcmc} bounds. The meeting rate may differ from the rate of the convergence bound. \Cref{prop:main-bias-diagnostic} uses the larger of the two, for which the convergence bound still holds.

\begin{proof}[Proof of \Cref{prop:main-bias-diagnostic}]
The proof uses the estimates for the observations only through \Cref{lem:sup-coupled-unit} and the construction of \Cref{alg:main-coupled}: they are computed at $\bar\theta_N$, independently of the run given the data and independently across observations and copies. Let $\bar\epsilon_N=\max_i\sup_{\theta\in\mathcal T_N}\|\nu_i(\theta)\|$ be the largest bias of an observation. The proof needs $n^\star_N\{\bar\epsilon^2_N/n_v+\sigma^2_N/(n_vR_v)\}\to_p0$. Hence it holds for any unbiased estimator of the biases of the observations with these properties. For the coupled estimate, $\sigma^2_N=C\rho^{c(1-2/q)}$ by \Cref{lem:sup-coupled-unit}, and $\bar\epsilon_N\le C\rho^c\,\overline{\mathcal V}_N$ by the convergence bound of \Cref{prop:main-mcmc} with $p=1/q$, $\|s_i\|\le C\mathcal V^{1/q}$ and the bound on the restarts, so the condition is that of the proposition. Write $\bar\theta=\bar\theta_N\in\mathcal T_N$, and recall that $\cF_{N,K_N+1}$ contains the data and the whole run.

\textit{Step 1: two errors.} The estimated score bias differs from the window average of the bias by
$$
\widehat\nu_N-\bar\nu_N=\underbrace{\{\widehat\nu_N-\nu(\bar\theta)\}}_{\text{simulation and validation}}+\underbrace{\{\nu(\bar\theta)-\bar\nu_N\}}_{\text{trajectory}} .
$$

\textit{Step 2: simulation and validation.} Let $\mathcal S$ be the validation set and $\bar\nu_i=R_v^{-1}\sum_{r=1}^{R_v}\widehat\nu_{i,r}(\bar\theta)$ the average of the copies of observation $i$, so that
$$
\widehat\nu_N-\nu(\bar\theta)=\frac1{n_v}\sum_{i\in\mathcal S}\bigl\{\bar\nu_i-\nu_i(\bar\theta)\bigr\}+\Bigl\{\frac1{n_v}\sum_{i\in\mathcal S}\nu_i(\bar\theta)-\nu(\bar\theta)\Bigr\}.
$$
Given $\cF_{N,K_N+1}$ and $\mathcal S$, the first term is centered with second moment at most $n_v^{-2}\sum_{i\in\mathcal S}\sigma^2_N/R_v=\sigma^2_N/(n_vR_v)$. The second is the error of a mean drawn without replacement, with second moment at most $\{N/(N-1)\}n_v^{-1}N^{-1}\sum_i\|\nu_i(\bar\theta)\|^2\le2\bar\epsilon^2_N/n_v$. The two terms are uncorrelated, so
\begin{equation}
\begin{gathered}
\E\bigl(\|\widehat\nu_N-\nu(\bar\theta)\|^2\bigm|\cF_{N,K_N+1}\bigr)\le\frac{2\bar\epsilon^2_N}{n_v}+\frac{\sigma^2_N}{n_vR_v},\\
\sqrt{n^\star_N}\,\|\widehat\nu_N-\nu(\bar\theta)\|=O_p\Bigl[\Bigl\{n^\star_N\Bigl(\frac{\bar\epsilon^2_N}{n_v}+\frac{\sigma^2_N}{n_vR_v}\Bigr)\Bigr\}^{1/2}\Bigr]=o_p(1).
\end{gathered}
\label{eq:sup-diag-mc}
\end{equation}

\textit{Step 3: the trajectory.} Under Assumption~\ref{ass:main-bias}(b), $\nu_{k+1}=\nu$ and $\bar\nu_N=L_N^{-1}\sum_{k=a_N}^{K_N}\nu(\theta_k)$. Since $\|\theta_k-\bar\theta\|\le\|\Delta_k\|+\|\bar\theta-\widehat\theta_N\|\le\|\Delta_k\|+L_N^{-1}\sum_l\|\Delta_l\|$,
$$
\|\bar\nu_N-\nu(\bar\theta)\|\le\frac{\mathrm{Lip}_N}{L_N}\sum_{k=a_N}^{K_N}\|\theta_k-\bar\theta\|\le\frac{2\mathrm{Lip}_N}{L_N}\sum_{k=a_N}^{K_N}\|\Delta_k\|.
$$
By \Cref{lem:sup-moments}, on $\mathcal E_N$ and for $k\ge a_N$, where $\gamma_k\le\gamma_{a_N}$,
$$
\E_N\|\Delta_k\|\le C\Bigl\{\Bigl(\frac{\gamma_{a_N}}{m_N}\Bigr)^{1/2}+\varepsilon_N\Bigr\}+Cr_0\exp\Bigl(-\frac{\lambda_*}{4q}\sum_{j\le a_N}\gamma_j\Bigr),
$$
and the last term is $o(N^{-1/2})$ by the burn-in condition of Assumption~\ref{ass:main-schedule}, as in Step~3 of the proof of \Cref{thm:sup-expansion}. Since $\sqrt{n^\star_N}\le\sqrt N$ and $\mathrm{Lip}_N\to0$,
$$
\sqrt{n^\star_N}\,\E_N\|\bar\nu_N-\nu(\bar\theta)\|\le C\sqrt{n^\star_N}\,\mathrm{Lip}_N\Bigl\{\Bigl(\frac{\gamma_{a_N}}{m_N}\Bigr)^{1/2}+\varepsilon_N\Bigr\}+\mathrm{Lip}_N\,o(1)\to0
$$
by the condition of the proposition.

\textit{Step 4: conclusion.} By Steps~2 and~3, $\sqrt{n^\star_N}\,\|\widehat\nu_N-\bar\nu_N\|\le o_p(1)+o_p(1)$.
\end{proof}

\paragraph{The covariance estimator.} For a fixed matrix and a window that starts at the first iterate, the first claim of \Cref{prop:main-covariance} is Theorem~1(b) of \citet{polyakjuditsky1992}, and Steps~1--3 of its proof are their Lemma~1: the weights $L_N\Psi_s$, $s\ge a_N$, are bounded and converge to $J^{-1}$ on average. Explicit constants, which depend on the matrix only through a lower bound on its eigenvalues, are Lemma~D.2 of \citet{chenetal2020} and Lemmas~A.1--A.2 of \citet{zhuchenwu2023}. They give the uniformity on compact sets that the plug-ins need. Step~4 of that proof, the burn-in, is what the window adds.

The consistency of $\widehat\Gamma$ assumed in the proposition is \Cref{prop:sup-plugin} for the identity-based estimator and \Cref{rem:sup-fresh-covariance} for the fresh-score one.

\begin{proof}[Proof of \Cref{prop:main-covariance}]
Write $a=a_N$, $K=K_N$, $L=L_N$ and $\mathcal J_{s,k}=\mathcal J_{s,k}(J)=\prod_{\ell=s+1}^k(I-\gamma_\ell J)$. By \eqref{eq:main-finite-cov},
\begin{equation}
m_NL_N\,\mathcal C_N(J,\Gamma)=\frac1L\sum_{s=1}^K(L\Psi_s)\Gamma(L\Psi_s)^{\trans},
\qquad
L\Psi_s=\gamma_s\sum_{k=\max(s,a)}^K\mathcal J_{s,k} .
\label{eq:sup-thm3-weights}
\end{equation}
Fix $\underline\lambda\in(0,1/(2\gamma_1)]$ and a compact set $\mathcal K$ of pairs $(J,\Gamma)$ with $\lambda_{\min}(J)\ge\underline\lambda$ and $\gamma_1\lambda_{\max}(J)\le3/2$. We show that \eqref{eq:sup-thm3-weights} tends to $J^{-1}\Gamma J^{-1}$ uniformly on $\mathcal K$. The margin $3/2$ over the bound $1$ of the statement leaves room for $\widehat J$ when $\gamma_1\lambda_{\max}(J_*)=1$.

\textit{Step 1: the products contract.} For an eigenvalue $\lambda\in[\underline\lambda,3/(2\gamma_1)]$ of $J$ and $\gamma_\ell\le\gamma_1$,
$$
1-\gamma_\ell\lambda\le1-\gamma_\ell\underline\lambda,
\qquad
\gamma_\ell\lambda-1\le1-\gamma_\ell\underline\lambda
\iff\gamma_\ell(\lambda+\underline\lambda)\le2,
$$
and $\gamma_\ell(\lambda+\underline\lambda)\le\gamma_1\{3/(2\gamma_1)+1/(2\gamma_1)\}=2$. Hence
\begin{equation}
\|I-\gamma_\ell J\|\le1-\underline\lambda\gamma_\ell,
\qquad
\|\mathcal J_{s,k}\|\le\prod_{\ell=s+1}^k(1-\underline\lambda\gamma_\ell)\le\exp\Bigl(-\underline\lambda\sum_{\ell=s+1}^k\gamma_\ell\Bigr).
\label{eq:sup-thm3-contract}
\end{equation}

\textit{Step 2: the weights of the window telescope.} The factors commute, so
$$
\begin{gathered}
\mathcal J_{s,k-1}-\mathcal J_{s,k}=\mathcal J_{s,k-1}\bigl\{I-(I-\gamma_kJ)\bigr\}=\gamma_k\mathcal J_{s,k-1}J,\\
I-\mathcal J_{s,K}=\sum_{k=s+1}^K\gamma_k\mathcal J_{s,k-1}J=\Bigl(\sum_{k=s}^{K-1}\gamma_{k+1}\mathcal J_{s,k}\Bigr)J .
\end{gathered}
$$
For $s\ge a$, writing $\gamma_s=\gamma_{k+1}+(\gamma_s-\gamma_{k+1})$ in \eqref{eq:sup-thm3-weights},
\begin{align}
L\Psi_s
&=\sum_{k=s}^{K-1}\gamma_{k+1}\mathcal J_{s,k}+\gamma_{K+1}\mathcal J_{s,K}+\sum_{k=s}^K(\gamma_s-\gamma_{k+1})\mathcal J_{s,k}\notag\\
&=\underbrace{J^{-1}}_{\text{Polyak--Ruppert}}
\underbrace{-\,J^{-1}\mathcal J_{s,K}+\gamma_{K+1}\mathcal J_{s,K}}_{\text{end of the window}}
+\underbrace{\sum_{k=s}^K(\gamma_s-\gamma_{k+1})\mathcal J_{s,k}}_{\text{variation of the steps}} .
\label{eq:sup-thm3-split}
\end{align}

\textit{Step 3: innovations inside the window.} By the mean value theorem, for $k\ge s$,
$$
0\le\gamma_s-\gamma_{k+1}\le(k+1-s)\,\alpha\gamma_0(s+k_0)^{-\alpha-1}\le C(k+1-s)s^{-\alpha-1}.
$$
For $s\le k\le2s$, $\gamma_\ell\ge\gamma_{2s}$ in \eqref{eq:sup-thm3-contract}, so $\|\mathcal J_{s,k}\|\le x_s^{k-s}$ with $x_s=\exp(-\underline\lambda\gamma_{2s})$ and $1-x_s\ge\underline\lambda\gamma_{2s}/2$. With $\sum_{j\ge0}(j+1)x^j=(1-x)^{-2}$,
$$
\sum_{k=s}^{2s}(\gamma_s-\gamma_{k+1})\|\mathcal J_{s,k}\|\le Cs^{-\alpha-1}\sum_{j\ge0}(j+1)x_s^j=\frac{Cs^{-\alpha-1}}{(1-x_s)^2}\le\frac{Cs^{-\alpha-1}}{\gamma_{2s}^2}=O(s^{\alpha-1}).
$$
For $k>2s$, $\|\mathcal J_{s,k}\|\le\exp(-\underline\lambda s\gamma_{2s})\le\exp(-cs^{1-\alpha})$. Hence the remaining terms add at most $K\gamma_1\exp(-cs^{1-\alpha})$. Both bounds are $o(1)$ uniformly in $a\le s\le K$, since $a\asymp K$ and $\alpha<1$. For the end of the window, $\gamma_\ell\ge\gamma_K$ for $\ell\le K$ gives
$$
\|J^{-1}\mathcal J_{s,K}\|+\gamma_{K+1}\|\mathcal J_{s,K}\|\le(\underline\lambda^{-1}+\gamma_1)\exp\bigl\{-\underline\lambda(K-s)\gamma_K\bigr\}.
$$
Let $S_N=\{s\in[a,K]:\underline\lambda(K-s)\gamma_K\le2\log K\}$. It has $|S_N|\le1+2\underline\lambda^{-1}\gamma_K^{-1}\log K=O(K^\alpha\log K)=o(L)$ elements, and outside it the bound is at most $(\underline\lambda^{-1}+\gamma_1)K^{-2}$. By \eqref{eq:sup-thm3-split},
$$
\max_{s\in[a,K]\setminus S_N}\|L\Psi_s-J^{-1}\|\to0,
\qquad
\max_{a\le s\le K}\|L\Psi_s\|\le C,
$$
and, since $[a,K]$ has $L$ elements,
$$
\Bigl\|\frac1L\sum_{s=a}^K(L\Psi_s)\Gamma(L\Psi_s)^{\trans}-J^{-1}\Gamma J^{-1}\Bigr\|
\le\max_{s\notin S_N}\bigl\|(L\Psi_s)\Gamma(L\Psi_s)^{\trans}-J^{-1}\Gamma J^{-1}\bigr\|+C\frac{|S_N|}L\to0 .
$$

\textit{Step 4: innovations from the burn-in.} For $s<a\le k$, $\mathcal J_{s,k}=\mathcal J_{a,k}\mathcal J_{s,a}$, so by \eqref{eq:sup-thm3-contract} and the second bound of \Cref{lem:sup-sums},
\begin{align*}
\|L\Psi_s\|&\le\gamma_s\,e^{-\underline\lambda\sum_{\ell=s+1}^a\gamma_\ell}\sum_{k=a}^Ke^{-\underline\lambda\sum_{\ell=a+1}^k\gamma_\ell}
\le\frac{\gamma_s}{\gamma_K}e^{-\underline\lambda\sum_{\ell=s+1}^a\gamma_\ell}\sum_{k\ge a}\gamma_ke^{-\underline\lambda\sum_{\ell=a+1}^k\gamma_\ell}\\
&\le\frac{C\gamma_s}{\gamma_a}e^{-\underline\lambda\sum_{\ell=s+1}^a\gamma_\ell}.
\end{align*}
The first bound of \Cref{lem:sup-sums}, with exponent $1$ and $c=2\underline\lambda$, and $L\gamma_a\asymp K^{1-\alpha}\to\infty$ (Assumption~\ref{ass:main-schedule}) give
$$
\frac1L\sum_{s<a}\|L\Psi_s\|^2\le\frac C{L\gamma_a^2}\sum_{s<a}\gamma_s^2e^{-2\underline\lambda\sum_{\ell=s+1}^a\gamma_\ell}\le\frac{C\gamma_a}{L\gamma_a^2}=\frac C{L\gamma_a}\to0 .
$$

\textit{Step 5: conclusion.} By \eqref{eq:sup-thm3-weights} and Steps~3--4,
$$
\bigl\|m_NL_N\,\mathcal C_N(J,\Gamma)-J^{-1}\Gamma J^{-1}\bigr\|
\le\Bigl\|\frac1L\sum_{s=a}^K(L\Psi_s)\Gamma(L\Psi_s)^{\trans}-J^{-1}\Gamma J^{-1}\Bigr\|+\frac{\|\Gamma\|}L\sum_{s<a}\|L\Psi_s\|^2\to0
$$
uniformly on $\mathcal K$, since the constants depend on $\mathcal K$ only through $\underline\lambda$, $\gamma_1$ and $\sup_{\mathcal K}\|\Gamma\|$. For the plug-ins, let $\underline\lambda=\min\{\lambda_{\min}(J_*)/2,1/(2\gamma_1)\}$ and
$$
\mathcal K=\bigl\{(J,\Gamma'):\lambda_{\min}(J)\ge\underline\lambda,\ \gamma_1\lambda_{\max}(J)\le3/2,\ \|J-J_*\|+\|\Gamma'-\Gamma\|\le1\bigr\}.
$$
Since $(\widehat J,\widehat\Gamma)\to_p(J_*,\Gamma)$ and $\gamma_1\lambda_{\max}(J_*)\le1$, $\Pr\{(\widehat J,\widehat\Gamma)\in\mathcal K\}\to1$, and on this event
$$
\bigl\|m_NL_N\,\mathcal C_N(\widehat J,\widehat\Gamma)-V_C\bigr\|
\le\sup_{(J,\Gamma')\in\mathcal K}\bigl\|m_NL_N\,\mathcal C_N(J,\Gamma')-J^{-1}\Gamma'J^{-1}\bigr\|+\bigl\|\widehat J^{-1}\widehat\Gamma\widehat J^{-1}-J_*^{-1}\Gamma J_*^{-1}\bigr\|\to_p0 .
$$

\textit{Step 6: relative consistency.} Since $\Sigma_N=N^{-1}V_S+(m_NL_N)^{-1}V_C$ and $\widehat\Sigma_N=N^{-1}\widehat V_S+\mathcal C_N(\widehat J,\widehat\Gamma)$,
$$
\widehat\Sigma_N-\Sigma_N=\frac1N\bigl(\widehat V_S-V_S\bigr)+\frac1{m_NL_N}\bigl\{m_NL_N\,\mathcal C_N(\widehat J,\widehat\Gamma)-V_C\bigr\}.
$$
Since $\Sigma_N\succeq N^{-1}V_S$ and $\Sigma_N\succeq(m_NL_N)^{-1}V_C$, $\|\Sigma_N^{-1/2}\|^2\le N\|V_S^{-1}\|$ and $\|\Sigma_N^{-1/2}\|^2\le m_NL_N\|V_C^{-1}\|$, so
\begin{equation}
\|\Sigma_N^{-1/2}(\widehat\Sigma_N-\Sigma_N)\Sigma_N^{-1/2}\|\le\|V_S^{-1}\|\,\|\widehat V_S-V_S\|+\|V_C^{-1}\|\,\|m_NL_N\mathcal C_N(\widehat J,\widehat\Gamma)-V_C\|\to_p0,
\label{eq:sup-thm3-relcons}
\end{equation}
because $\widehat V_S=\widehat J^{-1}\widehat\Omega\widehat J^{-1}\to_pJ_*^{-1}\Omega_*J_*^{-1}=V_S$ and $m_NL_N\mathcal C_N(\widehat J,\widehat\Gamma)\to_pV_C$ by Step~5.
\end{proof}

\subsection{Proof of Theorem 2}
\label{app:sup-finite}

\begin{proof}[Proof of Theorem~\ref{thm:main-feasible}]
\textit{Step 1: studentization.} Let $T_N=\bar\theta_N-\theta_*$ in (a) and $T_N=\check\theta_N-\theta_*$ in (b), and $U_N=\Sigma_N^{-1/2}T_N$. By \Cref{prop:main-covariance}, $\Sigma_N^{-1/2}\widehat\Sigma_N\Sigma_N^{-1/2}\to_pI_d$. Hence \Cref{lem:sup-twosource}(b) gives the Wald and coordinate statements once $U_N\Rightarrow\mathcal N(0,I_d)$. It remains to show this convergence in each case.

\textit{Step 2: part (a).} In the split \eqref{eq:sup-thm2-split}, $\mathcal Z_N\Rightarrow\mathcal N(0,I_d)$ by Theorem~\ref{thm:main-distribution}(b), and by \eqref{eq:sup-thm2-shift} and Assumption~\ref{ass:main-bias}(a)
$$
\|\mathcal D_N\|\le C\sqrt{n^\star_N}\,\|\bar\nu_N\|\le C\sqrt{n^\star_N}\,\varepsilon_N\to0 .
$$
So $U_N=\mathcal Z_N+\mathcal D_N\Rightarrow\mathcal N(0,I_d)$. This is where (a) needs the stronger condition $\sqrt{n^\star_N}\,\varepsilon_N\to0$. For exact draws $\mathcal D_N=0$.

\textit{Step 3: part (b), the estimated sampler bias.} Write
$$
\widehat J^{-1}\widehat\nu_N-J_*^{-1}\bar\nu_N=\widehat J^{-1}(\widehat\nu_N-\bar\nu_N)+(\widehat J^{-1}-J_*^{-1})\bar\nu_N .
$$
Since $\|\widehat J^{-1}\|=O_p(1)$ and $\sqrt{n^\star_N}\|\bar\nu_N\|\le\sqrt{n^\star_N}\varepsilon_N=O(1)$, \Cref{prop:main-bias-diagnostic} gives
\begin{equation}
\sqrt{n^\star_N}\,\|\widehat J^{-1}\widehat\nu_N-J_*^{-1}\bar\nu_N\|\le O_p(1)\,o_p(1)+O(1)\,o_p(1)=o_p(1).
\label{eq:sup-diag-shift}
\end{equation}

\textit{Step 4: part (b), the bias-corrected estimator.} Since $\check\theta_N=\bar\theta_N-\widehat J^{-1}\widehat\nu_N$,
$$
\Sigma_N^{-1/2}(\check\theta_N-\theta_*)=\underbrace{\Sigma_N^{-1/2}(\bar\theta_N-\theta_*-J_*^{-1}\bar\nu_N)}_{\mathcal Z_N\Rightarrow\mathcal N(0,I_d)}-\Sigma_N^{-1/2}\bigl(\widehat J^{-1}\widehat\nu_N-J_*^{-1}\bar\nu_N\bigr),
$$
and by \eqref{eq:sup-thm2-scale} and \eqref{eq:sup-diag-shift} the last term is at most $C\sqrt{n^\star_N}\,\|\widehat J^{-1}\widehat\nu_N-J_*^{-1}\bar\nu_N\|=o_p(1)$. Theorem~\ref{thm:main-distribution}(b) and Slutsky's theorem give $\Sigma_N^{-1/2}(\check\theta_N-\theta_*)\Rightarrow\mathcal N(0,I_d)$. For the identity-based plug-ins the consistency is \Cref{prop:sup-plugin}, which uses the run only through
$$
\bar\theta_N-\theta_*=(\widehat\theta_N-\theta_*)+(\bar\theta_N-\widehat\theta_N)=O_p(N^{-1/2})+O_p\bigl\{(m_NL_N)^{-1/2}+\varepsilon_N\bigr\}=o_p(1),
$$
by Assumption~\ref{ass:main-geometry}(a) and \Cref{thm:sup-expansion}.

\textit{Step 5: part (c).} Under the conditions of (c), let $k_1=\lceil a_N/2\rceil$ and $\bar\Sigma_N=N^{-1}V_S+\mathcal C_N(J_*,\Gamma)$. \Cref{thm:sup-any-window}(iii) gives $\bar\Sigma_N^{-1/2}\widehat\Sigma_N\bar\Sigma_N^{-1/2}\to_pI_d$, so Step~1 applies with $\bar\Sigma_N$ in place of $\Sigma_N$. For (a), $\bar\Sigma_N^{-1/2}(\bar\theta_N-\theta_*)\Rightarrow\mathcal N(0,I_d)$ is \Cref{thm:sup-any-window}(ii). For (b), \Cref{thm:sup-any-window}(ii) gives $\bar\Sigma_N^{-1/2}(\bar\theta_N-\theta_*-\nu^\Psi_N)\Rightarrow\mathcal N(0,I_d)$, and $\|\bar\Sigma_N^{-1/2}\|\le C\sqrt{n^\circ_N}$ (Step~3 of its proof), so it suffices that $\sqrt{n^\circ_N}\|\widehat J^{-1}\widehat\nu_N-\nu^\Psi_N\|\to_p0$. Write
\begin{align*}
\widehat J^{-1}\widehat\nu_N-\nu^\Psi_N
&=\widehat J^{-1}\{\widehat\nu_N-\nu(\bar\theta_N)\}+(\widehat J^{-1}-J_N^{-1})\nu(\bar\theta_N)\\
&\quad+J_N^{-1}\{\nu(\bar\theta_N)-\nu(\widehat\theta_N)\}+\{J_N^{-1}\nu(\widehat\theta_N)-\nu^\Psi_N\}.
\end{align*}
The first term is $O_p[\{\bar\epsilon^2_N/n_v+\sigma^2_N/(n_vR_v)\}^{1/2}]$ by \eqref{eq:sup-diag-mc}, and the second is at most $\varepsilon_N\|\widehat J^{-1}-J_N^{-1}\|$. The third is at most $\lambda_*^{-1}\mathrm{Lip}_N\|\bar\theta_N-\widehat\theta_N\|\le\lambda_*^{-1}\mathrm{Lip}_NL_N^{-1}\sum_{k=a_N}^{K_N}\|\Delta_k\|$, and by \Cref{rem:sup-any-window-conditions} the fourth is at most $\mathrm{Lip}_N\sum_{s>k_1}\omega_s\|\Delta_{s-1}\|+\varepsilon_N\,O(K_N^{-p})$, with weights that sum to at most $C$. By \Cref{lem:sup-moments}, $\E_N\|\Delta_k\|\le C\{(\gamma_{k_1}/m_N)^{1/2}+\varepsilon_N\}+o(N^{-1/2})$ for $k\ge k_1$, the pilot term being negligible as in Step~3 of the proof of \Cref{thm:sup-expansion}. Since $n^\circ_N\le N$,
\begin{align*}
\sqrt{n^\circ_N}\,\|\widehat J^{-1}\widehat\nu_N-\nu^\Psi_N\|
&=O_p\Bigl[\Bigl\{n^\circ_N\Bigl(\frac{\bar\epsilon^2_N}{n_v}+\frac{\sigma^2_N}{n_vR_v}\Bigr)\Bigr\}^{1/2}\Bigr]+O(1)\,o_p(1)\\
&\quad+O_p\Bigl[\sqrt{n^\circ_N}\,\mathrm{Lip}_N\Bigl\{\Bigl(\frac{\gamma_{k_1}}{m_N}\Bigr)^{1/2}+\varepsilon_N\Bigr\}\Bigr]+o_p(1)=o_p(1)
\end{align*}
under the conditions of (c). Step~4 then applies with $\bar\Sigma_N$ and $\nu^\Psi_N$ in place of $\Sigma_N$ and $J_*^{-1}\bar\nu_N$.
\end{proof}

The comment after Theorem~\ref{thm:main-feasible} rests on the next result: the coverage of the uncorrected interval when the sampler bias is of the order of the standard error.

\begin{proposition}[Coverage of the uncorrected interval]
\label{prop:sup-coverage}
Under the conditions of \Cref{thm:main-feasible}(b), let $\delta_{N,j}=(J_*^{-1}\bar\nu_N)_j/\Sigma_{N,jj}^{1/2}$ be the standardized bias of $\bar\theta_{N,j}$ and $\widehat\delta_{N,j}=(\widehat J^{-1}\widehat\nu_N)_j/\widehat\Sigma_{N,jj}^{1/2}$ its estimate. Then $\widehat\delta_{N,j}-\delta_{N,j}\to_p0$. If moreover $\bar\nu_N=\nu^\circ_N+o_p\{(n^\star_N)^{-1/2}\}$ for a deterministic $\nu^\circ_N$, and $\delta^\circ_{N,j}=(J_*^{-1}\nu^\circ_N)_j/\Sigma_{N,jj}^{1/2}$, then the coverage of $\bar\theta_{N,j}\pm z_{1-\zeta/2}\widehat\Sigma_{N,jj}^{1/2}$ is $\Phi(z_{1-\zeta/2}-\delta^\circ_{N,j})-\Phi(-z_{1-\zeta/2}-\delta^\circ_{N,j})+o(1)$.
\end{proposition}

\begin{proof}
\textit{Step 1: the estimated sampler bias.} By \Cref{prop:main-covariance}, $\widehat\Sigma_{N,jj}/\Sigma_{N,jj}\to_p1$. Let $\mathrm{se}_j=\Sigma_{N,jj}^{1/2}$ and $\widehat{\mathrm{se}}_j=\widehat\Sigma_{N,jj}^{1/2}$. Since $\mathrm{se}_j\ge\lambda_{\min}(\Sigma_N)^{1/2}$, \eqref{eq:sup-thm2-scale} gives $\mathrm{se}_j^{-1}\le\|\Sigma_N^{-1/2}\|\le C\sqrt{n^\star_N}$, and $|\delta_{N,j}|\le C\sqrt{n^\star_N}\varepsilon_N=O(1)$. Hence
$$
\widehat\delta_{N,j}-\delta_{N,j}
=\frac{(\widehat J^{-1}\widehat\nu_N)_j}{\widehat{\mathrm{se}}_j}-\frac{(J_*^{-1}\bar\nu_N)_j}{\mathrm{se}_j}
=\frac{\mathrm{se}_j}{\widehat{\mathrm{se}}_j}\cdot\frac{(\widehat J^{-1}\widehat\nu_N-J_*^{-1}\bar\nu_N)_j}{\mathrm{se}_j}
+\delta_{N,j}\Bigl(\frac{\mathrm{se}_j}{\widehat{\mathrm{se}}_j}-1\Bigr)=o_p(1).
$$

\textit{Step 2: coverage.} Let $u_N=\Sigma_N^{1/2}e_j/\mathrm{se}_j$, a unit vector, $W_N=u_N^{\trans}\mathcal Z_N$ with $\mathcal Z_N$ of \eqref{eq:sup-thm2-split}, $r_N=\widehat{\mathrm{se}}_j/\mathrm{se}_j\to_p1$ and $z=z_{1-\zeta/2}$. Then
$$
\frac{\bar\theta_{N,j}-\theta_{*,j}}{\mathrm{se}_j}=W_N+\delta_{N,j},
\qquad
\bigl\{|\bar\theta_{N,j}-\theta_{*,j}|\le z\,\widehat{\mathrm{se}}_j\bigr\}=\bigl\{-zr_N-\delta_{N,j}\le W_N\le zr_N-\delta_{N,j}\bigr\}.
$$
By Theorem~\ref{thm:main-distribution}(b) and \Cref{lem:sup-twosource}(b) with $\widehat\Sigma_N=\Sigma_N$, $W_N\Rightarrow\mathcal N(0,1)$, so $\sup_x|\Pr(W_N\le x)-\Phi(x)|\to0$ by P\'olya's theorem \citep[Lemma~2.11]{vandervaart1998}. By \eqref{eq:sup-thm2-shift}, $|\delta_{N,j}-\delta^\circ_{N,j}|\le C\sqrt{n^\star_N}\|\bar\nu_N-\nu^\circ_N\|\to_p0$, and hence $\delta^\circ_{N,j}$ is bounded and the endpoints are $\pm z-\delta^\circ_{N,j}+o_p(1)$. For $\epsilon>0$, with probability tending to one,
$$
\bigl\{-z-\delta^\circ_{N,j}+\epsilon\le W_N\le z-\delta^\circ_{N,j}-\epsilon\bigr\}
\subset\bigl\{|\bar\theta_{N,j}-\theta_{*,j}|\le z\,\widehat{\mathrm{se}}_j\bigr\}
\subset\bigl\{-z-\delta^\circ_{N,j}-\epsilon\le W_N\le z-\delta^\circ_{N,j}+\epsilon\bigr\},
$$
and the outer probabilities are $\Phi(z-\delta^\circ_{N,j})-\Phi(-z-\delta^\circ_{N,j})+O(\epsilon)+o(1)$. Since $\epsilon$ is arbitrary, this gives the coverage.
\end{proof}

\section{Supporting results}
\label{app:sup-auxiliary}

Sections~\ref{app:sup-lemmas}--\ref{app:sup-limits} give the lemmas behind Theorems~\ref{thm:sup-expansion} and~\ref{thm:main-distribution} (\Cref{fig:sup-proof-map}). We state them on $\mathcal E_N$ under Assumptions~\ref{ass:main-geometry}, \ref{ass:main-pilot}, \ref{ass:main-schedule}, \ref{ass:main-scores} and~\ref{ass:main-bias}(a), except \Cref{lem:sup-condmclt-scalar,lem:sup-condmclt}, which are general facts about martingale-difference arrays. Sections~\ref{app:sup-feasible} and~\ref{app:sup-finite-aux} give the results that the proof of Theorem~\ref{thm:main-feasible} cites: the consistency of the covariance estimators and inference for any window length.

\subsection{Recursion bounds}
\label{app:sup-lemmas}

These lemmas supply what the general expansion (\Cref{thm:sup-expansion}) needs from the recursion.

\begin{lemma}[Innovation moments]
\label{lem:sup-innovation}
Under Assumptions~\ref{ass:main-geometry}--\ref{ass:main-scores} and~\ref{ass:main-bias}(a), on $\mathcal E_N$, for all $k$, $\theta\in\mathcal T_N$ and $s\in[2,q]$, $\E_N(\|\xi_{k+1}(\theta)\|^s\mid\cF_{N,k})\le Cm_N^{-s/2}$.
\end{lemma}

\begin{proof}
Since $\|v\|^q\le d^{q/2-1}\sum_{j=1}^d|v_j|^q$, it suffices to bound one coordinate, and we take $d=1$. Fix $k$ and $\theta\in\mathcal T_N\subset B(\widehat\theta_N,r_*)$, take expectations conditional on $\cF_{N,k}$, and write $m=m_N$, $\mathcal B=\mathcal B_{k+1}$, $g^{\mathcal Q}_i=g^{\mathcal Q}_{k+1,i}(\theta)$ and $h^{\mathcal Q}=N^{-1}\sum_{i=1}^Ng^{\mathcal Q}_i=h_N(\theta)+\nu_{k+1}(\theta)$. Then
$$
m\,\xi_{k+1}(\theta)=\sum_{i\in\mathcal B}\bigl\{\widehat s_{k+1,i}(\theta)-h^{\mathcal Q}\bigr\}=\sum_{i\in\mathcal B}\xi^{\rm b}_i+\sum_{i\in\mathcal B}\xi^{\rm s}_i,
\qquad
\xi^{\rm b}_i=g^{\mathcal Q}_i-h^{\mathcal Q},
\qquad
\xi^{\rm s}_i=\widehat s_{k+1,i}(\theta)-g^{\mathcal Q}_i .
$$
Both sums are bounded with the moment inequality for independent centered $X_1,\ldots,X_n$ \citep[Section~9.4]{linbai2010},
\begin{equation}
\E\Bigl|\sum_{i=1}^nX_i\Bigr|^q\le C_qn^{q/2-1}\sum_{i=1}^n\E|X_i|^q .
\label{eq:sup-innov-rosenthal}
\end{equation}

\textit{Batch error.} Since $t\mapsto|t|^q$ is convex, Hoeffding's comparison \citep[Proposition~A.1.9]{vandervaartwellner1996} bounds the moment of the sum over $\mathcal B$ by that of $m$ observations $I_1,\ldots,I_m$ drawn uniformly with replacement, which are i.i.d.\ with mean $N^{-1}\sum_i\xi^{\rm b}_i=0$. By \eqref{eq:sup-innov-rosenthal}, Jensen's inequality $|h^{\mathcal Q}|^q\le N^{-1}\sum_i|g^{\mathcal Q}_i|^q$ and Assumption~\ref{ass:main-scores}(a),
$$
\E\Bigl|\sum_{i\in\mathcal B}\xi^{\rm b}_i\Bigr|^q\le\E\Bigl|\sum_{l=1}^m\xi^{\rm b}_{I_l}\Bigr|^q\le C_qm^{q/2}\,\frac1N\sum_{i=1}^N|g^{\mathcal Q}_i-h^{\mathcal Q}|^q\le2^qC_qm^{q/2}\,\frac1N\sum_{i=1}^N|g^{\mathcal Q}_i|^q\le Cm^{q/2}.
$$

\textit{Simulation error.} Given $\mathcal B$, the $\xi^{\rm s}_i$ are independent and centered, and $\Pr(i\in\mathcal B)=m/N$, so by \eqref{eq:sup-innov-rosenthal} and Assumption~\ref{ass:main-scores}(a)
$$
\E\Bigl|\sum_{i\in\mathcal B}\xi^{\rm s}_i\Bigr|^q\le C_qm^{q/2-1}\,\E\sum_{i\in\mathcal B}\E\bigl(|\xi^{\rm s}_i|^q\bigm|\mathcal B\bigr)=C_qm^{q/2}\,\frac1N\sum_{i=1}^N\E|\xi^{\rm s}_i|^q\le Cm^{q/2}.
$$

\textit{Conclusion.} By Minkowski's inequality and Lyapunov's inequality,
$$
\bigl(\E|\xi_{k+1}(\theta)|^q\bigr)^{1/q}\le\frac1m\bigl(Cm^{1/2}+Cm^{1/2}\bigr)=Cm^{-1/2},
\qquad
\E|\xi_{k+1}(\theta)|^s\le Cm^{-s/2}\quad(2\le s\le q).
$$
\end{proof}

\begin{lemma}[One-step bound]
\label{lem:sup-onestep}
Under Assumptions~\ref{ass:main-geometry}--\ref{ass:main-scores} and~\ref{ass:main-bias}(a), on $\mathcal E_N$, let $\Delta_k=\theta_k-\widehat\theta_N$, $0<\gamma_{k+1}\le1/\lambda^*$, and $\theta_k\in\mathcal T_N$, and set $w_k=\Delta_k+\gamma_{k+1}\{h_N(\theta_k)+\nu_{k+1}(\theta_k)\}$, which is $\cF_{N,k}$-measurable. Then
$$
\|w_k\|\le(1-\lambda_*\gamma_{k+1}/2)\|\Delta_k\|+\gamma_{k+1}\varepsilon_N,
\qquad
\|\Delta_{k+1}\|\le\|w_k+\gamma_{k+1}\xi_{k+1}\| .
$$
\end{lemma}

\begin{proof}
Write $\gamma=\gamma_{k+1}$. By the expansion of $h_N$ in Section~\ref{sec:sup-notation},
$$
w_k=\Delta_k+\gamma\{h_N(\theta_k)+\nu_{k+1}(\theta_k)\}=(I-\gamma J_N)\Delta_k+\gamma R_h(\theta_k)+\gamma\nu_{k+1}(\theta_k).
$$
On $\mathcal E_N$, $\lambda_*I\preceq J_N\preceq\lambda^*I$ and $\gamma\lambda^*\le1$, so $0\preceq I-\gamma J_N\preceq(1-\gamma\lambda_*)I$. Since $\theta_k\in\mathcal T_N\subset B(\widehat\theta_N,r_*)$ and $C_hr_*\le\lambda_*/2$ (Assumption~\ref{ass:main-geometry}(b)), $\|R_h(\theta_k)\|\le C_h\|\Delta_k\|^2\le(\lambda_*/2)\|\Delta_k\|$. With $\|\nu_{k+1}(\theta_k)\|\le\varepsilon_N$,
$$
\|w_k\|\le(1-\gamma\lambda_*)\|\Delta_k\|+\gamma\frac{\lambda_*}2\|\Delta_k\|+\gamma\varepsilon_N=\Bigl(1-\frac{\lambda_*\gamma}2\Bigr)\|\Delta_k\|+\gamma\varepsilon_N .
$$
For the second inequality, $H_{k+1}(\theta_k)=h_N(\theta_k)+\nu_{k+1}(\theta_k)+\xi_{k+1}$ gives $\theta_k+\gamma H_{k+1}(\theta_k)=\widehat\theta_N+w_k+\gamma\xi_{k+1}$. The projection onto the closed convex set $\mathcal T_N$ is nonexpansive and leaves $\widehat\theta_N\in\mathcal T_N$ fixed, so
$$
\|\Delta_{k+1}\|=\bigl\|\Pi_{\mathcal T_N}(\widehat\theta_N+w_k+\gamma\xi_{k+1})-\Pi_{\mathcal T_N}(\widehat\theta_N)\bigr\|\le\|w_k+\gamma\xi_{k+1}\| .
$$
\end{proof}

\begin{lemma}[Comparison of sums]
\label{lem:sup-sums}
Let $\gamma_j=\gamma_0(j+k_0)^{-\alpha}$, $\alpha\in(1/2,1)$, and $c>0$, $s\ge0$. There is $C=C(c,s,\alpha,\gamma_0,k_0)$ with
$$
\sup_{k\ge1}\ \gamma_k^{-s}\sum_{i=1}^{k}\gamma_i^{1+s}\exp\Bigl(-c\sum_{\ell=i+1}^{k}\gamma_\ell\Bigr)\le C ,
$$
and, summed over the upper index instead, $\sup_{i\ge1}\sum_{k\ge i}\gamma_k\exp(-c\sum_{\ell=i+1}^{k}\gamma_\ell)\le C$.
\end{lemma}

\begin{proof}
We follow the proof of Lemma~B.2 of \citet{chenetal2020}, which bounds the same sum written as a recursion.

\textit{Step 1: $s=0$.} Fix $k$ and put $W_i=\exp(-c\sum_{\ell=i+1}^k\gamma_\ell)$ for $0\le i\le k$, so that $W_k=1$ and $W_{i-1}=W_ie^{-c\gamma_i}$. Since $1-e^{-x}\ge xe^{-x}$,
$$
\begin{gathered}
W_i-W_{i-1}=W_i\bigl(1-e^{-c\gamma_i}\bigr)\ge c\gamma_ie^{-c\gamma_1}W_i,\\
\sum_{i=1}^k\gamma_iW_i\le\frac{e^{c\gamma_1}}c\sum_{i=1}^k(W_i-W_{i-1})=\frac{e^{c\gamma_1}}c(W_k-W_0)\le\frac{e^{c\gamma_1}}c .
\end{gathered}
$$
In the upper index, fix $i$ and put $W'_k=\exp(-c\sum_{\ell=i+1}^k\gamma_\ell)$ for $k\ge i$, so that $W'_i=1$ and $W'_{k-1}=W'_ke^{c\gamma_k}$. Then
$$
W'_{k-1}-W'_k=W'_k\bigl(e^{c\gamma_k}-1\bigr)\ge c\gamma_kW'_k,
\qquad
\sum_{k\ge i}\gamma_kW'_k\le\gamma_i+\frac1c\sum_{k>i}(W'_{k-1}-W'_k)\le\gamma_1+\frac1c .
$$

\textit{Step 2: $s>0$.} For $k/2\le i\le k$, $\gamma_i/\gamma_k=\{(k+k_0)/(i+k_0)\}^\alpha\le2^\alpha$, so by Step~1
$$
\gamma_k^{-s}\sum_{k/2\le i\le k}\gamma_i^{1+s}W_i\le2^{\alpha s}\sum_{i\le k}\gamma_iW_i\le C .
$$
For $i<k/2$, $\gamma_i\le\gamma_1$ and $\sum_{\ell=i+1}^k\gamma_\ell\ge(k/2)\gamma_k$, so
$$
\gamma_k^{-s}\sum_{i<k/2}\gamma_i^{1+s}W_i\le\frac k2\,\gamma_1^{1+s}\gamma_k^{-s}\exp\Bigl(-\frac c2k\gamma_k\Bigr)\le C,
$$
because $k\gamma_k\asymp k^{1-\alpha}\to\infty$ for $\alpha<1$, and hence the exponential beats every power of $k$.
\end{proof}

\begin{lemma}[Moment bounds with a bias floor]
\label{lem:sup-moments}
Under Assumptions~\ref{ass:main-geometry}--\ref{ass:main-scores} and~\ref{ass:main-bias}(a), on $\mathcal E_N$, there is $C$ such that for $0\le k\le K_N+1$ and $s\in[1,q]$,
$$
\bigl(\E_N\|\Delta_k\|^s\bigr)^{1/s}\le C\Bigl\{\exp\Bigl(-\frac{\lambda_*}{4q}\sum_{j=1}^{k}\gamma_j\Bigr)r_0+\Bigl(\frac{\gamma_k}{m_N}\Bigr)^{1/2}+\varepsilon_N\Bigr\}.
$$
\end{lemma}

\begin{proof}
The proof follows that of Lemma~3.2 of \citet{chenetal2020}, which bounds the second and fourth moments for exact gradients without projection: expand a power of the norm, separate contraction from noise with Young's inequality, and solve the resulting recursion. Here the $q$th power is expanded to second order, as in \citet[Section~9.4]{linbai2010}, and the bias is added. $L^p$ bounds of the same form are in \citet{godichon2019}. Every iterate lies in $\mathcal T_N$. Hence \Cref{lem:sup-innovation,lem:sup-onestep} apply at every $k$. Write $\gamma=\gamma_{k+1}$, $m=m_N$, $\varepsilon=\varepsilon_N$ and $t=\lambda_*\gamma/2\le1/2$.

\textit{Step 1: the drift part.} By \Cref{lem:sup-onestep}, $\|w_k\|\le(1-t)\|\Delta_k\|+t\cdot2\varepsilon/\lambda_*$, a convex combination, so by the convexity of $x\mapsto x^q$
$$
\|w_k\|^q\le(1-t)\|\Delta_k\|^q+t\Bigl(\frac{2\varepsilon}{\lambda_*}\Bigr)^q=(1-t)\|\Delta_k\|^q+\Bigl(\frac{\lambda_*}2\Bigr)^{1-q}\gamma\varepsilon^q .
$$

\textit{Step 2: the noise part.} For $q\ge2$ the Hessian of $x\mapsto\|x\|^q$ has norm at most $q(q-1)\|x\|^{q-2}$, and $\|a+ub\|^{q-2}\le\max(1,2^{q-3})(\|a\|^{q-2}+\|b\|^{q-2})$ for $0\le u\le1$, so a second-order Taylor expansion gives
$$
\|a+b\|^q\le\|a\|^q+q\|a\|^{q-2}\langle a,b\rangle+C_q\bigl(\|a\|^{q-2}\|b\|^2+\|b\|^q\bigr),\qquad C_q=\tfrac12q(q-1)\max(1,2^{q-3}).
$$
Take $a=w_k$, which is $\cF_{N,k}$-measurable, and $b=\gamma\xi_{k+1}$, which is conditionally centered. Hence the linear term vanishes. With $\|\Delta_{k+1}\|\le\|w_k+\gamma\xi_{k+1}\|$ and \Cref{lem:sup-innovation},
$$
\E(\|\Delta_{k+1}\|^q\mid\cF_{N,k})\le\|w_k\|^q+C\bigl(\gamma^2m^{-1}\|w_k\|^{q-2}+\gamma^qm^{-q/2}\bigr).
$$

\textit{Step 3: one update.} Young's inequality with exponents $q/(q-2)$ and $q/2$, and $\gamma\le\gamma_1$, give
$$
\begin{gathered}
\gamma^2m^{-1}\|w_k\|^{q-2}\le\delta\gamma\|w_k\|^q+C_\delta\gamma^{1+q/2}m^{-q/2}=\delta\gamma\|w_k\|^q+C_\delta\gamma\Bigl(\frac\gamma m\Bigr)^{q/2},\\
\gamma^qm^{-q/2}\le\gamma_1^{q/2-1}\gamma\Bigl(\frac\gamma m\Bigr)^{q/2}.
\end{gathered}
$$
Choose $\delta$ with $C\delta\le\lambda_*/4$, so that the coefficient of $\|w_k\|^q$ is at most $1+t/2$, and $(1+t/2)(1-t)\le1-t/2$. With Step~1,
\begin{equation}
\E(\|\Delta_{k+1}\|^q\mid\cF_{N,k})\le\Bigl(1-\frac{\lambda_*\gamma_{k+1}}4\Bigr)\|\Delta_k\|^q+C\gamma_{k+1}\bigl\{\varepsilon^q+(\gamma_{k+1}/m)^{q/2}\bigr\}.
\label{eq:sup-moment-step}
\end{equation}

\textit{Step 4: iteration.} Let $x_k=\E_N\|\Delta_k\|^q$, $c=\lambda_*/4$ and $\beta_i=\varepsilon^q+(\gamma_i/m)^{q/2}$. Taking $\E_N$ in \eqref{eq:sup-moment-step}, unrolling from $x_0\le r_0^q$ (Assumption~\ref{ass:main-pilot}) and using $1-x\le e^{-x}$,
\begin{align*}
x_k&\le\prod_{j=1}^k(1-c\gamma_j)\,x_0+C\sum_{i=1}^k\gamma_i\beta_i\prod_{\ell=i+1}^k(1-c\gamma_\ell)\\
&\le e^{-c\sum_{j\le k}\gamma_j}r_0^q+C\sum_{i=1}^k\bigl\{\gamma_i\varepsilon^q+\gamma_i^{1+q/2}m^{-q/2}\bigr\}e^{-c\sum_{\ell=i+1}^k\gamma_\ell}.
\end{align*}
\Cref{lem:sup-sums} with $s=0$ for the bias and $s=q/2$ for the noise gives
\begin{equation}
\E_N\|\Delta_k\|^q\le\exp\Bigl(-\frac{\lambda_*}4\sum_{j=1}^k\gamma_j\Bigr)r_0^q+C\bigl\{\varepsilon^q+(\gamma_k/m)^{q/2}\bigr\}.
\label{eq:sup-moment-q}
\end{equation}
Since $(x+y+z)^{1/q}\le x^{1/q}+y^{1/q}+z^{1/q}$ for nonnegative terms, the $q$th root gives the claim for $s=q$, and Lyapunov's inequality gives $s\in[1,q)$.
\end{proof}

\begin{lemma}[Maximal localization and inactive projection]
\label{lem:sup-maximal}
Under Assumptions~\ref{ass:main-geometry}--\ref{ass:main-scores} and~\ref{ass:main-bias}(a), the largest error on the window satisfies $\max_{a_N\le k\le K_N+1}\|\Delta_k\|=o_p(1)$, and with probability tending to one $\theta_k+\gamma_{k+1}H_{k+1}(\theta_k)\in\mathcal T_N$ for every $a_N\le k\le K_N$, so that $\theta_{k+1}=\theta_k+\gamma_{k+1}H_{k+1}(\theta_k)$.
\end{lemma}

\begin{proof}
Write $a=a_N$, $K=K_N$, $L=L_N$, $m=m_N$ and $\varepsilon=\varepsilon_N$, and let $U_k=\|\Delta_k\|+\gamma_{k+1}\|H_{k+1}(\theta_k)\|$, the largest distance from $\widehat\theta_N$ of the iterate and of its proposal.

\textit{Step 1: a pointwise bound.} On $\mathcal T_N$, $\|h_N(\theta_k)\|\le\|J_N\Delta_k\|+C_h\|\Delta_k\|^2\le(\lambda^*+\lambda_*/2)\|\Delta_k\|\le2\lambda^*\|\Delta_k\|$ (Assumption~\ref{ass:main-geometry}(b)), so
$$
U_k\le\|\Delta_k\|+\gamma_{k+1}\bigl\{2\lambda^*\|\Delta_k\|+\varepsilon+\|\xi_{k+1}\|\bigr\}\le C\bigl(\|\Delta_k\|+\varepsilon+\gamma_{k+1}\|\xi_{k+1}\|\bigr).
$$

\textit{Step 2: a union bound over the window.} By Markov's inequality, \eqref{eq:sup-moment-q}, whose right side decreases in $k$, \Cref{lem:sup-innovation} and $\gamma_{k+1}^qm^{-q/2}\le C(\gamma_{k+1}/m)^{q/2}$, for every $\delta>0$
\begin{align*}
\Pr_N\Bigl(\max_{a\le k\le K}U_k>\delta\Bigr)
&\le\sum_{k=a}^K\frac{\E_NU_k^q}{\delta^q}
\le\frac C{\delta^q}\sum_{k=a}^K\bigl\{\E_N\|\Delta_k\|^q+\varepsilon^q+\gamma_{k+1}^q\E_N\|\xi_{k+1}\|^q\bigr\}\\
&\le\frac{CL}{\delta^q}\Bigl\{\exp\Bigl(-\frac{\lambda_*}4\sum_{j\le a}\gamma_j\Bigr)+\Bigl(\frac{\gamma_a}m\Bigr)^{q/2}+\varepsilon^q\Bigr\}.
\end{align*}

\textit{Step 3: the three terms vanish.} Since $b_N/K\to\bar b\in(0,1)$ (Assumption~\ref{ass:main-schedule}), $L\asymp a\asymp K$, $\gamma_a\asymp K^{-\alpha}$ and $\sum_{j\le a}\gamma_j\asymp K^{1-\alpha}$, so, with $m\ge1$,
$$
L\exp\Bigl(-\frac{\lambda_*}4\sum_{j\le a}\gamma_j\Bigr)=O\bigl\{Ke^{-K^{1-\alpha}/C}\bigr\}\to0,
\quad
L\Bigl(\frac{\gamma_a}m\Bigr)^{q/2}=O\bigl(K^{1-\alpha q/2}\bigr)\to0,
\quad
L\varepsilon^q\le K\varepsilon^q\to0 .
$$
The second limit uses $\alpha q/2>1$ ($\alpha>1/2$, $q\ge4$), the only condition that links $\alpha$ and $q$, and the third is $K_N\varepsilon_N^q\to0$ (Assumption~\ref{ass:main-bias}(a)). The same bound holds for the single term $\|\Delta_{K+1}\|$, and $\|\Delta_k\|\le U_k$, which gives the first claim.

\textit{Step 4: the projection is inactive.} On $\mathcal E_N$, $B(\widehat\theta_N,d_0)\subset\mathcal T_N$ with $d_0=r-r_0$ (Section~\ref{sec:sup-notation}). The proposal satisfies $\|\theta_k+\gamma_{k+1}H_{k+1}(\theta_k)-\widehat\theta_N\|\le U_k$, so on $\{\max_{a\le k\le K}U_k<d_0\}$ every proposal lies in $\mathcal T_N$ and $\Pi_{\mathcal T_N}$ leaves it unchanged. By Steps~2--3 with $\delta=d_0$, this event has probability at least $1-\eta-o(1)$, and $\eta$ is arbitrary.
\end{proof}

\subsection{A conditional martingale central limit theorem}
\label{app:sup-condmclt}

\Cref{lem:sup-condmclt-scalar,lem:sup-condmclt} are general facts about martingale-difference arrays, independent of the assumptions of the paper. For each $N$, on a probability space $(\Omega,\mathcal A,\Pr)$ that may change with $N$, let $\mathcal G_{N,0}\subset\cdots\subset\mathcal G_{N,n_N}\subset\mathcal A$ be $\sigma$-fields, $\mathcal E_N\in\mathcal G_{N,0}$, and $X_{N,j}$ real and $\mathcal G_{N,j}$-measurable, $1\le j\le n_N$. Write $\E_{j-1}=\E(\cdot\mid\mathcal G_{N,j-1})$ and $\sigma_{N,j}^2=\E_{j-1}(X_{N,j}^2)\in[0,\infty]$. The proof applies Theorem~35.12 of \citet{billingsley1995} under $\Pr(\cdot\mid A_N)$ for events $A_N$ of the initial $\sigma$-field, the change of measure of Lemma~13 of \citet{chenetal2026slim}. Conditioning on events of an initial $\sigma$-field is also the device behind mixing and stable convergence \citep{aldouseagleson1978,hauslerluschgy2015}, which here must hold for initial $\sigma$-fields that change with $N$. Conditional limit theorems of this kind are in the spirit of \citet{bulinski2017}.

\begin{lemma}[Conditional martingale central limit theorem, scalar form]
\label{lem:sup-condmclt-scalar}
Suppose that, for a constant $C_0$,
\begin{enumerate}[label=(A\arabic*),leftmargin=3em,start=0]
\item $\ind_{\mathcal E_N}\sum_{j=1}^{n_N}\sigma_{N,j}^2\le C_0$ almost surely;
\item $\E_{j-1}(\ind_{\mathcal E_N}X_{N,j})=0$ almost surely, for every $j$;
\end{enumerate}
and that, for a constant $\sigma^2\ge0$ and every $\varepsilon>0$,
\begin{enumerate}[label=(\roman*),leftmargin=3em]
\item $\ind_{\mathcal E_N}\bigl|\sum_j\sigma_{N,j}^2-\sigma^2\bigr|\to_p0$;
\item $\ind_{\mathcal E_N}\sum_j\E_{j-1}\{X_{N,j}^2\ind(|X_{N,j}|>\varepsilon)\}\to_p0$.
\end{enumerate}
Let $M_N=\sum_{j=1}^{n_N}X_{N,j}$ and $\varphi(t)=\exp(-t^2\sigma^2/2)$. Then for every $t\in\R$:
\begin{enumerate}[label=(\alph*),leftmargin=3em]
\item $\E\bigl\{\ind_{\mathcal E_N}\bigl|\E(\exp(\mathrm itM_N)\mid\mathcal G_{N,0})-\varphi(t)\bigr|\bigr\}\to0$;
\item $\E\{\ind_{\mathcal E_N}\exp(\mathrm itM_N+\mathrm iv^{\trans}W_N)\}-\varphi(t)\,\E\{\ind_{\mathcal E_N}\exp(\mathrm iv^{\trans}W_N)\}\to0$ for every $\mathcal G_{N,0}$-measurable $W_N\in\R^{d'}$ and $v\in\R^{d'}$.
\end{enumerate}
\end{lemma}

The conditional expectation in (A1) exists by (A0). Since the variable in (a) is bounded by $2$, (a) is equivalent to $\ind_{\mathcal E_N}|\E(\exp(\mathrm itM_N)\mid\mathcal G_{N,0})-\varphi(t)|\to_p0$.

\begin{proof}
\textit{Step 1: the array under a conditioned measure.} Let $\widetilde X_{N,j}=\ind_{\mathcal E_N}X_{N,j}$. Since $\mathcal E_N\in\mathcal G_{N,j-1}$, (A0) and (A1) give
$$
\E_{j-1}\widetilde X_{N,j}=0,
\qquad
\E_{j-1}\widetilde X_{N,j}^2=\ind_{\mathcal E_N}\sigma_{N,j}^2,
\qquad
\sum_j\E\widetilde X_{N,j}^2\le C_0,
$$
and the Lindeberg terms of $\widetilde X_{N,j}$ are those in (ii). Let $\N'$ be infinite, $p>0$, and $A_N\in\mathcal G_{N,0}$ with $A_N\subset\mathcal E_N$ and $\Pr(A_N)\ge p$ for $N\in\N'$, and let $\mathrm Q_N=\Pr(\cdot\mid A_N)$. For integrable $F$ and $\mathcal S\in\mathcal G_{N,j}$, $A_N\cap\mathcal S\in\mathcal G_{N,j}$, so
$$
\E_{\mathrm Q_N}(\ind_{\mathcal S}F)=\frac{\E(\ind_{A_N\cap\mathcal S}F)}{\Pr(A_N)}=\frac{\E\{\ind_{A_N\cap\mathcal S}\E(F\mid\mathcal G_{N,j})\}}{\Pr(A_N)}=\E_{\mathrm Q_N}\{\ind_{\mathcal S}\E(F\mid\mathcal G_{N,j})\}:
$$
conditional expectations given $\mathcal G_{N,j}$ are the same under $\mathrm Q_N$ as under $\Pr$. This is where $A_N\in\mathcal G_{N,0}$ is used. So $\widetilde X_{N,j}$ is a martingale-difference array under $\mathrm Q_N$, with the same conditional variances and Lindeberg terms and $\sum_j\E_{\mathrm Q_N}\widetilde X_{N,j}^2\le C_0/p$. For any $U_N$ and $\delta>0$,
$$
\mathrm Q_N(|U_N|>\delta)=\frac{\Pr(A_N\cap\{|U_N|>\delta\})}{\Pr(A_N)}\le\frac{\Pr(\ind_{\mathcal E_N}|U_N|>\delta)}p,
$$
so (i) and (ii) hold in $\mathrm Q_N$-probability along $\N'$.

\textit{Step 2: the limit under $\mathrm Q_N$.} Put a zero difference in front, $Y_{N,1}=0$ and $Y_{N,j+1}=\widetilde X_{N,j}$, with $\cF^{\rm B}_{N,0}=\{\emptyset,\Omega\}$ and $\cF^{\rm B}_{N,k}=\mathcal G_{N,k-1}$, so that $\sum_kY_{N,k}=M_N$ $\mathrm Q_N$-a.s. Theorem~35.12 of \citet{billingsley1995}, which allows probability spaces that change with $n$, applies under $\mathrm Q_N$. The conditional variances sum to $\ind_{\mathcal E_N}\sum_j\sigma_{N,j}^2\to\sigma^2$ by (i). With $\Lambda_N=\ind_{\mathcal E_N}\sum_j\E_{j-1}\{X_{N,j}^2\ind(|X_{N,j}|\ge\varepsilon)\}$, which is at most $C_0$ by (A0) and tends to zero by (ii), the unconditional Lindeberg sum satisfies, for every $\delta>0$,
$$
\E_{\mathrm Q_N}\Lambda_N\le\delta+C_0\,\mathrm Q_N(\Lambda_N>\delta)\to\delta .
$$
So $M_N\Rightarrow\mathcal N(0,\sigma^2)$ under $\mathrm Q_N$ if $\sigma^2>0$, and $\E_{\mathrm Q_N}M_N^2=\E_{\mathrm Q_N}(\ind_{\mathcal E_N}\sum_j\sigma_{N,j}^2)\to0$ if $\sigma^2=0$. In both cases
\begin{equation}
\frac{\E(\ind_{A_N}e^{\mathrm itM_N})}{\Pr(A_N)}=\E_{\mathrm Q_N}e^{\mathrm itM_N}\to\varphi(t)\qquad\text{along }\N' .
\label{eq:sup-mclt-step2}
\end{equation}

\textit{Step 3: claim (a).} Let $\psi_N=\E(e^{\mathrm itM_N}\mid\mathcal G_{N,0})-\varphi(t)$, which is $\mathcal G_{N,0}$-measurable with $|\psi_N|\le2$. If (a) fails, there are $\delta,\eta>0$ and an infinite $\N'$ on which one of the four events $\mathcal E_N\cap\{\pm\operatorname{Re}\psi_N>\delta/2\}$, $\mathcal E_N\cap\{\pm\operatorname{Im}\psi_N>\delta/2\}$, say $A_N=\mathcal E_N\cap\{\operatorname{Re}\psi_N>\delta/2\}$, has probability at least $\eta/4$. By the tower property,
$$
\operatorname{Re}\Bigl\{\frac{\E(\ind_{A_N}e^{\mathrm itM_N})}{\Pr(A_N)}-\varphi(t)\Bigr\}=\frac{\E\{\ind_{A_N}\operatorname{Re}\psi_N\}}{\Pr(A_N)}\ge\frac\delta2\qquad\text{on }\N',
$$
which contradicts \eqref{eq:sup-mclt-step2}. The other three cases are the same. So $\ind_{\mathcal E_N}|\psi_N|\to_p0$, which gives (a) by bounded convergence.

\textit{Step 4: claim (b).} Since $W_N$ and $\mathcal E_N$ are $\mathcal G_{N,0}$-measurable,
$$
\E\{\ind_{\mathcal E_N}e^{\mathrm itM_N+\mathrm iv^{\trans}W_N}\}-\varphi(t)\,\E\{\ind_{\mathcal E_N}e^{\mathrm iv^{\trans}W_N}\}=\E\{\ind_{\mathcal E_N}e^{\mathrm iv^{\trans}W_N}\psi_N\},
$$
which is at most $\E(\ind_{\mathcal E_N}|\psi_N|)\to0$ in absolute value.
\end{proof}

\begin{corollary}[Vector arrays and conditioning on a smaller $\sigma$-field]
\label{lem:sup-condmclt}
In the setting of \Cref{lem:sup-condmclt-scalar}, let $d_{N,j}\in\R^d$ be $\mathcal G_{N,j}$-measurable, with $\ind_{\mathcal E_N}\sum_j\E_{j-1}\|d_{N,j}\|^2\le C_0$ and $\E_{j-1}(\ind_{\mathcal E_N}d_{N,j})=0$ almost surely, and let $\Gamma_0$ be a deterministic positive semidefinite matrix with, for every $\varepsilon>0$,
\begin{enumerate}[label=(\roman*$'$),leftmargin=3em]
\item $\ind_{\mathcal E_N}\bigl\|\sum_j\E_{j-1}(d_{N,j}d_{N,j}^{\trans})-\Gamma_0\bigr\|\to_p0$;
\item $\ind_{\mathcal E_N}\sum_j\E_{j-1}\{\|d_{N,j}\|^2\ind(\|d_{N,j}\|>\varepsilon)\}\to_p0$.
\end{enumerate}
Let $\mathcal H_N\subset\mathcal G_{N,0}$ be a $\sigma$-field with $\mathcal E_N\in\mathcal H_N$, and $\mathcal M_N=\sum_jd_{N,j}$. Then for every $u\in\R^d$:
\begin{enumerate}[label=(\alph*$'$),leftmargin=3em]
\item $\E\bigl\{\ind_{\mathcal E_N}\bigl|\E(\exp(\mathrm iu^{\trans}\mathcal M_N)\mid\mathcal H_N)-\exp(-u^{\trans}\Gamma_0 u/2)\bigr|\bigr\}\to0$;
\item $\E\{\ind_{\mathcal E_N}\exp(\mathrm iu^{\trans}\mathcal M_N+\mathrm iv^{\trans}W_N)\}-\exp(-u^{\trans}\Gamma_0 u/2)\,\E\{\ind_{\mathcal E_N}\exp(\mathrm iv^{\trans}W_N)\}\to0$ for every $\mathcal H_N$-measurable $W_N\in\R^{d'}$ and $v\in\R^{d'}$.
\end{enumerate}
\end{corollary}

\begin{proof}
Fix $u\ne0$ and let $X_{N,j}=u^{\trans}d_{N,j}$, $\sigma^2=u^{\trans}\Gamma_0 u$. The hypotheses of \Cref{lem:sup-condmclt-scalar} hold with the constant $\|u\|^2C_0$, because $X_{N,j}^2\le\|u\|^2\|d_{N,j}\|^2$ and
$$
\begin{gathered}
\Bigl|\sum_j\E_{j-1}X_{N,j}^2-\sigma^2\Bigr|\le\|u\|^2\Bigl\|\sum_j\E_{j-1}(d_{N,j}d_{N,j}^{\trans})-\Gamma_0\Bigr\|,\\
X_{N,j}^2\ind(|X_{N,j}|>\varepsilon)\le\|u\|^2\|d_{N,j}\|^2\ind(\|d_{N,j}\|>\varepsilon/\|u\|).
\end{gathered}
$$
The lemma with $t=1$ gives (a) and (b) with $\mathcal G_{N,0}$, and (b$'$) is (b), since $\mathcal H_N\subset\mathcal G_{N,0}$. For (a$'$), with $\psi_N=\E(\exp(\mathrm iu^{\trans}\mathcal M_N)\mid\mathcal G_{N,0})-\exp(-u^{\trans}\Gamma_0 u/2)$, the tower property and $\mathcal E_N\in\mathcal H_N$ give
$$
\ind_{\mathcal E_N}\bigl|\E(\exp(\mathrm iu^{\trans}\mathcal M_N)\mid\mathcal H_N)-\exp(-u^{\trans}\Gamma_0 u/2)\bigr|=\bigl|\E(\ind_{\mathcal E_N}\psi_N\mid\mathcal H_N)\bigr|
\le\E(\ind_{\mathcal E_N}|\psi_N|\mid\mathcal H_N),
$$
whose expectation tends to zero by (a).
\end{proof}

\subsection{Limits of the innovations}
\label{app:sup-limits}

\begin{lemma}[Conditional central limit theorem for the innovations]
\label{lem:sup-clt}
Under Assumptions~\ref{ass:main-geometry}--\ref{ass:main-scores} and~\ref{ass:main-bias}(a), let
$$
\mathcal M_N=(m_N/L_N)^{1/2}\sum_{k=a_N}^{K_N}\xi_{k+1}.
$$
For every $u\in\R^d$,
$$
\E\{\exp(\mathrm iu^{\trans}\mathcal M_N)\mid\cF_{N,0}\}\to_p\exp\{-u^{\trans}\Gamma u/2\},
$$
where $\Gamma$ is the limit of the sampler covariance in Assumption~\ref{ass:main-scores}(b). Hence, for every $\cF_{N,0}$-measurable $W_N$ and $v\in\R^{d'}$, $\E\{\exp(\mathrm iu^{\trans}\mathcal M_N+\mathrm iv^{\trans}W_N)\}-\exp(-u^{\trans}\Gamma u/2)\,\E \exp(\mathrm iv^{\trans}W_N)\to0$.
\end{lemma}

\begin{proof}
\textit{Step 1: the array.} Let $d_k=(m_N/L_N)^{1/2}\xi_{k+1}$ for $a_N\le k\le K_N$, so that $\mathcal M_N=\sum_kd_k$. We apply \Cref{lem:sup-condmclt} with
$$
n_N=L_N,\qquad d_{N,j}=d_{a_N+j-1},\qquad\mathcal G_{N,j}=\cF_{N,a_N+j}\ (0\le j\le L_N),\qquad\mathcal H_N=\cF_{N,0},
$$
so that $\E_{j-1}=\E(\cdot\mid\cF_{N,k})$ with $k=a_N+j-1$. On $\mathcal E_N$ the array is a martingale-difference array by the definition of the innovation, and, since $\theta_k\in\mathcal T_N$, \Cref{lem:sup-innovation} gives
$$
\sum_{k=a_N}^{K_N}\E(\|d_k\|^2\mid\cF_{N,k})=\frac{m_N}{L_N}\sum_{k=a_N}^{K_N}\E(\|\xi_{k+1}\|^2\mid\cF_{N,k})\le\frac{m_N}{L_N}\,L_N\,\frac C{m_N}=C .
$$

\textit{Step 2: condition (i).} By \eqref{eq:main-score-moments},
$$
\sum_{k=a_N}^{K_N}\E(d_kd_k^{\trans}\mid\cF_{N,k})=\frac{m_N}{L_N}\sum_{k=a_N}^{K_N}\frac{\Gamma_{N,k+1}(\theta_k)}{m_N}=\frac1{L_N}\sum_{k=a_N}^{K_N}\Gamma_{N,k+1}(\theta_k).
$$
By \Cref{lem:sup-maximal} there is $r_N\downarrow0$ with $\Pr(\max_k\|\Delta_k\|>r_N)\to0$, and on $\{\max_k\|\Delta_k\|\le r_N\}$
\begin{align*}
\Bigl\|\frac1{L_N}\sum_{k=a_N}^{K_N}\Gamma_{N,k+1}(\theta_k)-\Gamma\Bigr\|
&\le\frac1{L_N}\sum_{k=a_N}^{K_N}\|\Gamma_{N,k+1}(\theta_k)-\Gamma_{N,k+1}(\widehat\theta_N)\|\\
&\qquad+\Bigl\|\frac1{L_N}\sum_{k=a_N}^{K_N}\Gamma_{N,k+1}(\widehat\theta_N)-\Gamma\Bigr\|\\
&\le\sup_k\sup_{\|\theta-\widehat\theta_N\|\le r_N}\|\Gamma_{N,k+1}(\theta)-\Gamma_{N,k+1}(\widehat\theta_N)\|\\
&\qquad+\Bigl\|\frac1{L_N}\sum_{k=a_N}^{K_N}\Gamma_{N,k+1}(\widehat\theta_N)-\Gamma\Bigr\|\to_p0,
\end{align*}
by the equicontinuity and the limit in Assumption~\ref{ass:main-scores}(b).

\textit{Step 3: condition (ii).} On $\mathcal E_N$, since $\ind\{\|d_k\|>\varepsilon\}\le(\|d_k\|/\varepsilon)^{q-2}$, \Cref{lem:sup-innovation}, $q>2$ and $L_N\to\infty$ give
\begin{align*}
\sum_k\E\bigl(\|d_k\|^2\ind\{\|d_k\|>\varepsilon\}\bigm|\cF_{N,k}\bigr)&\le\varepsilon^{2-q}\sum_k\E(\|d_k\|^q\mid\cF_{N,k})\\
&\le\varepsilon^{2-q}\Bigl(\frac{m_N}{L_N}\Bigr)^{q/2}L_N\frac C{m_N^{q/2}}=C\varepsilon^{2-q}L_N^{1-q/2}\to0 .
\end{align*}

\textit{Step 4: removing the event.} \Cref{lem:sup-condmclt} with $\Gamma_0=\Gamma$ gives both claims with the indicator $\ind_{\mathcal E_N}$. With $\phi=\exp(-u^{\trans}\Gamma u/2)$, and since the variables have modulus at most one,
\begin{align*}
\Pr\bigl\{|\E(e^{\mathrm iu^{\trans}\mathcal M_N}\mid\cF_{N,0})-\phi|>\delta\bigr\}
&\le\Pr\bigl\{\ind_{\mathcal E_N}|\E(e^{\mathrm iu^{\trans}\mathcal M_N}\mid\cF_{N,0})-\phi|>\delta\bigr\}+\Pr(\mathcal E_N^c),\\
\bigl|\E e^{\mathrm iu^{\trans}\mathcal M_N+\mathrm iv^{\trans}W_N}-\phi\,\E e^{\mathrm iv^{\trans}W_N}\bigr|
&\le\bigl|\E\{\ind_{\mathcal E_N}e^{\mathrm iu^{\trans}\mathcal M_N+\mathrm iv^{\trans}W_N}\}-\phi\,\E\{\ind_{\mathcal E_N}e^{\mathrm iv^{\trans}W_N}\}\bigr|+2\Pr(\mathcal E_N^c),
\end{align*}
and $\Pr(\mathcal E_N^c)\le\eta$ for large $N$, with $\eta$ arbitrary, which gives both claims.
\end{proof}

\begin{lemma}[Two-source limit and studentization]
\label{lem:sup-twosource}
\begin{enumerate}[label=(\alph*),leftmargin=2em]
\item Let $(\mathcal X_N,\mathcal Y_N)\Rightarrow(\mathcal X,\mathcal Y)$ with $\mathcal X\sim\mathcal N(0,V_S)$ and $\mathcal Y\sim\mathcal N(0,V_C)$ independent, and let $G^S_N,G^C_N$ be bounded deterministic matrices with $G^S_NV_SG^{S\trans}_N+G^C_NV_CG^{C\trans}_N=I_d$. Then $G^S_N\mathcal X_N+G^C_N\mathcal Y_N\Rightarrow\mathcal N(0,I_d)$. In particular, if $V_S,V_C\succ0$ and $\kappa_N>0$ is arbitrary, $(V_S+\kappa_N^{-1}V_C)^{-1/2}(\mathcal X_N+\kappa_N^{-1/2}\mathcal Y_N)\Rightarrow\mathcal N(0,I_d)$.
\item Let $\Sigma_N\succ0$ be deterministic, $\Sigma_N^{-1/2}T_N\Rightarrow\mathcal N(0,I_d)$ and $A_N=\Sigma_N^{-1/2}\widehat\Sigma_N\Sigma_N^{-1/2}\to_pI_d$. Then $T_N^{\trans}\widehat\Sigma_N^{-1}T_N\Rightarrow\chi^2_d$ and $T_{N,j}/\widehat\Sigma_{N,jj}^{1/2}\Rightarrow\mathcal N(0,1)$ for every $j$.
\end{enumerate}
\end{lemma}

\begin{proof}
\textit{Part (a).} Let $T_N=G^S_N\mathcal X_N+G^C_N\mathcal Y_N$. The matrices are bounded. Hence every subsequence has a further subsequence along which $G^S_N\to G^S_\infty$ and $G^C_N\to G^C_\infty$. Along it, Slutsky's theorem and the continuous mapping theorem give
$$
T_N\Rightarrow G^S_\infty\mathcal X+G^C_\infty\mathcal Y\sim\mathcal N\bigl(0,\,G^S_\infty V_SG^{S\trans}_\infty+G^C_\infty V_CG^{C\trans}_\infty\bigr)=\mathcal N(0,I_d),
$$
because $\mathcal X$ and $\mathcal Y$ are independent and the constraint passes to the limit. The limit is the same for every subsequence. Hence the whole sequence converges. In the special case,
$$
G^S_N=(V_S+\kappa_N^{-1}V_C)^{-1/2},
\qquad
G^C_N=\kappa_N^{-1/2}(V_S+\kappa_N^{-1}V_C)^{-1/2}=(\kappa_NV_S+V_C)^{-1/2},
$$
so the constraint holds, and $\|G^S_N\|^2\le\|V_S^{-1}\|$ and $\|G^C_N\|^2\le\|V_C^{-1}\|$.

\textit{Part (b).} Let $U_N=\Sigma_N^{-1/2}T_N\Rightarrow\mathcal N(0,I_d)$ and $w_N=\Sigma_N^{1/2}e_j/\Sigma_{N,jj}^{1/2}$, a unit vector. Then
$$
T_N^{\trans}\widehat\Sigma_N^{-1}T_N=U_N^{\trans}A_N^{-1}U_N,
\qquad
\frac{T_{N,j}}{\Sigma_{N,jj}^{1/2}}=w_N^{\trans}U_N,
\qquad
\frac{\widehat\Sigma_{N,jj}}{\Sigma_{N,jj}}=w_N^{\trans}A_Nw_N\to_p1 .
$$
Since $A_N\to_pI_d$, Slutsky's theorem gives $U_N^{\trans}A_N^{-1}U_N\Rightarrow\chi^2_d$. Along a subsequence with $w_N\to w_\infty$, $\|w_\infty\|=1$, $w_N^{\trans}U_N\Rightarrow\mathcal N(0,1)$, and the subsequence argument of part (a) gives $T_{N,j}/\widehat\Sigma_{N,jj}^{1/2}\Rightarrow\mathcal N(0,1)$.
\end{proof}

\subsection{Consistency of the covariance estimators}
\label{app:sup-feasible}

\begin{proposition}[Consistency of the identity-based plug-ins]
\label{prop:sup-plugin}
Suppose \Cref{ass:sup-primitive-model} holds, $m_N/N\to\varpi$ and $\bar\theta_N\to_p\theta_*$. Let $\mathcal P_M\subset\{1,\ldots,N\}$ be a set of $n_M\to\infty$ observations chosen independently of the data (deterministically or at random, with $n_M=N$ for the full pass), and draw, independently across observations and of the optimization, $M\ge2$ exact conditional draws per observation $i\in\mathcal P_M$ at $\bar\theta_N$. $M$ may stay fixed or grow. Let $\widehat g_i$ and $\widehat D_i$ be the Monte Carlo averages of $s_i$ and $\nabla_\theta s_i$, let $\widehat V_i$ be the sample covariance of the $M$ scores (divisor $M-1$), and set
$$
\widehat J=-\frac1{n_M}\sum_{i\in\mathcal P_M}(\widehat D_i+\widehat V_i),\qquad
\widehat\Omega=\frac1{n_M-1}\sum_{i\in\mathcal P_M}(\widehat g_i-\widehat g_{\rm av})(\widehat g_i-\widehat g_{\rm av})^{\trans},\qquad
\widehat V_{\rm av}=\frac1{n_M}\sum_{i\in\mathcal P_M}\widehat V_i,
$$
$\widehat\Omega_{\rm c}=\widehat\Omega-\widehat V_{\rm av}/M$ and $\widehat\Gamma_{\rm c}=(1-m_N/N)\widehat\Omega_{\rm c}+r_z^{-1}\widehat V_{\rm av}$ (these are the $\widehat\Omega$ and $\widehat\Gamma$ of \Cref{subsec:feasible}). Then $\widehat J\to_pJ_*$, $\widehat V_{\rm av}\to_p\E V(\theta_*;Y)$, $\widehat\Omega_{\rm c}\to_p\Omega_*$ and $\widehat\Gamma_{\rm c}\to_p\Gamma$. The uncorrected $\widehat\Omega$ and $\widehat\Gamma=(1-m_N/N)\widehat\Omega+r_z^{-1}\widehat V_{\rm av}$ converge to $\Omega_*+\E V(\theta_*;Y)/M$ and $\Gamma+(1-\varpi)\E V(\theta_*;Y)/M$. So they are consistent when $M\to\infty$ with $N$, as in the full-pass estimator of \Cref{thm:main-feasible}, and their bias for fixed $M$ is positive semidefinite. The simulation cost is $n_MM$ draws, which is constant in $N$ when the user fixes $n_M$.
\end{proposition}

\begin{proof}
Write $n=n_M$, sums over $i\in\mathcal P_M$, $g_i=g_i(\bar\theta_N)$, $V_i=V_i(\bar\theta_N)$, $D_i=D(\bar\theta_N;Y_i)$ and $\bar g=n^{-1}\sum_ig_i$.

\textit{Step 1: the observations and the Monte Carlo errors.} Since $\bar\theta_N$ depends on all observations, we use laws of large numbers uniform over the compact ball $\overline B(\theta_*,2r_1)\subset\Theta_0$, $r_1>0$, which contains $\bar\theta_N$ with probability tending to one because $\bar\theta_N\to_p\theta_*$. The $Y_i$, $i\in\mathcal P_M$, are an i.i.d.\ sample of size $n$, because $\mathcal P_M$ is chosen independently of the data. Given the data, the Monte Carlo errors are independent across observations and centered,
$$
\E(\widehat g_i\mid\text{data})=g_i,\qquad\E(\widehat V_i\mid\text{data})=V_i,\qquad\E(\widehat D_i\mid\text{data})=D_i,
$$
and, by the inequality of \citet[Section~9.4]{linbai2010} with $r=4$ and the envelopes of (P2) and (P6),
$$
\E\bigl(\|\widehat g_i-g_i\|^2\mid\text{data}\bigr)=\frac{\operatorname{tr}V_i}M,
\qquad
\E\bigl(\|\widehat g_i-g_i\|^4\mid\text{data}\bigr)\le\frac C{M^2}\,\E_{\pi_{\bar\theta_N,i}}\|s_i-g_i\|^4,
$$
with the conditional variances of $\widehat V_i$ and $\widehat D_i$ bounded by $C\,\E_{\pi_{\bar\theta_N,i}}\|s_i-g_i\|^4$ and $\E_{\pi_{\bar\theta_N,i}}\|\nabla_\theta s_i\|^2$. The averages of these envelopes over $\mathcal P_M$ are $O_p(1)$.

\textit{Step 2: the linear plug-ins $\widehat V_{\rm av}$ and $\widehat J$.} Split
$$
\widehat V_{\rm av}-\E V(\theta_*;Y)=\Bigl\{\widehat V_{\rm av}-\frac1n\sum_iV_i\Bigr\}+\Bigl\{\frac1n\sum_iV(\bar\theta_N;Y_i)-\E V(\bar\theta_N;Y)\Bigr\}+\bigl\{\E V(\bar\theta_N;Y)-\E V(\theta_*;Y)\bigr\}.
$$
The first term has conditional mean zero and conditional variance $O_p(1/n)$ by Step~1, and hence it is $o_p(1)$ by Chebyshev's inequality. The second is at most the supremum over $\overline B(\theta_*,2r_1)$, which is $o_p(1)$ by the uniform law of large numbers for $V$, continuous by (P4) with the envelope of (P2). The third is $o_p(1)$ by continuity and $\bar\theta_N\to_p\theta_*$. For $\widehat J$, Louis' identity in (P6) gives $\E(\widehat D_i+\widehat V_i\mid\text{data})=\nabla g_i(\bar\theta_N)$, and the same three-term split, with the envelope $M_2$ of (P1), gives $\widehat J\to_p-\E\nabla g(\theta_*;Y)=J_*$.

\textit{Step 3: the quadratic plug-in $\widehat\Omega$ and the correction.} Since $\sum_i(g_i-\bar g)=0$, $\widehat\Omega=T_1+T_2+T_3-T_4$ with
\begin{align*}
T_1&=\frac1{n-1}\sum_i(g_i-\bar g)(g_i-\bar g)^{\trans},
\qquad
T_2=\frac1{n-1}\sum_i\bigl\{(g_i-\bar g)(\widehat g_i-g_i)^{\trans}+(\widehat g_i-g_i)(g_i-\bar g)^{\trans}\bigr\},\\
T_3&=\frac1{n-1}\sum_i(\widehat g_i-g_i)(\widehat g_i-g_i)^{\trans},
\qquad
T_4=\frac n{n-1}(\widehat g_{\rm av}-\bar g)(\widehat g_{\rm av}-\bar g)^{\trans}.
\end{align*}
By the uniform law of large numbers for $g$ and $gg^{\trans}$ (P2) and $\E g(\theta_*;Y)=0$, $T_1\to_p\Omega_*$. By Step~1 and the Cauchy--Schwarz inequality,
\begin{align*}
\E(T_2\mid\text{data})&=0,
\qquad
\E(\|T_2\|^2\mid\text{data})\le\frac C{(n-1)^2}\sum_i\|g_i-\bar g\|^2\frac{\operatorname{tr}V_i}M=O_p\Bigl(\frac1{nM}\Bigr),\\
\E(T_3\mid\text{data})&=\frac1M\,\frac1{n-1}\sum_iV_i,
\qquad
\operatorname{Var}(T_3\mid\text{data})=O_p\Bigl(\frac1{nM^2}\Bigr),\\
\E(\|T_4\|\mid\text{data})&\le\frac n{n-1}\,\frac1{n^2}\sum_i\frac{\operatorname{tr}V_i}M=O_p\Bigl(\frac1{nM}\Bigr).
\end{align*}
Hence, with Step~2 and $1-m_N/N\to1-\varpi$,
$$
\begin{gathered}
\widehat\Omega=\Omega_*+M^{-1}\E V(\theta_*;Y)+o_p(1),\qquad
\widehat\Omega_{\rm c}=\widehat\Omega-\widehat V_{\rm av}/M\to_p\Omega_*,\\
\widehat\Gamma_{\rm c}=(1-m_N/N)\widehat\Omega_{\rm c}+r_z^{-1}\widehat V_{\rm av}\to_p(1-\varpi)\Omega_*+r_z^{-1}\E V(\theta_*;Y)=\Gamma .
\end{gathered}
$$
The bias $M^{-1}\E V(\theta_*;Y)\succeq0$ of $\widehat\Omega$ vanishes as $M\to\infty$, and the uncorrected $\widehat\Gamma$ carries $(1-\varpi)$ times it.
\end{proof}

\begin{remark}[Fresh-score covariance]
\label{rem:sup-fresh-covariance}
For exact draws, or for kernels that are the same at every $k$, such as the restarted chains of \Cref{prop:main-mcmc}, $\Gamma$ can also be estimated from $n_H$ fresh stochastic scores $H^\star_1,\ldots,H^\star_{n_H}$ at $\bar\theta_N$, computed with the batch size and the sampler of the run, independently given the data and the run: $\widehat\Gamma^\star=m_N(n_H-1)^{-1}\sum_\ell(H^\star_\ell-\bar H^\star)(H^\star_\ell-\bar H^\star)^{\trans}$. Given the data and the run, the $H^\star_\ell$ are i.i.d.\ with covariance $\Gamma_N(\bar\theta_N)/m_N$ (by \eqref{eq:main-score-moments}), and the score bias is part of their common mean. On $\mathcal E_N$, \Cref{lem:sup-innovation} with $q\ge4$ bounds the fourth moment of $\sqrt{m_N}(H^\star_\ell-\E H^\star_\ell)$, so $\widehat\Gamma^\star-\Gamma_N(\bar\theta_N)\to_p0$ as $n_H\to\infty$ by Chebyshev's inequality, and $\Gamma_N(\bar\theta_N)\to_p\Gamma$ by Assumption~\ref{ass:main-scores}(b) and $\bar\theta_N-\widehat\theta_N\to_p0$ (\Cref{thm:sup-expansion}).
\end{remark}

\subsection{The finite-recursion covariance}
\label{app:sup-finite-aux}

\begin{theorem}[Inference for any window length, precise form of \Cref{thm:main-feasible}(c)]
\label{thm:sup-any-window}
Suppose Assumptions~\ref{ass:main-geometry}, \ref{ass:main-pilot}, \ref{ass:main-scores} and~\ref{ass:main-bias}(a) hold. Suppose Assumption~\ref{ass:main-schedule} holds with $b_N/K_N\to\bar b\in(0,1)$ replaced by $b_N\ge\bar b K_N$ for a fixed $\bar b\in(0,1)$, so that $1\le L_N\le(1-\bar b)K_N+1$ is otherwise arbitrary and may stay bounded. Let $k_1=\lceil a_N/2\rceil$ and suppose that $\sup_{k_1<s\le K_N}\|\Gamma_{N,s}(\widehat\theta_N)-\Gamma\|\to_p0$. Put $\bar{\mathcal C}_N=\mathcal C_N(J_*,\Gamma)$, $\bar\Sigma_N=N^{-1}V_S+\bar{\mathcal C}_N$, $v_N=\min(\gamma_{a_N},1/L_N)$, $n^\circ_N=\min(N,m_N/v_N)$, and
$$
\nu^\Psi_N=\sum_{s>k_1}\Psi_s(J_N)\,\nu_s(\theta_{s-1}),
$$
with $\Psi_s(J_N)$ as in \eqref{eq:main-finite-cov} with $J=J_N$. Then:
\begin{enumerate}[label=(\roman*)]
\item the eigenvalues of $m_N\bar{\mathcal C}_N$ lie between $cv_N$ and $Cv_N$ for constants $0<c\le C$;
\item if $\sqrt{n^\circ_N}\,\varepsilon_N=O(1)$, then $\|\nu^\Psi_N\|\le C\varepsilon_N$ on $\mathcal E_N$ and $\bar\Sigma_N^{-1/2}(\bar\theta_N-\theta_*-\nu^\Psi_N)\Rightarrow\mathcal N(0,I_d)$, and if $\sqrt{n^\circ_N}\,\varepsilon_N\to0$, then $\bar\Sigma_N^{-1/2}(\bar\theta_N-\theta_*)\Rightarrow\mathcal N(0,I_d)$;
\item if $\sqrt{n^\circ_N}\,\varepsilon_N\to0$, $\widehat J\to_pJ_*$, $\widehat\Omega\to_p\Omega_*$ and $\widehat\Gamma\to_p\Gamma$, then $\bar\Sigma_N^{-1/2}\widehat\Sigma_N\bar\Sigma_N^{-1/2}\to_pI_d$ for $\widehat\Sigma_N=N^{-1}\widehat V_S+\mathcal C_N(\widehat J,\widehat\Gamma)$ of \Cref{subsec:feasible}, and the Wald and coordinate statements of \Cref{thm:main-feasible}(a) hold with this $\widehat\Sigma_N$.
\end{enumerate}
For exact draws $\varepsilon_N=0$, $\nu^\Psi_N=0$, and the covariance condition is $\Gamma_N(\widehat\theta_N)\to_p\Gamma$ of Assumption~\ref{ass:main-scores}(b).
\end{theorem}

The scale $n^\circ_N$ is the effective number of observations processed in the window. For long windows, $L_N\gamma_{a_N}\to\infty$, $n^\circ_N=\min(N,m_NL_N)$ and $m_NL_N\bar{\mathcal C}_N\to V_C$ (\Cref{prop:main-covariance}), so (ii) is Theorem~\ref{thm:main-distribution}(b) with $\nu^\Psi_N$ in place of $J_*^{-1}\bar\nu_N$, and (iii) holds without the uniform covariance condition. For bounded $L_N$, $m_N\bar{\mathcal C}_N\asymp\gamma_{a_N}$: averaging keeps the rate of the last iterate, and the intervals based on $\widehat\Sigma_N$ remain valid.

\begin{proof}
On $\mathcal E_N$ write $a=a_N$, $K=K_N$, $L=L_N$, $m=m_N$, $k_1=\lceil a/2\rceil$ and $t_k=\sum_{\ell\le k}\gamma_\ell$, so that
$$
k_1\asymp a\asymp K,
\qquad
\gamma_{k_1}\asymp\gamma_a\asymp\gamma_K\to0,
\qquad
t_a-t_{k_1}\asymp K^{1-\alpha}.
$$
For $\lambda>0$ and $s\le k$ let $P_{s,k}(\lambda)=\prod_{\ell=s+1}^k(1-\gamma_\ell\lambda)$ and
$$
\Psi_s(\lambda)=\frac{\gamma_s}L\sum_{k=\max(s,a)}^KP_{s,k}(\lambda),
$$
so that $\Psi_s(J)$ of \eqref{eq:main-finite-cov} is $\Psi_s(\lambda)$ applied to the eigenvalues of $J$. Throughout, $\lambda\in[\lambda_*/2,2\lambda^*]$, an interval that contains the spectra of $J_*$, of $J_N$ and, with probability tending to one, of $\widehat J$. $N$ is large enough that $\gamma_{k_1}\lambda\le1/2$, and $c,C$ do not depend on $N$, $s$ or $\lambda$.

\textit{Step 1: bounds on the weights.} \emph{Upper bounds.} For $\ell>k_1$, $1-\gamma_\ell\lambda\in[1/2,1)$, so $P_{s,k}(\lambda)\le e^{-\lambda(t_k-t_s)}$ for $k_1\le s\le k$. A sum of at most $L$ such products is at most $L$, and, by the second bound of \Cref{lem:sup-sums} and $\gamma_k\ge\gamma_K$ for $k\le K$,
$$
\sum_{k=i}^KP_{i,k}(\lambda)\le\frac1{\gamma_K}\sum_{k\ge i}\gamma_ke^{-\lambda(t_k-t_i)}\le\frac C{\gamma_K}.
$$
Writing $P_{s,k}=P_{s,\max(s,a)}P_{\max(s,a),k}$, for $s>k_1$
\begin{equation}
\Psi_s(\lambda)\le\frac{\gamma_s}L\,e^{-\lambda(t_a-t_s)_+}\min\Bigl(L,\frac C{\gamma_K}\Bigr)
\le\omega_s=C\gamma_s\min\Bigl\{1,\frac1{L\gamma_K}\Bigr\}\exp\bigl\{-c(t_a-t_s)_+\bigr\}.
\label{eq:sup-anywin-omega}
\end{equation}
For the derivative, $t e^{-\lambda t}\le(2/\lambda)e^{-\lambda t/2}$ gives
$$
\Bigl|\frac{\mathrm d}{\mathrm d\lambda}P_{s,k}(\lambda)\Bigr|\le2(t_k-t_s)e^{-\lambda(t_k-t_s)}\le\frac4\lambda e^{-\lambda(t_k-t_s)/2},
$$
so $|\Psi_s'(\lambda)|$ obeys \eqref{eq:sup-anywin-omega} with a smaller $c$, and we take $\omega_s$ with that $c$. By \Cref{lem:sup-sums} with exponents $0$ and $1$, and $\sum_{a<s\le K}\gamma_s^p\le L\gamma_a^p$,
\begin{align*}
\sum_{s>k_1}\omega_s&\le C\min\Bigl\{1,\frac1{L\gamma_a}\Bigr\}(1+L\gamma_a)\le C,\\
\sum_{s>k_1}\omega_s^2&\le C\min\Bigl\{1,\frac1{(L\gamma_a)^2}\Bigr\}\gamma_a(1+L\gamma_a)\le C\min\Bigl(\gamma_a,\frac1L\Bigr)=Cv_N,\\
\max_s\omega_s^2&\le C\gamma_a^2\min\Bigl\{1,\frac1{(L\gamma_a)^2}\Bigr\}\le C\gamma_av_N,
\end{align*}
where the second line uses the cases $L\gamma_a\le1$ and $L\gamma_a>1$. For $s\le k_1$, $|1-\gamma_\ell\lambda|\le1$ for every $\ell$, because $\gamma_1\lambda\le2\gamma_1\lambda^*\le2$, so
$$
\|\Psi_s\|\le\frac{\gamma_s}L\,e^{-c(t_a-t_{k_1})}\min\Bigl(L,\frac C{\gamma_K}\Bigr)\le\frac{C\gamma_s}{\gamma_K}e^{-c'K^{1-\alpha}} .
$$

\emph{Lower bound.} Let $L_\lambda=\lfloor1/(2\gamma_{k_1}\lambda)\rfloor\asymp1/\gamma_a$. For $j\le2L_\lambda$ and $x=\gamma_{k_1}\lambda\le1/2$, $(1-x)^j\ge(1-x)^{1/x}\ge1/4$, so a product over at most $2L_\lambda$ factors with $\ell>k_1$ is at least $1/4$. If $L\le L_\lambda$, every $s\in[a-L_\lambda,a)$ reaches all $L$ iterates of the window within $2L_\lambda$ updates, and if $L>L_\lambda$, every $s\in[a,K-L/2]$ reaches at least $\min(L/2,L_\lambda)$ of them within $L_\lambda$ updates. Hence
$$
\sum_{s>k_1}\Psi_s(\lambda)^2\ge
\begin{cases}
L_\lambda\bigl(\frac{\gamma_K}L\cdot\frac L4\bigr)^2\ge c\gamma_a, & L\le L_\lambda,\\[2pt]
\frac L2\Bigl\{\frac{\gamma_K}{4L}\min\bigl(\frac L2,L_\lambda\bigr)\Bigr\}^2\ge\frac cL, & L>L_\lambda,
\end{cases}
\qquad\text{so}\qquad
\inf_{\lambda\in[\lambda_*/2,2\lambda^*]}\sum_{s>k_1}\Psi_s(\lambda)^2\ge cv_N .
$$

\textit{Step 2: $\mathcal C_N$ is continuous relative to its size, which proves (i).} For symmetric $J,J'$ with spectra in $[\lambda_*/2,2\lambda^*]$, write $J=O\operatorname{diag}(\lambda_i)O^{\trans}$ and $J'=O'\operatorname{diag}(\lambda'_j)O'^{\trans}$. Then
$$
\{O^{\trans}(\Psi_s(J)-\Psi_s(J'))O'\}_{ij}=\{\Psi_s(\lambda_i)-\Psi_s(\lambda'_j)\}(O^{\trans}O')_{ij},
\qquad
\{O^{\trans}(J-J')O'\}_{ij}=(\lambda_i-\lambda'_j)(O^{\trans}O')_{ij},
$$
so the mean value theorem and the derivative bound of Step~1 give $\|\Psi_s(J)-\Psi_s(J')\|_F\le C\omega_s\|J-J'\|_F$. Let $\Gamma,\Gamma'$ have eigenvalues in a fixed compact subset of $(0,\infty)$. Since $\Psi_s(J)\Gamma\Psi_s(J)\succeq\lambda_{\min}(\Gamma)\Psi_s(J)^2$ and $\sum_s\Psi_s(J)^2$ has eigenvalues $\sum_s\Psi_s(\lambda_i)^2$, Step~1 gives
$$
cv_N\le\lambda_{\min}\{m\,\mathcal C_N(J,\Gamma)\}\le\|m\,\mathcal C_N(J,\Gamma)\|\le Cv_N .
$$
Moreover, with the indices $s\le k_1$ collected in the exponential term,
\begin{align*}
m\|\mathcal C_N(J',\Gamma')-\mathcal C_N(J,\Gamma)\|&\le C\sum_{s>k_1}\omega_s^2(\|J'-J\|_F+\|\Gamma'-\Gamma\|)+Ce^{-c'K^{1-\alpha}}\\
&\le Cv_N(\|J'-J\|_F+\|\Gamma'-\Gamma\|)+o(v_N),
\end{align*}
since $v_N\ge c/K$. Dividing by the lower bound,
\begin{equation}
\bigl\|\mathcal C_N(J,\Gamma)^{-1/2}\mathcal C_N(J',\Gamma')\mathcal C_N(J,\Gamma)^{-1/2}-I_d\bigr\|\le C(\|J'-J\|_F+\|\Gamma'-\Gamma\|)+o(1),
\label{eq:sup-anywin-relcont}
\end{equation}
uniformly in $L$. With $J=J_*$ and $\Gamma$ the limit of Assumption~\ref{ass:main-scores}(b), the eigenvalue bounds prove (i).

\textit{Step 3: the error is a weighted martingale, the sampler bias and a remainder.} The proof of \Cref{lem:sup-maximal} uses only $a_N\asymp K$, $t_{a_N}\asymp K^{1-\alpha}$ and a union bound over the indices it controls, so it applies on $[k_1,K]$, with $(K-k_1)\varepsilon_N^q\le K_N\varepsilon_N^q\to0$: with probability tending to one the projection is inactive for $k_1\le k\le K$, and $\max_{k_1\le k\le K+1}\|\Delta_k\|=o_p(1)$. On that event, with $\mathcal J_{s,k}=\mathcal J_{s,k}(J_N)$ and $x_s=\xi_s+\nu_s(\theta_{s-1})+R_h(\theta_{s-1})$,
$$
\Delta_s=(I-\gamma_sJ_N)\Delta_{s-1}+\gamma_sx_s,
\qquad
\Delta_k=\mathcal J_{k_1,k}\Delta_{k_1}+\sum_{s=k_1+1}^k\gamma_s\mathcal J_{s,k}x_s\quad(k\ge k_1).
$$
Averaging over $a\le k\le K$ and exchanging the sums,
$$
\frac1L\sum_{k=a}^K\sum_{s=k_1+1}^k\gamma_s\mathcal J_{s,k}x_s=\sum_{s>k_1}\Bigl(\frac{\gamma_s}L\sum_{k=\max(s,a)}^K\mathcal J_{s,k}\Bigr)x_s=\sum_{s>k_1}\Psi_s(J_N)x_s,
$$
so
$$
\bar\theta_N-\widehat\theta_N=\sum_{s>k_1}\Psi_s(J_N)\xi_s+\nu^\Psi_N+B_N,
\qquad
B_N=\frac1L\sum_{k=a}^K\mathcal J_{k_1,k}\Delta_{k_1}+\sum_{s>k_1}\Psi_s(J_N)R_h(\theta_{s-1}).
$$
By Step~1, $\|\nu^\Psi_N\|\le\varepsilon_N\sum_{s>k_1}\omega_s\le C\varepsilon_N$, which is the first claim of (ii). For $B_N$, $\|\Delta_{k_1}\|\le2r$ and the burn-in condition of Assumption~\ref{ass:main-schedule} bound the start, and \Cref{lem:sup-moments} bounds the curvature:
$$
\begin{gathered}
\Bigl\|\frac1L\sum_{k=a}^K\mathcal J_{k_1,k}\Delta_{k_1}\Bigr\|\le2re^{-c'K^{1-\alpha}}=o\Bigl(\frac{\gamma_a}m\Bigr),\\
\E_N\Bigl\|\sum_{s>k_1}\Psi_s(J_N)R_h(\theta_{s-1})\Bigr\|\le C_h\sum_{s>k_1}\omega_s\E_N\|\Delta_{s-1}\|^2\le C\Bigl(\frac{\gamma_a}m+\varepsilon_N^2\Bigr),
\end{gathered}
$$
using $m\le N$. By (i), $\bar\Sigma_N\succeq\bar{\mathcal C}_N\succeq c(v_N/m)I_d$ and $\bar\Sigma_N\succeq N^{-1}V_S$, so $\|\bar\Sigma_N^{-1/2}\|\le C\sqrt{n^\circ_N}$, and, with $v_N^{-1/2}=\max(\gamma_a^{-1/2},L^{1/2})$,
\begin{align*}
\|\bar\Sigma_N^{-1/2}B_N\|&=O_p\Bigl\{\frac{\gamma_a}m\Bigl(\frac m{v_N}\Bigr)^{1/2}+\sqrt{n^\circ_N}\,\varepsilon_N^2\Bigr\}\\
&=O_p\bigl\{m^{-1/2}\max(\gamma_a^{1/2},\gamma_aL^{1/2})+\varepsilon_N\sqrt{n^\circ_N}\,\varepsilon_N\bigr\}=o_p(1),
\end{align*}
because $\gamma_aL^{1/2}\le C\gamma_KK^{1/2}\asymp K^{1/2-\alpha}\to0$, $\varepsilon_N\to0$ and $\sqrt{n^\circ_N}\,\varepsilon_N=O(1)$.

\textit{Step 4: the martingale part.} Let $d_s=\bar{\mathcal C}_N^{-1/2}\Psi_s(J_N)\xi_s$ for $k_1<s\le K$. We apply \Cref{lem:sup-condmclt} with $\Gamma_0=I_d$ and
$$
n_N=K-k_1,\qquad d_{N,j}=d_{k_1+j},\qquad\mathcal G_{N,j}=\cF_{N,k_1+j}\ (0\le j\le n_N),\qquad\mathcal H_N=\cF_{N,0}.
$$
The weights $\Psi_s(J_N)$ are $\cF_{N,0}$-measurable and $\bar{\mathcal C}_N$ is deterministic. Hence $d_{N,j}$ is $\mathcal G_{N,j}$-measurable and centered given $\mathcal G_{N,j-1}=\cF_{N,s-1}$. By \eqref{eq:main-score-moments},
$$
\sum_{s>k_1}\E(d_sd_s^{\trans}\mid\cF_{N,s-1})=\bar{\mathcal C}_N^{-1/2}\Bigl\{\frac1m\sum_{s>k_1}\Psi_s(J_N)\Gamma_{N,s}(\theta_{s-1})\Psi_s(J_N)\Bigr\}\bar{\mathcal C}_N^{-1/2}.
$$
\emph{Condition (i).} Replacing $\Gamma_{N,s}(\theta_{s-1})$ by $\Gamma$ costs at most
$$
\sup_{s>k_1}\Bigl\{\|\Gamma_{N,s}(\theta_{s-1})-\Gamma_{N,s}(\widehat\theta_N)\|+\|\Gamma_{N,s}(\widehat\theta_N)-\Gamma\|\Bigr\}\cdot\|\bar{\mathcal C}_N^{-1/2}\|^2\frac1m\sum_s\|\Psi_s(J_N)\|^2=o_p(1)\cdot O(1),
$$
by the equicontinuity of Assumption~\ref{ass:main-scores}(b) with $\max_{s>k_1}\|\Delta_{s-1}\|=o_p(1)$, the hypothesis of the theorem, and Steps~1--2. Adding the indices $s\le k_1$ changes the sum by $o(1)$, and
$$
\bar{\mathcal C}_N^{-1/2}\mathcal C_N(J_N,\Gamma)\bar{\mathcal C}_N^{-1/2}\to_pI_d
$$
by \eqref{eq:sup-anywin-relcont} and $J_N\to_pJ_*$. The sum of conditional second moments is at most $C$ on $\mathcal E_N$ by \Cref{lem:sup-innovation} and Step~2.

\emph{Condition (ii).} By \Cref{lem:sup-innovation}, $\E(\|\xi_s\|^q\mid\cF_{N,s-1})\le Cm^{-q/2}$, and by (i), $\|\bar{\mathcal C}_N^{-1/2}\Psi_s\|^2\le C\omega_s^2m/v_N$. So, with the three bounds of Step~1,
$$
\sum_s\E(\|d_s\|^q\mid\cF_{N,s-1})\le C\sum_s\Bigl(\frac{\omega_s^2}{v_N}\Bigr)^{q/2}\le C\Bigl(\max_s\frac{\omega_s^2}{v_N}\Bigr)^{q/2-1}\sum_s\frac{\omega_s^2}{v_N}\le C\gamma_a^{q/2-1}\to0 .
$$
Removing the indicator of $\mathcal E_N$, which changes each probability by at most $\Pr\{\mathcal E_N^c\}\le\eta$ with $\eta$ arbitrary, $\mathcal Y_N=\bar{\mathcal C}_N^{-1/2}\sum_{s>k_1}\Psi_s(J_N)\xi_s\Rightarrow\mathcal N(0,I_d)$, asymptotically independently of the $\cF_{N,0}$-measurable $\mathcal X_N=\sqrt N(\widehat\theta_N-\theta_*)$.

\textit{Step 5: the two sources combine, which proves (ii).} By Step~3,
$$
\bar\Sigma_N^{-1/2}(\bar\theta_N-\theta_*-\nu^\Psi_N)=G^S_N\mathcal X_N+G^C_N\mathcal Y_N+\bar\Sigma_N^{-1/2}B_N,
\qquad
G^S_N=\bar\Sigma_N^{-1/2}N^{-1/2},\quad G^C_N=\bar\Sigma_N^{-1/2}\bar{\mathcal C}_N^{1/2},
$$
with deterministic matrices that satisfy
$$
G^S_NV_SG^{S\trans}_N+G^C_NG^{C\trans}_N=\bar\Sigma_N^{-1/2}\bigl(N^{-1}V_S+\bar{\mathcal C}_N\bigr)\bar\Sigma_N^{-1/2}=I_d,
\qquad
\|G^S_N\|^2\le\|V_S^{-1}\|,\qquad\|G^C_N\|\le1 .
$$
Since $(\mathcal X_N,\mathcal Y_N)\Rightarrow(\mathcal X,\mathcal Y)$ with independent $\mathcal X\sim\mathcal N(0,V_S)$ and $\mathcal Y\sim\mathcal N(0,I_d)$, \Cref{lem:sup-twosource}(a) with $V_C=I_d$ and $\|\bar\Sigma_N^{-1/2}B_N\|=o_p(1)$ give the second claim of (ii). If $\sqrt{n^\circ_N}\,\varepsilon_N\to0$, then $\|\bar\Sigma_N^{-1/2}\nu^\Psi_N\|\le C\sqrt{n^\circ_N}\,\varepsilon_N\to0$, which gives the last claim.

\textit{Step 6: the plug-ins, which proves (iii).} With probability tending to one, $\widehat J$ has its spectrum in $[\lambda_*/2,2\lambda^*]$ and $\widehat\Gamma$ its eigenvalues in a compact subset of $(0,\infty)$. Then, as in \eqref{eq:sup-thm3-relcons} and with $\|G^C_N\|\le1$,
$$
\|\bar\Sigma_N^{-1/2}\widehat\Sigma_N\bar\Sigma_N^{-1/2}-I_d\|\le\|V_S^{-1}\|\,\|\widehat V_S-V_S\|+\bigl\|\bar{\mathcal C}_N^{-1/2}\mathcal C_N(\widehat J,\widehat\Gamma)\bar{\mathcal C}_N^{-1/2}-I_d\bigr\|\to_p0
$$
by \eqref{eq:sup-anywin-relcont}. With the last claim of (ii), \Cref{lem:sup-twosource}(b) with $T_N=\bar\theta_N-\theta_*$ and $\bar\Sigma_N$ in place of $\Sigma_N$ gives the Wald and coordinate statements.
\end{proof}

\begin{remark}[The sampler bias for any window length]
\label{rem:sup-any-window-conditions}
Under Assumption~\ref{ass:main-bias}(b), $\nu_s=\nu$ is Lipschitz with constant $\mathrm{Lip}_N$. Summing the telescoping identity $\sum_{s\le k}\gamma_s\lambda\prod_{\ell=s+1}^k(1-\gamma_\ell\lambda)=1-\prod_{\ell\le k}(1-\gamma_\ell\lambda)$ over the window gives $\sum_{s>k_1}\Psi_s(J)=J^{-1}+O(K_N^{-p})$ for every $p>0$, so $\|\nu^\Psi_N-J_N^{-1}\nu(\widehat\theta_N)\|\le\mathrm{Lip}_N\sum_{s>k_1}\omega_s\|\Delta_{s-1}\|+\varepsilon_N\,O(K_N^{-p})$, with the weights $\omega_s$ of Step~1, which sum to at most $C$. Step~5 of the proof of \Cref{thm:main-feasible} uses this bound to prove part (c) for the bias-corrected estimator, and \Cref{prop:sup-coverage} extends in the same way, with $n^\circ_N$ in place of $n^\star_N$, $\sqrt{n^\circ_N}\,\mathrm{Lip}_N\{(\gamma_{k_1}/m_N)^{1/2}+\varepsilon_N\}\to0$, and $\nu^\Psi_N$ in place of $J_*^{-1}\bar\nu_N$.

For long windows $\nu^\Psi_N$ is the sampler bias of Theorem~\ref{thm:main-distribution}: when $L_N\gamma_{a_N}\to\infty$, Steps~3 and~4 of the proof of \Cref{prop:main-covariance}, with $J=J_N$ and \Cref{lem:sup-sums} at exponent $0$, give
$$
\frac1{L_N}\sum_{s\ge a_N}\|L_N\Psi_s-J_N^{-1}\|\to0,\qquad\sum_{s<a_N}\|\Psi_s\|\le\frac C{L_N\gamma_{a_N}}\to0,
$$
so, since $\|\nu_s\|\le\varepsilon_N$ and $\bar\nu_N$ averages the same biases over indices shifted by one, $\|\nu^\Psi_N-J_N^{-1}\bar\nu_N\|=o(\varepsilon_N)=o\{(n^\circ_N)^{-1/2}\}$.
\end{remark}

\begin{remark}[A preconditioner fixed before the run]
\label{rem:sup-preconditioner}
The panel mixed logit of \Cref{subsec:mc-mnl}, its check on real data in Section~\ref{app:sup-electricity} and the application of \Cref{sec:application} run
$$
\theta_{k+1}=\Pi^{P}_{N}\{\theta_k+\gamma_{k+1}PH_{k+1}(\theta_k)\},
$$
where $P\succ0$ is computed from the data before the run (the inverse of a pilot estimate of the information, with its eigenvalues floored), and $\Pi^P_N$ is the projection, in the metric of $P^{-1}$, onto $\{\theta:(\theta-\widetilde\theta_N)^{\trans}P^{-1}(\theta-\widetilde\theta_N)\le r^2\}$. In $\varphi=P^{-1/2}\theta$ this is the recursion \eqref{eq:main-recursion} for $\varphi\mapsto\ell_N(P^{1/2}\varphi)$, with stochastic score $P^{1/2}H_{k+1}$, the Euclidean projection onto $\overline B(P^{-1/2}\widetilde\theta_N,r)$, information $P^{1/2}J_NP^{1/2}$ and innovation covariance $P^{1/2}\Gamma_NP^{1/2}$. If the eigenvalues of the $\cF_{N,0}$-measurable $P$ lie in a fixed $[p_*,p^*]\subset(0,\infty)$ with probability tending to one, added to $\mathcal E_N$, then Assumptions~\ref{ass:main-geometry}(b), \ref{ass:main-pilot}, \ref{ass:main-scores} and~\ref{ass:main-bias}(a) hold in $\varphi$ with constants depending on $p_*,p^*$ (the radius condition and $\gamma_1\lambda^*\le1$ read in $\varphi$), and so do a step scale $\gamma_0$ and offset $k_0$ chosen from the pilot, if they lie in a fixed compact subset of $(0,\infty)$ with probability tending to one. So \Cref{lem:sup-innovation,lem:sup-onestep,lem:sup-moments,lem:sup-maximal} and \Cref{thm:sup-expansion} apply in $\varphi$. Since $P^{1/2}(P^{1/2}J_NP^{1/2})^{-1}P^{1/2}=J_N^{-1}$, multiplying the expansion by $P^{1/2}$ returns \eqref{eq:main-expansion} in $\theta$, and the conditional variance of $(m_N/L_N)^{1/2}\sum_k\xi_{k+1}$ in $\theta$ is free of $P$. Hence \Cref{lem:sup-clt}, Theorems~\ref{thm:main-distribution} and~\ref{thm:main-feasible} and $V_C=J_*^{-1}\Gamma J_*^{-1}$ are unchanged, and $P$ needs no limit.

Only the finite-recursion covariance changes: the linearized recursion is $\Delta_k=(I-\gamma_kPJ)\Delta_{k-1}+\gamma_kP\xi_k$, so it is computed in $\varphi$ and mapped back,
$$
\mathcal C_N^P(J,\Gamma)=P^{1/2}\,\mathcal C_N\bigl(P^{1/2}JP^{1/2},P^{1/2}\Gamma P^{1/2}\bigr)\,P^{1/2}.
$$
\Cref{prop:main-covariance}, applied in $\varphi$, gives
$$
m_NL_N\,\mathcal C_N^P(J,\Gamma)\to P^{1/2}(P^{1/2}JP^{1/2})^{-1}P^{1/2}\Gamma P^{1/2}(P^{1/2}JP^{1/2})^{-1}P^{1/2}=J^{-1}\Gamma J^{-1},
$$
uniformly when the eigenvalues of $P$ are bounded as above. The burn-in contraction is $\widehat B=\lambda_{\min}(P^{1/2}\widehat JP^{1/2})\sum_{j\le a_N}\gamma_j$. A preconditioner updated along the path, as in expectation-maximization (EM) or adaptive-step methods, changes the recursion and needs its own limit theory.
\end{remark}

\section{Verification for our models and samplers}
\label{app:sup-verification}

The theorems of the paper rest on high-level assumptions. Here we verify them for the models and samplers that we use. Section~\ref{app:sup-primitive} gives primitive conditions for the assumptions. Section~\ref{app:sup-imh} gives the conditions of \Cref{prop:main-mcmc} for the independence sampler restarted at a point that is Lipschitz in $\theta$, and its coupling. Sections~\ref{app:sup-models}--\ref{subsec:sup-fisher} treat the logit random-effects models of the experiments, with their sampler and the information matrices of the random-intercept design.

\subsection{Primitive conditions}
\label{app:sup-primitive}

\begin{assumption}[Primitive model conditions]
\label{ass:sup-primitive-model}
There is a convex neighborhood $\Theta_0\subset\operatorname{int}\ThetaSet$ of $\theta_*$ such that:
\begin{enumerate}[label=(P\arabic*)]
\item $\theta\mapsto\log p_\theta(y)$ is three times continuously differentiable on $\Theta_0$ and $\sup_{\Theta_0}\|\nabla^j_\theta\log p_\theta(Y)\|\le M_j(Y)$ with $\E M_3(Y)<\infty$ and $\E M_j(Y)^2<\infty$, $j=1,2$.
\item For some $q\ge4$, $\E\sup_{\theta\in\Theta_0}\{\|g(\theta;Y)\|^q+\int\|s(\theta;Y,z)-g(\theta;Y)\|^q\pi_{\theta,Y}(\mathrm dz)\}<\infty$.
\item $\theta_*$ is the unique maximizer of $\theta\mapsto\E\log p_\theta(Y)$ over $\ThetaSet$, $J_*=-\E\nabla g(\theta_*;Y)\succ0$ and $\Omega_*=\E g(\theta_*;Y)g(\theta_*;Y)^{\trans}\succ0$.
\item $\|g(\theta;Y)-g(\theta';Y)\|+\|V(\theta;Y)-V(\theta';Y)\|\le M_4(Y)\|\theta-\theta'\|$ on $\Theta_0$ with $\E M_4(Y)^2<\infty$.
\item $\ThetaSet$ is compact, $\theta\mapsto\log p_\theta(y)$ is continuous on $\ThetaSet$, and $\E\sup_{\theta\in\ThetaSet}|\log p_\theta(Y)|<\infty$.
\item On $\Theta_0$, Louis' identity $\nabla g(\theta;Y)=D(\theta;Y)+V(\theta;Y)$ holds with
$$
D(\theta;Y)=\int\nabla_\theta s(\theta;Y,z)\,\pi_{\theta,Y}(\mathrm dz),\qquad\text{and}\qquad
\E\sup_{\theta\in\Theta_0}\int\|\nabla_\theta s(\theta;Y,z)\|^2\pi_{\theta,Y}(\mathrm dz)<\infty.
$$
\end{enumerate}
\end{assumption}

Condition (P5) is the Wald-type envelope that, together with the uniqueness in (P3), delivers consistency of the global integrated maximum likelihood estimator. Conditions (P1)--(P4) are local. If $\widehat\theta_N$ is instead defined as the consistent local root of the score equation, (P5) and the uniqueness in (P3) can be dropped, and consistency of the pilot becomes a condition (\Cref{prop:sup-primitive}(a)). Condition (P6) is used only for the identity-based plug-in of \Cref{prop:sup-plugin}, whose Hessian term $\widehat D_i$ needs a second conditional moment of the complete-data Hessian. It is a condition beyond (P1)--(P5).

\begin{proposition}[Primitive verification]
\label{prop:sup-primitive}
Let (P3$_{\rm loc}$) denote (P3) without the uniqueness of the maximizer, together with $\E g(\theta_*;Y)=0$: $\theta_*\in\Theta_0$, $J_*\succ0$ and $\Omega_*\succ0$.
\begin{enumerate}[label=(\alph*)]
\item \emph{Local route.} Under (P1), (P2), (P3$_{\rm loc}$) and (P4), with probability tending to one the score equation $h_N(\theta)=0$ has exactly one root in a fixed ball around $\theta_*$. Define $\widehat\theta_N$ as that root. Then $\widehat\theta_N$ is consistent, asymptotically normal, and Assumption~\ref{ass:main-geometry} holds. The pilot condition Assumption~\ref{ass:main-pilot} holds whenever $\widetilde\theta_N\to_p\theta_*$ and $r,r_0$ are chosen with $r_0+r<r_*$. Consistency of the pilot is then a condition.
\item \emph{Global route.} Under (P1)--(P5), the global maximizer $\widehat\theta_N$ of $\ell_N$ coincides with the root of (a) with probability tending to one. A pilot that maximizes the integrated likelihood of a subsample of $n_{0,N}\to\infty$ observations chosen independently of the data is consistent. Hence the pilot condition holds.
\end{enumerate}
In either case, if moreover $m_N/N\to\varpi\in[0,1]$, and $\varpi<1$ or $\E V(\theta_*;Y)\succ0$, Assumption~\ref{ass:main-scores} holds for exact draws with $\Gamma=(1-\varpi)\Omega_*+r_z^{-1}\E V(\theta_*;Y)$.
\end{proposition}

In words, Assumptions~\ref{ass:main-geometry}, \ref{ass:main-pilot} and~\ref{ass:main-scores} hold for exact draws in any model with a smooth likelihood, moment envelopes for the scores, and nonsingular information. The only choice is what $\widehat\theta_N$ is: the local root of the score equation, in which case the pilot must be assumed consistent, or the global maximizer, in which case compactness makes both it and a subsample pilot consistent.

\begin{proof}
Conditions (P1)--(P6) concern the population on $\Theta_0$. Uniform laws of large numbers carry them to the sample objective near a consistent root (Steps~1--3), with constants chosen from $J_*$ with a margin of a factor two (Steps~4--5). Fix $r_1>0$ with $B(\theta_*,2r_1)\subset\Theta_0$. ``ULLN'' is the uniform law of large numbers on $\overline B(\theta_*,2r_1)$ \citep[Lemma~2.4]{neweymcfadden1994} with the envelopes of (P1), (P2) and (P4).

\textit{Step 1: a unique root near $\theta_*$.} The information $J(\theta)=-\E\nabla g(\theta;Y)$ is continuous on $\Theta_0$ (P1) and $J(\theta_*)=J_*\succ0$ (P3$_{\rm loc}$), so $\lambda_{\min}\{J(\theta)\}\ge\frac34\lambda_{\min}(J_*)$ on some $\overline B(\theta_*,r_2)$, $r_2\in(0,r_1]$. With $\lambda_*=\lambda_{\min}(J_*)/2$, the ULLN gives, with probability tending to one,
$$
\sup_{\overline B(\theta_*,2r_1)}\|\nabla h_N+J\|\le\tfrac14\lambda_{\min}(J_*),\qquad\text{so}\qquad-\nabla h_N\succeq\lambda_*I\ \text{on }\overline B(\theta_*,r_2),
$$
and $h_N$ has at most one root in $\overline B(\theta_*,r_2)$. The score satisfies the conditions of Theorems~5.41--5.42 of \citet{vandervaart1998}: second derivatives dominated by $M_3$ (P1), $\E g(\theta_*;Y)=0$, $\E\|g(\theta_*;Y)\|^2\le\E M_1(Y)^2$ and $\E\nabla g(\theta_*;Y)=-J_*$ nonsingular. Theorem~5.42 gives roots that converge to $\theta_*$ in probability. With probability tending to one they lie in $\overline B(\theta_*,r_2)$, and hence they are the unique root $\widehat\theta_N$ of (a).

\textit{Step 2: part (a).} By Theorem~5.41 of \citet{vandervaart1998},
$$
\sqrt N(\widehat\theta_N-\theta_*)=J_*^{-1}\sqrt N\,h_N(\theta_*)+o_p(1)\Rightarrow\mathcal N(0,J_*^{-1}\Omega_*J_*^{-1}),
$$
which, with $\theta_*$ interior and $J_*,\Omega_*\succ0$, is Assumption~\ref{ass:main-geometry}(a). If $\widetilde\theta_N\to_p\theta_*$, then $\|\widetilde\theta_N-\widehat\theta_N\|\to_p0$, and Assumption~\ref{ass:main-pilot} holds for any $0<r_0<r$ with $r_0+r<r_*$ (Step~4). Conditions (P1)--(P4) control $\ell_N$ near $\theta_*$ only. On the local route, this consistency is therefore a condition.

\textit{Step 3: part (b).} By (P3) and dominated convergence under $M_1$, $\theta_*$ is an interior maximizer of the differentiable $\E\log p_\theta(Y)$. Hence $\E g(\theta_*;Y)=0$ and (P3$_{\rm loc}$) holds. Wald's consistency theorem \citep[Theorem~5.14]{vandervaart1998}, with $m_\theta=\log p_\theta$, the envelope of (P5), the compact $\ThetaSet$ and the unique maximizer of (P3), makes the global maximizer consistent. With probability tending to one it is an interior maximum in $B(\theta_*,r_2)$, hence the root of Step~1. The same theorem, applied to the $n_{0,N}\to\infty$ observations of the pilot, which are i.i.d.\ because they are chosen independently of the data, gives $\widetilde\theta_N\to_p\theta_*$, and Step~2 applies.

\textit{Step 4: Assumption~\ref{ass:main-geometry}(b).} Take
$$
\lambda_*=\tfrac12\lambda_{\min}(J_*),\qquad\lambda^*=2\lambda_{\max}(J_*),\qquad C_h=\E M_3(Y)+1,\qquad r_*\le\min\{r_1,\lambda_*/(2C_h)\},
$$
so that $C_hr_*\le\lambda_*/2$ and $B(\theta_*,2r_*)\subset\Theta_0$. With probability tending to one, three facts hold. First, $\lambda_*I\preceq J_N\preceq\lambda^*I$, by the ULLN and $\widehat\theta_N\to_p\theta_*$. Second, $\|\widehat\theta_N-\theta_*\|<r_*$, so $B(\widehat\theta_N,r_*)\subset B(\theta_*,2r_*)\subset\Theta_0$. Third, $N^{-1}\sum_iM_3(Y_i)\le C_h$. Since $h_N(\widehat\theta_N)=0$ and $\nabla h_N$ is Lipschitz on the convex $\Theta_0$ with constant $N^{-1}\sum_iM_3(Y_i)$ (P1), for $\theta\in B(\widehat\theta_N,r_*)$
$$
\|h_N(\theta)+J_N(\theta-\widehat\theta_N)\|=\Bigl\|\int_0^1\bigl[\nabla h_N\{\widehat\theta_N+t(\theta-\widehat\theta_N)\}-\nabla h_N(\widehat\theta_N)\bigr]\,\mathrm dt\,(\theta-\widehat\theta_N)\Bigr\|
\le\frac{C_h}2\|\theta-\widehat\theta_N\|^2 .
$$

\textit{Step 5: Assumption~\ref{ass:main-scores} for exact draws.} Exact draws satisfy \Cref{ass:main-bias} with $\varepsilon_N=\mathrm{Lip}_N=0$. For part (a), on $B(\widehat\theta_N,r_*)\subset\Theta_0$ (Step~4) the moment average is at most $N^{-1}\sum_i\sup_{\Theta_0}\{\|g_i\|^q+\E_{\pi_{\theta,i}}\|s_i-g_i\|^q\}=O_p(1)$ by (P2), for every $k$, since exact draws have the same law at every $k$. For part (b), by (P4) and $2ab\le a^2+b^2$, for $\theta,\theta'\in\Theta_0$,
$$
\|\Gamma_N(\theta)-\Gamma_N(\theta')\|\le C\|\theta-\theta'\|\,\frac1N\sum_{i=1}^N\Bigl\{1+M_4(Y_i)^2+\sup_{\Theta_0}\|g_i\|^2\Bigr\}=O_p(\|\theta-\theta'\|),
$$
which is stronger than the equicontinuity. Finally, by the ULLN, consistency, $\E g(\theta_*;Y)=0$ and the continuity of $V$ (P4),
$$
\Gamma_N(\widehat\theta_N)=\Bigl(1-\frac{m_N}N\Bigr)S_N(\widehat\theta_N)+r_z^{-1}\overline V_N(\widehat\theta_N)\to_p(1-\varpi)\Omega_*+r_z^{-1}\E V(\theta_*;Y)=\Gamma,
$$
and $\Gamma\succeq(1-\varpi)\Omega_*\succ0$ if $\varpi<1$, while $\Gamma\succeq r_z^{-1}\E V(\theta_*;Y)\succ0$ otherwise.
\end{proof}

\subsection{The independence sampler}
\label{app:sup-imh}

Let $\widetilde\pi_\theta=\widetilde\pi_{\theta,i}$ be the proposal density, $w_\theta=\pi_\theta/\widetilde\pi_\theta$ the importance weight, and $\widetilde\pi^{\max}(z)=\sup_{\theta\in B(\widehat\theta_N,r_*)}\widetilde\pi_\theta(z)$. The independence kernel is $\mathcal K_\theta\varphi(z)=\varphi(z)+\int p^{\rm acc}_\theta(z,z^\dagger)\{\varphi(z^\dagger)-\varphi(z)\}\,\mathrm dz^\dagger$, with $p^{\rm acc}_\theta(z,z^\dagger)=\min\{\widetilde\pi_\theta(z^\dagger),\pi_\theta(z^\dagger)/w_\theta(z)\}$ the density of an accepted move from $z$ to $z^\dagger$. Since $\log f_\theta(y_i,z)$ has gradient $s_\theta(z)$ in $\theta$ and $\log p_\theta(y_i)$ has gradient $g_i(\theta)$, the conditional log density has gradient $\nabla_\theta\log\pi_\theta(z)=s_\theta(z)-g_i(\theta)$.

\paragraph{The exact kernel.} For an independence kernel $\mathcal K$ with target $\pi$, proposal $\widetilde\pi$ and weight $w=\pi/\widetilde\pi\le\overline w$, let $\rho_w=1-1/\overline w$ and let
$$
R(u)=\int\Bigl\{1-\min\Bigl(1,\frac wu\Bigr)\Bigr\}\,\widetilde\pi
$$
be the rejection probability from a state of weight $u$. The $t$-step kernel is known exactly \citep[Theorem~1]{smithtierney1996}, restated as Theorem~4 of \citet{wang2022imh}:
\begin{equation}
\mathcal K^t(z,\mathrm dy)=G_t\{w(z)\vee w(y)\}\,\pi(\mathrm dy)+R\{w(z)\}^t\,\delta_z(\mathrm dy),\qquad
G_t(u)=\int_u^\infty\frac{tR(v)^{t-1}}{v^2}\,\mathrm dv .
\label{eq:sup-imh-exact}
\end{equation}
Since $\min(1,w/u)$ decreases in $u$ and equals $w/u$ for $u\ge\sup w$, and $\int(w/u)\widetilde\pi=1/u$,
$$
\begin{gathered}
R\ \text{nondecreasing},\qquad R(u)=1-\frac1u\ \ (u\ge\sup w),\qquad R(u)\le \rho_w\ \ (u\le\sup w),\\
|R'(u)|=\int_{w<u}\frac w{u^2}\,\widetilde\pi\le\frac1u .
\end{gathered}
$$
So $\int_{\sup w}^\infty tR(v)^{t-1}v^{-2}\,\mathrm dv=1-(1-1/\sup w)^t$, and for $0<u\le\sup w$
\begin{equation}
|1-G_t(u)|\le \rho_w^t+\frac{t\rho_w^{t-1}}u,\qquad|G_t'(u)|\le\frac{t\rho_w^{t-1}}{u^2},\qquad|(R^t)'(u)|\le\frac{t\rho_w^{t-1}}u .
\label{eq:sup-imh-exact-bounds}
\end{equation}
As $\mathcal K^t(z,\cdot)$ is a probability and $\int\bar\varphi\,\mathrm d\pi=0$ for $\bar\varphi=\varphi-\pi\varphi$,
\begin{equation}
\begin{aligned}
\mathcal K^t\varphi(z)-\pi\varphi&=\int G_t\{w(z)\vee w(y)\}\,\bar\varphi(y)\,\pi(\mathrm dy)+R\{w(z)\}^t\bar\varphi(z)\\
&=-\int\bigl[1-G_t\{w(z)\vee w(y)\}\bigr]\bar\varphi(y)\,\pi(\mathrm dy)+R\{w(z)\}^t\bar\varphi(z) .
\end{aligned}
\label{eq:sup-imh-centered}
\end{equation}

\begin{lemma}[The independence sampler near its restart]
\label{lem:sup-imh-restart}
Let $\mathcal K$ be the independence Metropolis--Hastings kernel with target density $\pi$ and proposal density $\widetilde\pi$ on a Euclidean space, with $w=\pi/\widetilde\pi\le\overline w<\infty$. Let $z_0$ be a point with $w(z_0)\ge1/\overline w$, let $\log w$ be Lipschitz on $B(z_0,d_w)$ with constant $L_w$, and let $\varphi$ be Lipschitz on $B(z_0,d_w)$ with constant $\mathrm{Lip}_\varphi$, with $\pi|\varphi-\pi\varphi|\le C_\varphi$ and $|\varphi(z_0)-\pi\varphi|\le C_\varphi$. Then, with $d_w'=\min(d_w,\log2/L_w)$, for every $t\ge0$ and $z\in B(z_0,d_w')$
$$
\bigl|\mathcal K^t\varphi(z)-\mathcal K^t\varphi(z_0)\bigr|\le\bigl\{Ct(1-1/\overline w)^{t-1}+(1-1/\overline w)^t\,\mathrm{Lip}_\varphi\bigr\}\|z-z_0\|,
$$
with $C$ depending only on $\overline w$, $L_w$ and $C_\varphi$.
\end{lemma}

\begin{proof}
Let $z\in B(z_0,d_w')$, $\Delta w=w(z)-w(z_0)$ and $\bar\varphi=\varphi-\pi\varphi$. Since $|\log w(z)-\log w(z_0)|\le L_w\|z-z_0\|\le\log2$, $|e^x-1|\le2|x|$ for $|x|\le\log2$, and $w\le\overline w$,
$$
w(z)\ge\tfrac12w(z_0)\ge u_0=\frac1{2\overline w},
\qquad
|\Delta w|\le w(z_0)\bigl|e^{\log w(z)-\log w(z_0)}-1\bigr|\le2\overline wL_w\|z-z_0\| .
$$
By the first form of \eqref{eq:sup-imh-centered},
$$
\mathcal K^t\varphi(z)-\mathcal K^t\varphi(z_0)=T_1+T_2+T_3,
$$
with
\begin{align*}
T_1&=\int\bigl[G_t\{w(z)\vee w(y)\}-G_t\{w(z_0)\vee w(y)\}\bigr]\bar\varphi(y)\,\pi(\mathrm dy),\\
T_2&=\bigl[R\{w(z)\}^t-R\{w(z_0)\}^t\bigr]\bar\varphi(z_0),
\qquad
T_3=R\{w(z)\}^t\{\varphi(z)-\varphi(z_0)\}.
\end{align*}
The arguments $w(z)\vee w(y)$ and $w(z_0)\vee w(y)$ lie in $[u_0,\sup w]$, and $u\mapsto u\vee w(y)$ is $1$-Lipschitz, so the mean value theorem and \eqref{eq:sup-imh-exact-bounds} give
\begin{align*}
|T_1|&\le\sup_{u_0\le u\le\sup w}|G_t'(u)|\;|\Delta w|\;\pi|\bar\varphi|\le\frac{t\rho_w^{t-1}}{u_0^2}\,C_\varphi\,|\Delta w|,\\
|T_2|&\le\sup_{u_0\le u\le\sup w}|(R^t)'(u)|\;|\Delta w|\;|\bar\varphi(z_0)|\le\frac{t\rho_w^{t-1}}{u_0}\,C_\varphi\,|\Delta w|,\\
|T_3|&\le\rho_w^t\,\mathrm{Lip}_\varphi\,\|z-z_0\|,
\end{align*}
the last because $R\le\rho_w$ on $[u_0,\sup w]$. Adding, with the bound on $|\Delta w|$ and $\rho_w=1-1/\overline w$,
$$
\bigl|\mathcal K^t\varphi(z)-\mathcal K^t\varphi(z_0)\bigr|\le\Bigl\{2\overline wL_wC_\varphi\Bigl(\frac1{u_0^2}+\frac1{u_0}\Bigr)t\rho_w^{t-1}+\rho_w^t\,\mathrm{Lip}_\varphi\Bigr\}\|z-z_0\| .
$$
\end{proof}

\begin{lemma}[Conditions of \Cref{prop:main-mcmc} for the independence sampler]
\label{lem:sup-imh-conditions}
Suppose \Cref{ass:main-scores} hold for exact draws and $\|s_i(\theta,\cdot)\|^q\le C\mathcal V$. Let $\mathcal K_{\theta,i}$ be the independence sampler with proposal density $\widetilde\pi_{\theta,i}$, restarted at a point $z^{(0)}_i(\theta)$ that depends only on $\theta$, the data and the pilot (we use the conditional mode), and suppose that, with probability tending to one and uniformly in $i$ and $\theta,\theta'\in B(\widehat\theta_N,r_*)$: the weight $w_{\theta,i}=\pi_{\theta,i}/\widetilde\pi_{\theta,i}$ is at most $\overline w$, and at least $1/\overline w$ at the restarts $z^{(0)}_i(\theta')$, with $1-1/\overline w<\rho$; $\pi_{\theta,i}\mathcal V\le C$; the gradients in $\theta$ of $\log\widetilde\pi_{\theta,i}(z)$ and of $s_i(\theta,z)$ are dominated by $C\mathcal V^{1/q}$, and $\int\widetilde\pi^{\max}\,\mathcal V^{2/q}\le C$; the restart is Lipschitz in $\theta$, with $\mathcal V\le C$ there; and within a fixed distance of the restart, $\log w_{\theta,i}$ and $s_i(\theta,\cdot)$ are Lipschitz in $z$. Then the kernels satisfy the convergence bound of \Cref{prop:main-mcmc}, the restarts $z^{(0)}_i(\theta')$ satisfy the restart bound of part (a) with a constant $\overline{\mathcal V}_N$, and conditions (i)--(iv) of part (b) hold.
\end{lemma}

\begin{proof}
The exact kernel \eqref{eq:sup-imh-exact} gives (i), the convergence bound and the restart bound. The Lipschitz minimum in the acceptance probability gives (ii), and \Cref{lem:sup-imh-restart} gives (iv). No bound in $\mathcal V$-norm is used.

\textit{Condition (i).} Fix $\theta\in B(\widehat\theta_N,r_*)$ and $p\in\{1/q,2/q\}$. By the second form of \eqref{eq:sup-imh-centered}, \eqref{eq:sup-imh-exact-bounds} with $u\ge w_\theta(y)$, and $\pi_\theta(\mathrm dy)/w_\theta(y)=\widetilde\pi_\theta(\mathrm dy)$,
$$
|\mathcal K^\circ_{t,\theta}\varphi(z)|\le\int\Bigl\{\rho_w^t+\frac{t\rho_w^{t-1}}{w_\theta(y)}\Bigr\}|\bar\varphi(y)|\,\pi_\theta(\mathrm dy)+\rho_w^t|\bar\varphi(z)|
=\rho_w^t\{|\bar\varphi(z)|+\pi_\theta|\bar\varphi|\}+t\rho_w^{t-1}\,\widetilde\pi_\theta|\bar\varphi| .
$$
If $|\varphi|\le\|\varphi\|_{\mathcal V^p}\mathcal V^p$, then $|\bar\varphi|\le C\|\varphi\|_{\mathcal V^p}\mathcal V^p$ and $\pi_\theta|\bar\varphi|+\widetilde\pi_\theta|\bar\varphi|\le C\|\varphi\|_{\mathcal V^p}$, because $\pi_\theta\mathcal V^p\le\overline w\,\widetilde\pi_\theta\mathcal V^p\le\overline w\int\widetilde\pi^{\max}\,\mathcal V^{2/q}\le C$. As $\mathcal V\ge1$ and $\rho_w<\rho$,
$$
|\mathcal K^\circ_{t,\theta}\varphi(z)|\le C(\rho_w^t+t\rho_w^{t-1})\,\mathcal V(z)^p\|\varphi\|_{\mathcal V^p}\le C\rho^t\mathcal V(z)^p\|\varphi\|_{\mathcal V^p},
$$
and, as $\mathcal V^p\le\mathcal V$, this is also the convergence bound of \Cref{prop:main-mcmc}. The same bound for $\mathcal V$ itself would need $\int\widetilde\pi^{\max}\,\mathcal V<\infty$, which fails for the Student-$t_5$ proposals with $\mathcal V=(1+\|z\|^2)^q$.

\textit{The restart bound of part (a).} By \eqref{eq:sup-imh-exact-bounds}, $G_t(u)\le1+t\rho_w^{t-1}/u$. At $z_0=z^{(0)}_i(\theta')$, where $w_\theta(z_0)\ge1/\overline w$ and $\mathcal V(z_0)\le C$, \eqref{eq:sup-imh-exact} gives, uniformly in $t\ge0$ and $\theta\in B(\widehat\theta_N,r_*)$,
$$
\mathcal K^t_\theta\mathcal V(z_0)=\int G_t\{w_\theta(z_0)\vee w_\theta(y)\}\mathcal V(y)\,\pi_\theta(\mathrm dy)+R\{w_\theta(z_0)\}^t\mathcal V(z_0)
\le(1+\overline w\,t\rho_w^{t-1})\,\pi_\theta\mathcal V+\mathcal V(z_0)\le C ,
$$
the restart bound, with $\overline{\mathcal V}_N$ constant on the event where the hypotheses hold.

\textit{Conditions (ii) and (iii).} Condition (iii) follows from the domination of $\nabla_\theta s_i$ by the mean value theorem on the convex $B(\widehat\theta_N,r_*)$. For (ii), first $\pi_\theta\mathcal V^{2/q}\le\overline w\int\widetilde\pi^{\max}\,\mathcal V^{2/q}\le C$. Write $p^{\rm acc}_\theta(z,z^\dagger)=\min(\exp(a_\theta),\exp(b_\theta))$ with
$$
a_\theta=\log\widetilde\pi_\theta(z^\dagger),\qquad b_\theta=\log\pi_\theta(z^\dagger)-\log\pi_\theta(z)+\log\widetilde\pi_\theta(z),\qquad
\nabla_\theta b_\theta=s_\theta(z^\dagger)-s_\theta(z)+\nabla_\theta\log\widetilde\pi_\theta(z),
$$
the $g_i(\theta)$ cancelling in $\nabla_\theta b_\theta$, so that $\|\nabla_\theta a_\theta\|+\|\nabla_\theta b_\theta\|\le C\{\mathcal V(z)^{1/q}+\mathcal V(z^\dagger)^{1/q}\}$. A minimum is Lipschitz with the larger constant, $|\exp(x)-\exp(y)|\le\max(\exp(x),\exp(y))|x-y|$ and $p^{\rm acc}_\theta\le\widetilde\pi^{\max}(z^\dagger)$, so
$$
|p^{\rm acc}_\theta-p^{\rm acc}_{\theta'}|(z,z^\dagger)\le C\,\widetilde\pi^{\max}(z^\dagger)\{\mathcal V(z)^{1/q}+\mathcal V(z^\dagger)^{1/q}\}\|\theta-\theta'\| .
$$
Since $(\mathcal K_\theta-\mathcal K_{\theta'})\psi(z)=\int(p^{\rm acc}_\theta-p^{\rm acc}_{\theta'})(z,z^\dagger)\{\psi(z^\dagger)-\psi(z)\}\,\mathrm dz^\dagger$ and $|\psi(z^\dagger)-\psi(z)|\le\|\psi\|_{\mathcal V^{1/q}}\{\mathcal V(z)^{1/q}+\mathcal V(z^\dagger)^{1/q}\}$, with $(a+b)^2\le4a^2b^2$ for $a,b\ge1$,
$$
|(\mathcal K_\theta-\mathcal K_{\theta'})\psi(z)|\le C\|\theta-\theta'\|\,\|\psi\|_{\mathcal V^{1/q}}\,\mathcal V(z)^{2/q}\int\widetilde\pi^{\max}\,\mathcal V^{2/q},
$$
which is (ii).

\textit{Condition (iv).} Apply \Cref{lem:sup-imh-restart} to $\mathcal K_\theta$ at $z_0=z_\theta$, coordinatewise to $\varphi=s_\theta$. Its constants are uniform in $i$, $\theta$ and $N$: $w_\theta(z_\theta)\ge1/\overline w$, the Lipschitz bounds on $\log w_\theta$ and $s_\theta$ near the restart are hypotheses, and $\pi_\theta|s_\theta-\pi_\theta s_\theta|+|s_\theta(z_\theta)-\pi_\theta s_\theta|\le C$, as $\|s_\theta\|\le C\mathcal V^{1/q}$, $\pi_\theta\mathcal V\le C$ and $\mathcal V\le C$ at the restart. Since $\|z_{\theta'}-z_\theta\|\le C\|\theta-\theta'\|$ and $\rho_w<\rho$, so that $t\rho_w^{t-1}+\rho_w^t\le C\rho^t$, the lemma gives, when $C\|\theta-\theta'\|<d_w'$,
$$
\|\mathcal K^t_\theta s_\theta(z_{\theta'})-\mathcal K^t_\theta s_\theta(z_\theta)\|\le C(t\rho_w^{t-1}+\rho_w^t)\|z_{\theta'}-z_\theta\|\le C\rho^t\|\theta-\theta'\| ;
$$
otherwise the left side, which equals $\|\mathcal K^\circ_{t,\theta}s_\theta(z_{\theta'})-\mathcal K^\circ_{t,\theta}s_\theta(z_\theta)\|$, is at most $C\rho^t\le C'\rho^t\|\theta-\theta'\|$ by (i), since $\mathcal V\le C$ at the restarts. This is (iv), without its quadratic term.
\end{proof}

With $\mathcal V\equiv1$, (i) is the total-variation bound $\|\mathcal K^t_\theta(z,\cdot)-\pi_\theta\|_{\rm TV}\le(1-1/\overline w)^t$ of \citet[Theorem~2.1]{mengersentweedie1996}, attained when the weight attains its supremum \citep[Theorem~2]{wang2022imh}. The bounded weight is necessary. The independence sampler is geometrically ergodic exactly when the weight is bounded \citep[Theorem~2.1]{mengersentweedie1996}, and under a tail condition on an unbounded weight it converges at a polynomial rate \citep[Theorem~5.3]{jarnerroberts2002}. The bias would then decay polynomially in $c$.

\begin{remark}[Coupling of the independence sampler]
\label{lem:sup-imh-coupling}
Let $\mathcal K$ be the independence Metropolis--Hastings kernel with proposal density $\widetilde\pi$, target density $\pi$ and $w=\pi/\widetilde\pi\le\overline w<\infty$. From a pair of states $(x,y)$, draw one proposal $z^\dagger\sim\widetilde\pi$ and one uniform $\mathcal U$, and move each chain to $z^\dagger$ if $\mathcal U\le\min\{1,w(z^\dagger)/w(\text{its state})\}$. This is the coupling used for perfect sampling from the independence sampler \citep[p.~493]{murdochgreen1998} \citep[p.~303]{corcorantweedie2002}. Each chain moves according to $\mathcal K$, equal states make the same move, and, since $w(x),w(y)\le\overline w$ and $\int\widetilde\pi w=\int\pi=1$,
$$
\Pr(\text{both move to }z^\dagger\mid x,y)\ge\Pr\{\mathcal U\le w(z^\dagger)/\overline w\}=\int\widetilde\pi\,\frac w{\overline w}=\frac1{\overline w}.
$$
So the coupled chains of \Cref{alg:main-coupled} meet at each step with probability at least $1-\rho$, $\rho=1-\overline w^{-1}$, and $\Pr(\tau_i>t)\le\rho^{t-1}$ for $t\ge1$, the exponent $t-1$ because the first transition of the leading chain is not coupled. This is the meeting condition of \Cref{prop:main-bias-diagnostic} with $C=\rho^{-1}$, at the rate that also bounds the bias. The splitting coupling in the proof of Theorem~2 of \citet{wang2022imh} has the same meeting probability $1/\overline w$, and the observed meeting times also bound the total-variation distance between the law of a draw and $\pi_{\theta,i}$ \citep{biswasjacobvanetti2019}.
\end{remark}

\subsection{The logit random-effects models}
\label{app:sup-models}

We verify \Cref{ass:sup-primitive-model} for the logit random-effects models of the experiments. \Cref{prop:sup-headline-model-verification} gives (P1), (P2) and (P4)--(P6) for all of them. For every design, we assume the uniqueness of the maximizer in (P3). For the logistic random-intercept model of \Cref{sec:mc}, \Cref{subsec:sup-fisher} certifies the local identification $J_*\succ0$ numerically. For the random-coefficient designs, \Cref{tab:sup-rc-information} reports the eigenvalues of $J_*$.

\paragraph{Calculations for the random-intercept model.} With $\eta_{ij}(u)=x_{ij}^{\trans}\beta+u$, $\lambda=\log\sigma$, $\theta=(\beta^{\trans},\lambda)^{\trans}$ and $\Lambda$ the logistic distribution function, the complete-data log density of cluster $i$ is
$$
\log f_\theta(y_i,u\mid x_i)=\sum_{j=1}^{T_i}\bigl[y_{ij}\eta_{ij}(u)-\log[1+\exp\{\eta_{ij}(u)\}]\bigr]-\lambda-\tfrac12u^2\exp(-2\lambda)-\tfrac12\log(2\pi),
$$
so that, with $\Lambda_{ij}(u)=\Lambda\{\eta_{ij}(u)\}$,
\begin{align*}
s_{\beta,i}(\theta,u)&=\sum_{j=1}^{T_i}x_{ij}\{y_{ij}-\Lambda_{ij}(u)\},\\
s_{\lambda,i}(\theta,u)&=-1+u^2\exp(-2\lambda),\\
\nabla_{\beta\beta}^2\log f_\theta(y_i,u\mid x_i)&=-\sum_{j=1}^{T_i}x_{ij}x_{ij}^{\trans}\Lambda_{ij}(u)\{1-\Lambda_{ij}(u)\},\\
\nabla_{\beta\lambda}^2\log f_\theta(y_i,u\mid x_i)&=0,\qquad\partial_{\lambda\lambda}^2\log f_\theta(y_i,u\mid x_i)=-2u^2\exp(-2\lambda).
\end{align*}
The conditional density of the random effect and its second log derivative are
\begin{equation}
\begin{gathered}
\pi_{\theta,i}(u)\propto\exp\Bigl(\sum_{j=1}^{T_i}\bigl[y_{ij}\eta_{ij}(u)-\log[1+\exp\{\eta_{ij}(u)\}]\bigr]-\tfrac12u^2\exp(-2\lambda)\Bigr),\\
\partial_{uu}^2\log\pi_{\theta,i}(u)=-\sum_{j=1}^{T_i}\Lambda_{ij}(u)\{1-\Lambda_{ij}(u)\}-\exp(-2\lambda)\le-\exp(-2\lambda),
\end{gathered}
\label{eq:sup-mc-posterior}
\end{equation}
so $\pi_{\theta,i}$ is strongly log-concave and has a unique mode.

\begin{proposition}[Primitive conditions for the logit designs]
\label{prop:sup-headline-model-verification}
Let observation $i$ have $T_i\le\overline T$ categorical responses $y_{ij}$ with binary-logit or multinomial-logit probabilities, over at most $J$ alternatives, given a random effect $u_i\sim\mathcal N\{0,\Sigma_u(\lambda)\}$ in $\R^q$, through linear indices $\eta_{ijk}(u)=x_{ijk}^{\trans}\beta+w_{ijk}^{\trans}u$. Let the covariates be i.i.d.\ over observations, with $\xi_i=\sum_{j,k}(\|x_{ijk}\|+\|w_{ijk}\|)$ such that $\E \exp(c\xi_i)<\infty$ for every $c>0$ (as for bounded or Gaussian covariates), and let $\theta=(\beta,\lambda)$ range over a compact set on which $\Sigma_u(\lambda)$ is three times continuously differentiable with eigenvalues in $[\underline\sigma^2,\overline\sigma^2]$, $0<\underline\sigma\le\overline\sigma<\infty$. This covers the logistic random-intercept, logistic random-coefficient and panel mixed-logit designs.
\begin{enumerate}[label=(\alph*)]
\item There is $C$ such that, for every finite $r$ and uniformly in $\theta$,
\begin{equation}
\int\|u\|^r\pi_{\theta,i}(u)\,\mathrm du\le C_r\exp(C\xi_i),
\label{eq:sup-logistic-moment-bound}
\end{equation}
and every score, score product, Hessian and parameter derivative used by the main assumptions has conditional moments at most $C_r(1+\xi_i)^{3r}\exp(C\xi_i)$, which have finite moments of every order.
\item Differentiation under the integral is valid through third order, the observed score satisfies Fisher's identity and the observed Hessian satisfies Louis' identity \citep{louis1982}, and (P1), (P2) and (P4)--(P6) of \Cref{ass:sup-primitive-model} hold on every compact convex neighborhood $\Theta_0$ of $\theta_*$ in the interior of the parameter set.
\item If (P3) holds, the parameter set $\ThetaSet$ is compact with $\theta_*$ in its interior, and the quadrature and optimization criteria differ uniformly from their exact sample counterparts by $o_p(1)$, then a quadrature MLE on a subsample of $n_{0,N}\to\infty$ observations and the full-sample quadrature MLE are consistent for $\theta_*$, so that $\Pr\{\|\widetilde\theta_N-\widehat\theta_N\|\le r_0\}\to1$ for every fixed $r_0>0$.
\end{enumerate}
Condition (P3) is assumed. For the random-intercept design, \Cref{subsec:sup-fisher} certifies $J_*\succ0$ numerically. The radius condition of Assumption~\ref{ass:main-pilot}, $r<r_*\le\lambda_{\min}(J_N)/(2C_h)$, is a separate condition.
\end{proposition}

\begin{proof}
Write $\phi_{\Sigma_u}$ for the $\mathcal N(0,\Sigma_u)$ density.

\textit{Part (a).} Each response probability given $u$ is a logit or multinomial-logit probability, so, with index $0$ for the reference alternative of a binary response,
$$
\Pr(y_{ij}\mid x_i,u)\ge\frac1J\exp\Bigl\{-2\max_k|\eta_{ijk}(u)|\Bigr\},\qquad|\eta_{ijk}(u)|\le\|x_{ijk}\|\,\|\beta\|+\|w_{ijk}\|\,\|u\|.
$$
By Jensen's inequality and $\E_{\phi_{\Sigma_u}}\|u\|\le\overline\sigma\sqrt q$,
$$
\begin{aligned}
p_\theta(y_i\mid x_i)&=\E_{\phi_{\Sigma_u(\lambda)}}\prod_j\Pr(y_{ij}\mid x_i,u)
\ge J^{-\overline T}\exp\Bigl\{-2\sum_{j,k}\bigl(\|x_{ijk}\|\,\|\beta\|+\|w_{ijk}\|\,\overline\sigma\sqrt q\bigr)\Bigr\}\\
&\ge\exp\{-C(1+\xi_i)\} .
\end{aligned}
$$
As the likelihood given $u$ is at most one, $\pi_{\theta,i}(u)\le \exp\{C(1+\xi_i)\}\phi_{\Sigma_u(\lambda)}(u)$, which gives \eqref{eq:sup-logistic-moment-bound}. The complete-data log density is $\sum_j\log\Pr(y_{ij}\mid x_i,u)+\log\phi_{\Sigma_u(\lambda)}(u)$. Its $\beta$-derivatives are products of the $x_{ijk}$ with derivatives of the log-softmax, which are bounded, and its $\lambda$-derivatives, those of $-\frac12\log\det\Sigma_u(\lambda)-\frac12u^{\trans}\Sigma_u(\lambda)^{-1}u$, are polynomials of degree two in $u$ with bounded coefficients. So a product of at most three derivatives is at most $C(1+\xi_i)^3(1+\|u\|^2)^3$, and \eqref{eq:sup-logistic-moment-bound} bounds its conditional moments.

\textit{Part (b).} For fixed $(y_i,x_i)$, $f_\theta(y_i,u\mid x_i)\le\phi_{\Sigma_u(\lambda)}(u)\le(2\pi\underline\sigma^2)^{-q/2}\exp\{-\|u\|^2/(2\overline\sigma^2)\}$, and the derivatives of $f_\theta$ through third order are $f_\theta$ times sums of products of at most three derivatives of $\log f_\theta$, so
$$
\sup_\theta\|\nabla^j_\theta f_\theta(y_i,u\mid x_i)\|\le C(1+\xi_i)^3(1+\|u\|^2)^3\exp\{-\|u\|^2/(2\overline\sigma^2)\},\qquad j\le3,
$$
which is integrable in $u$. Dominated differentiation \citep[Theorem~16.8]{billingsley1995} then gives Fisher's identity and Louis' identity \citep[eqs.~(3.1)--(3.2)]{louis1982}. The derivatives of $\log p_\theta$ through third order are conditional cumulants, under $\pi_{\theta,i}$, of products of at most three derivatives of $\log f_\theta$, so by part (a) they are at most $C(1+\xi_i)^3\exp(C\xi_i)$. This gives the envelopes of (P1), the moments of (P2), the Lipschitz constants of (P4) and the second moments of (P6). For (P5), $\theta\mapsto\log p_\theta$ is continuous by dominated convergence, and $|\log p_\theta(y_i\mid x_i)|\le C(1+\xi_i)$ by the lower bound of part (a).

\textit{Part (c).} This is the global route of \Cref{prop:sup-primitive}(b), whose proof applies Wald's consistency theorem to the full sample and to the subsample. The theorem allows approximate maximizers \citep[Theorem~5.14]{vandervaart1998}. Hence the stated uniform $o_p(1)$ error of the quadrature and of the optimization can be added to the empirical criterion. The domination conditions are those of part (b), and (P3) gives the unique population maximizer. The last claim is the triangle inequality, $\|\widetilde\theta_N-\widehat\theta_N\|\le\|\widetilde\theta_N-\theta_*\|+\|\widehat\theta_N-\theta_*\|$.
\end{proof}

\paragraph{The sampler of the designs.} With $\widehat u_i(\theta)$ the conditional mode and $h_i(\theta)=-\partial_{uu}^2\log\pi_{\theta,i}\{\widehat u_i(\theta)\}$ the curvature there, the independence proposal is the Student density with five degrees of freedom
\begin{equation}
\widetilde\pi_{\theta,i}=t_5\bigl\{\widehat u_i(\theta),\,1.5^2h_i(\theta)^{-1}\bigr\}
\label{eq:sup-mc-independence-proposal}
\end{equation}
(location and squared scale). Every requested latent draw starts a new chain at $\widehat u_i(\theta)$, found by Newton's method, and applies $c$ Metropolis--Hastings transitions. Each chain lives within one iteration. This is the approximate sampler of every design and of the application. The designs differ only in $c$, which each experiment states.

\begin{remark}[Sampler conditions for the designs]
\label{rem:sup-mcmc-b-designs}
\textit{The weight is bounded.} In the logistic random-intercept, logistic random-coefficient and panel mixed-logit designs, and in the graded response model of the application, the conditional log density of an observation is strongly concave in $z$: the logit, multinomial-logit and cumulative-logit log likelihoods are concave in their linear indices, in which $z$ enters linearly, the response-time part of the application is Gaussian in the speed, and the prior of $z$ is Gaussian. So, on a compact parameter set, the Hessian is at most $-\lambda_0I$ for some $\lambda_0>0$, the mode $\widehat z$ is unique, and the mode and the scale matrix there are continuous in $\theta$ (implicit function theorem). The target has Gaussian tails, $\pi_{\theta,i}(z)\le\pi_{\theta,i}(\widehat z)\,\exp(-\lambda_0\|z-\widehat z\|^2/2)$, and the Student-$t_5$ proposal polynomial ones. For every fixed observation and compact parameter set, therefore,
\begin{equation}
\overline w_i=\sup_{\theta,z}\frac{\pi_{\theta,i}(z)}{\widetilde\pi_{\theta,i}(z)}<\infty ,
\label{eq:sup-mc-domination}
\end{equation}
the ratio tending to zero as $\|z\|\to\infty$ uniformly in $\theta$ and being continuous on the remaining compact set. Theorem~2.1 of \citet{mengersentweedie1996}, the case $\mathcal V\equiv1$ of \Cref{lem:sup-imh-conditions}(i) with the sharp constant, then gives $\|\mathcal K_{\theta,i}^{c}(z,\cdot)-\pi_{\theta,i}\|_{\mathrm{TV}}\le(1-\overline w_i^{-1})^c$, and \eqref{eq:sup-mc-domination} supplies the $\overline w$ of \Cref{lem:sup-imh-coupling}.

\textit{The other hypotheses of \Cref{lem:sup-imh-conditions}.} The complete-data log densities are infinitely differentiable in $(\theta,z)$, and on a compact parameter set each observation satisfies the hypotheses of the lemma, except their uniformity in $i$:
\begin{itemize}
\item the mode is Lipschitz in $\theta$, and $\nabla_\theta\log\widetilde\pi_{\theta,i}$ is bounded, because the gradients of a log Student-$t$ density in its location and scale are bounded in $z$;
\item the scores and their $\theta$-derivatives are at most polynomials of degree two in $z$, so $\mathcal V(z)=(1+\|z\|^2)^q$ dominates $|s_i|^q$, the cross-products and $\|\nabla_\theta s_i\|^q$, and $\mathcal V^{2/q}=(1+\|z\|^2)^2$ is integrable under every Student-$t_5$ proposal;
\item $\log w_{\theta,i}$ is smooth, and hence it is Lipschitz in $z$ near the mode. The weight $w_{\theta,i}$ is continuous and positive. Hence it is bounded below at the modes. The Gaussian tails make $\pi_{\theta,i}\mathcal V$ bounded, and \eqref{eq:sup-mc-domination} bounds $w_{\theta,i}$ above.
\end{itemize}

\textit{Uniformity.} The constants are uniform in $i$, as \Cref{prop:main-mcmc} requires, when the covariates, the responses and the cluster sizes are bounded, and, in the application, the log response times. Otherwise, as for the Gaussian covariates of the random-coefficient designs, they depend on the observation through the mode and the curvature. Over a growing triangular array their uniformity is then a condition, and for growing $N$ we check the transition schedule through score discrepancies. These bounds suffice without geometric ergodicity in $\mathcal V$-norm.
\end{remark}

\subsection{Information matrices of the random-intercept design}
\label{subsec:sup-fisher}

We compute the exact information matrices at $\theta_*$, $\mathcal I_{\rm obs}=\E(gg^{\trans})$ and $\mathcal I_c=\E(ss^{\trans})$, by enumerating the $2^T$ response patterns for both values of the binary covariate, with $120$-point Gauss--Hermite quadrature over the random effect. Under correct specification $J_*=\Omega_*=\mathcal I_{\rm obs}$, and $\Gamma=(1-\varpi)\Omega_*+r_z^{-1}\mathcal I_{\rm mis}$ (the discussion after \Cref{ass:main-scores}) with $\varpi=0$ and $r_z=1$ gives
$$
V_S=\mathcal I_{\rm obs}^{-1},\qquad V_C=\mathcal I_{\rm obs}^{-1}+\mathcal I_{\rm obs}^{-1}\mathcal I_{\rm mis}\mathcal I_{\rm obs}^{-1}=\mathcal I_{\rm obs}^{-1}\mathcal I_c\mathcal I_{\rm obs}^{-1},
$$
whose diagonals give the last column of the table.

\begin{center}\small\setlength{\tabcolsep}{4pt}
\begin{tabular}{llrrrr}
\toprule
Design & Parameter & $\mathcal I_{{\rm obs},jj}$ & $\mathcal I_{c,jj}$ & $\mathcal I_{c,jj}/\mathcal I_{{\rm obs},jj}$ & $V_{C}/V_{S}$ \\
\midrule
Logistic, $T=8$ & $\beta_0$ & 0.854 & 1.663 & 1.9 & 2.0 \\
 & $\beta_1$ & 0.439 & 0.871 & 2.0 & 2.0 \\
 & $\beta_2$ & 0.700 & 0.703 & 1.0 & 1.1 \\
 & $\lambda$ & 0.361 & 2.000 & 5.5 & 5.8 \\
\bottomrule
\end{tabular}
\end{center}
The eigenvalues of $\mathcal I_{\rm obs}$ lie in $[0.156,1.134]$. Hence $J_*\succ0$ in (P3). Since $s_\lambda=Z^2-1$ with $Z=U/\sigma\sim\mathcal N(0,1)$, $\mathcal I_{c,\lambda\lambda}=\operatorname{Var}(Z^2)=2$, while $\mathcal I_{{\rm obs},\lambda\lambda}=0.361$: most of the information about $\lambda$ is missing, which makes it the expensive coordinate.

\paragraph{The Gaussian example of the introduction.} Let $Y_i=(\mu+U_i)\iota+\epsilon_i$, with $\iota=(1,1,1,1)^{\trans}$, $U_i\sim\mathcal N(0,1/4)$ and $\epsilon_i\sim\mathcal N_4(0,I_4)$ independent, and let the mean $\mu$ be the only unknown parameter. The complete-data score is $s=\iota^{\trans}(Y_i-\mu\iota-U_i\iota)=\iota^{\trans}\epsilon_i$. Hence $\mathcal I_c=4$. Since $Y_i\sim\mathcal N_4\{\mu\iota,I_4+\iota\iota^{\trans}/4\}$, the observed information is $\mathcal I_{\rm obs}=\iota^{\trans}(I_4+\iota\iota^{\trans}/4)^{-1}\iota=4/(1+4/4)=2$. With $\varpi=0$ and $r_z=1$, as in the introduction, the formulas for $V_S$ and $V_C$ above give $V_S=1/2$ and $V_C=\mathcal I_c/\mathcal I_{\rm obs}^2=1=2V_S$. If $\kappa_N\to\kappa$, the variance of $\bar\theta_N-\theta_*$ is $1+2/\kappa$ times the sampling variance. It follows that the conventional $95\%$ interval covers $\theta_*$ with asymptotic probability $2\Phi\{1.96(1+2/\kappa)^{-1/2}\}-1$. This probability is $33\%$, $45\%$, $74\%$ and $93\%$ at $\kappa=0.1$, $0.2$, $1$ and $10$.

\section{Monte Carlo experiments}
\label{sec:sup-mc-design}

In this section, we describe the implementation of the two designs of \Cref{sec:mc}, the panel mixed logit and the logistic random-intercept model, and we report further results in the order of \Cref{sec:mc}. We also add random-coefficient designs, which check the theorems as the dimension of the latent variable grows.

\subsection{Reporting and common implementation}
\label{subsec:sup-mc-common}

\paragraph{Reporting.} We report all runs, including optimization failures and runs with an active projection. We compute the bias and the root mean squared error coordinatewise over the replications, and each table states its number of replications. With $500$ replications, the Monte Carlo standard error of a coverage near $95\%$ is about $1$ percentage point.

\paragraph{Draws and budgets.} We use exact draws whenever they are available and report them separately from approximate draws. The approximate draws come from the independence sampler \eqref{eq:sup-mc-independence-proposal}, with the number of transitions $c$ given in each design. In all designs, we fix the pilot, the region onto which we project the recursion and the budget before the run. Hence the budget is deterministic.

\subsection{The panel mixed logit}
\label{subsec:sup-mnl-design}

This section gives the details of the panel mixed logit of \Cref{subsec:mc-mnl}, which we use for the coverage results and the comparison of costs. We calibrate the design on a real panel that is small enough for the quadrature MLE to be exact. We also fit the estimator to this panel directly, and its reruns give draws of the computational error.

\subsubsection{Data and calibration}
\label{subsec:sup-elec-data}

We use the data set \texttt{Electricity} of the R package \texttt{mlogit} \citep{croissant2020}, from the survey analyzed by \citet{hubertrain2001}. In this survey, $361$ households make $8$ to $12$ choices each ($4308$ in total) among four suppliers. The suppliers differ in price, contract length, whether they are local or well known, and time-of-day or seasonal tariffs. The replication archive contains the data as \texttt{data/raw/electricity.csv}, with SHA-256 checksum
\begin{center}
\small\texttt{a027a2052ce8fd5afecb4256fd1a1220b050ce5fa2c1f3b244facf7e3ebfc337}
\end{center}

We fit the panel mixed logit to these data, with $J=4$ suppliers described by price, contract length and four binary attributes. The utility of alternative $j$ in situation $t$ of household $i$ is $V_{itj}=x_{itj}^{\trans}\beta+\sum_{d=1}^{2}x_{itj,r_d}\,\sigma_d u_{id}$, the choice probability is $\exp(V_{itj})/\sum_{k=1}^{J}\exp(V_{itk})$, and $u_i\sim\mathcal N(0,I_2)$. Hence $\theta=(\beta^{\trans},\log\sigma_1,\log\sigma_2)^{\trans}$ has dimension $8$. We make only two coefficients random to keep the quadrature MLE available as a benchmark. We choose contract length and the time-of-day tariff, the pair of attributes with the largest log likelihood. The true values are the quadrature MLE rounded to three decimals, $\beta=(-0.740,-0.176,1.846,1.252,-7.395,-6.913)^{\trans}$ and $\sigma=(0.323,2.351)^{\trans}$. In each simulated panel, we draw the number of situations of a household and the attribute profile of each situation from the observed ones. The covariates therefore have the distribution of the real data.

\subsubsection{Algorithm and results}

The budget has $m_N=50$ observations per iteration, $r_z=1$ draw, $L_N=2000$ retained iterations and a burn-in of $2000$. Hence $\kappa_N=10^5/N$ equals $10$, $1$ and $0.1$ for $N=10^4,10^5,10^6$, respectively. The draws come from the independence sampler \eqref{eq:sup-mc-independence-proposal} with $64$ transitions. The pilot is a quadrature MLE on the first $\min\{4000,\max\{2000,N^{0.7}\}\}$ observations, and it only needs to fall in the basin of attraction. The pilot also gives the step scale and a preconditioner $P$, the inverse of the information computed from quadrature moments. We project the recursion $\theta_{k+1}=\Pi\{\theta_k+\gamma_{k+1}PH_{k+1}(\theta_k)\}$ onto an ellipsoid around the pilot in the metric of $P^{-1}$. Note that this is \eqref{eq:main-recursion} in the coordinates $P^{-1/2}\theta$. The theorems and $V_C$ are therefore unchanged, and we compute the finite-recursion covariance in these coordinates (Remark~\ref{rem:sup-preconditioner}). The covariance plug-ins use the plug-in $\widehat\Omega$ of \Cref{subsec:feasible} on $1500$ data points with $60$ draws each, and their cost does not depend on $N$. The median time of the inference step is $4.9$, $4.9$ and $2.9$ seconds at $N=10^4,10^5,10^6$, respectively. The benchmark is the quadrature MLE with $41$ nodes per dimension, which we compute for replications $1$--$100$ at $N=10^4$. Each cell has $500$ replications.

\Cref{tab:mc-mnl} gives the results. At $N=10^4$, where the quadrature MLE is available, the standard deviation of the computational error is $0.38$ times that of the sampling error, and the median calibration ratio is $0.75$. With $100$ replications, the ratio of each coordinate has a Monte Carlo standard error of about $0.14$. Hence the prediction errs on the conservative side. The burn-in contraction lies between $11.2$ and $11.4$ in all cells. At the true parameter, the ratio $V_C/V_S$ is between $1.2$ and $4.6$ for the eight coordinates. It follows that the computational share of the variance is moderate at ten passes and dominant at a tenth of a pass.

\subsubsection{Reruns on the real panel}
\label{app:sup-electricity}
\label{subsec:sup-elec-results}

Here we fit the estimator to the real panel, where the quadrature MLE is exact. With the data fixed, reruns with independent seeds are draws of the computational error. We study whether the algorithm reproduces the MLE and its robust standard errors at $5.5$ to $110.8$ passes over the data, and whether the predicted computational standard error matches the spread of the estimates across reruns.

The model is the panel mixed logit of Section~\ref{subsec:sup-elec-data}, with random coefficients on contract length and the time-of-day tariff, and quadrature gives the exact MLE. For five of the mean coefficients, the robust standard errors exceed those from the observed information by $34\%$ to $49\%$. The relevant statistical variance is therefore the sandwich form $V_S$.

The runs use $m_N=20$, $5$ and $1$ households per iteration, $r_z=1$ and $L_N=2000$, i.e., $\kappa_N=110.8$, $27.7$ and $5.5$, respectively. The burn-in has $2000$ iterations ($8000$ at the smallest budget), and the steps are $\gamma_k=0.37(k+k_0)^{-0.6}$ with $k_0=50$, $121$ and $1787$. The burn-in contractions are $9.7$, $8.6$ and $11.3$, and the projection is inactive in all $300$ runs. The pilot is a quadrature MLE on the first $100$ households, and it gives the starting value, the preconditioner and the step scale. The draws come from the independence sampler \eqref{eq:sup-mc-independence-proposal} with $64$ transitions, and the plug-ins use all $361$ households with $60$ draws each. The benchmark is the quadrature MLE with $41$ nodes per dimension. We rerun each budget $100$ times with independent seeds, all derived from one master seed.

\begin{table}[t]
\centering
\small\setlength{\tabcolsep}{4pt}
\caption{Panel mixed logit on the electricity stated-choice data, with $361$ households, $4308$ choice situations and random coefficients on contract length and the time-of-day tariff. MLE: quadrature maximum likelihood estimate with $41$ nodes per dimension, with standard errors from the observed information (s.e.) and the sandwich (Robust). $\kappa_N=m_NL_N/361$: passes over the data in the averaging window, with $m_N=20, 5, 1$ and $L_N=2000$. For each $\kappa_N$, the first run gives the estimate, the statistical-only standard error (S) and the finite-recursion standard error (C).}
\label{tab:app-estimates}
\begin{tabular}{lrrrrrr}
\toprule
 & \multicolumn{3}{c}{MLE} & \multicolumn{3}{c}{$\kappa_N=110.8$} \\
\cmidrule(lr){2-4}\cmidrule(lr){5-7}
Parameter & Estimate & s.e. & Robust & Estimate & S & C \\
\midrule
Price (cents/kWh) & -0.740 & 0.027 & 0.039 & -0.737 & 0.039 & 0.039 \\
Contract length (years) & -0.176 & 0.020 & 0.020 & -0.175 & 0.021 & 0.021 \\
Local supplier & 1.846 & 0.063 & 0.091 & 1.850 & 0.091 & 0.091 \\
Well-known supplier & 1.252 & 0.054 & 0.072 & 1.248 & 0.072 & 0.072 \\
Time-of-day tariff & -7.395 & 0.263 & 0.363 & -7.444 & 0.353 & 0.357 \\
Seasonal tariff & -6.913 & 0.219 & 0.327 & -6.882 & 0.326 & 0.327 \\
$\log\sigma$, contract length & -1.129 & 0.059 & 0.066 & -1.117 & 0.065 & 0.065 \\
$\log\sigma$, time-of-day tariff & 0.855 & 0.066 & 0.070 & 0.872 & 0.068 & 0.069 \\
\midrule
 & \multicolumn{3}{c}{$\kappa_N=27.7$} & \multicolumn{3}{c}{$\kappa_N=5.5$} \\
\cmidrule(lr){2-4}\cmidrule(lr){5-7}
Parameter & Estimate & S & C & Estimate & S & C \\
\midrule
Price (cents/kWh) & -0.739 & 0.039 & 0.040 & -0.722 & 0.039 & 0.041 \\
Contract length (years) & -0.162 & 0.021 & 0.022 & -0.179 & 0.019 & 0.024 \\
Local supplier & 1.836 & 0.091 & 0.093 & 1.785 & 0.090 & 0.096 \\
Well-known supplier & 1.254 & 0.072 & 0.073 & 1.228 & 0.071 & 0.076 \\
Time-of-day tariff & -7.437 & 0.371 & 0.389 & -7.209 & 0.353 & 0.408 \\
Seasonal tariff & -6.885 & 0.325 & 0.331 & -6.740 & 0.323 & 0.344 \\
$\log\sigma$, contract length & -1.135 & 0.065 & 0.067 & -1.175 & 0.074 & 0.084 \\
$\log\sigma$, time-of-day tariff & 0.867 & 0.078 & 0.084 & 0.803 & 0.075 & 0.092 \\
\bottomrule
\end{tabular}
\end{table}

\begin{table}[t]
\centering
\small\setlength{\tabcolsep}{4pt}
\caption{Reruns of the algorithm on the electricity data, with $100$ independent seeds per row and $L_N=2000$. $m_N$: households per iteration. $\kappa_N=m_NL_N/361$: passes over the data in the averaging window. Budget: median burn-in contraction. Ratio: median over the eight parameters of the standard deviation of the estimate across reruns over the mean predicted computational standard error. Cover: share (\%) of rerun and parameter pairs in which the estimate $\pm1.96$ predicted computational standard errors contains the MLE. Share: median share (\%) of the computational variance in the total variance. S.e.\ ratio: median ratio of the finite-recursion to the statistical-only standard error. Time: median single-thread time of a rerun, standard errors included.}
\label{tab:app-reruns}
\begin{tabular}{rrrrrrrr}
\toprule
$m_N$ & $\kappa_N$ & Budget & Ratio & Cover (\%) & Share (\%) & S.e. ratio & Time (s) \\
\midrule
20 & 110.8 & 9.7 & 0.94 & 96 & 1 & 1.01 & 14 \\
5 & 27.7 & 8.6 & 0.98 & 94 & 5 & 1.03 & 4 \\
1 & 5.5 & 11.3 & 0.93 & 96 & 17 & 1.10 & 2 \\
\bottomrule
\end{tabular}
\end{table}

\Cref{tab:app-estimates} gives the MLE and the first run at each budget. Over the $100$ reruns, the largest difference from the MLE is $0.48$, $1.05$ and $1.78$ robust standard errors at the three budgets, respectively. The statistical-only standard error S matches the robust standard error of the MLE. Their ratio has median $1.00$, and its $5\%$ and $95\%$ quantiles are $0.95$ and $1.07$ to $1.08$, respectively. The finite-recursion standard error C exceeds S by at most $2\%$, $10\%$ and $31\%$. \Cref{tab:app-reruns} compares the prediction with the reruns. The standard deviation of the estimate across reruns is $0.94$, $0.98$ and $0.93$ times the predicted computational standard error, i.e., within about one Monte Carlo standard error ($0.07$) of one. Moreover, the interval formed by the reported estimate and the predicted computational standard error contains the MLE in $96\%$, $94\%$ and $96\%$ of the $800$ pairs of rerun and parameter. All coupled pairs meet within $21$ transitions. Hence the estimated sampler bias with the $64$ transitions of the runs is exactly zero.

At these budgets, the computational error changes no conclusion. In all reruns, each mean coefficient is at least $5.7$ finite-recursion standard errors away from zero. This is what the theory predicts. The finite-recursion variance is about $1+(V_C/V_S)/\kappa_N$ times the statistical one, and $V_C/V_S$ lies between $1.2$ and $4.6$ for this model. At $\kappa_N=5.5$, the standard error therefore grows by a factor of at most $\{1+4.6/5.5\}^{1/2}=1.35$, and the largest ratio over all reruns is $1.31$. The computational error matters when $\kappa_N$ is small relative to $V_C/V_S$, as in \Cref{sec:application}.

\subsubsection{Competitors, tuning and misspecification}
\label{subsec:sup-mnl-more}

\emph{Time against accuracy.} A method can buy accuracy with time. Hence we also compare the methods at matched accuracy. \Cref{tab:mc-mnl-frontier} runs the three methods of \Cref{tab:mc-mnl-competitors} at $N=10^5$ with three settings each, on the same data sets, with the same pilot and on one machine, with $50$ replications. Our estimator uses windows of $500$, $2000$ and $8000$ iterations, Monte Carlo Newton--Raphson uses $R=2$, $4$ and $16$ draws with four steps, and simulated maximum likelihood uses $R=50$, $200$ and $800$ draws. With $L_N=8000$, our estimator reaches a root mean squared error of $0.013$ for the coefficients in $55$ seconds. Monte Carlo Newton--Raphson reaches the same accuracy with two draws in $67$ seconds, and $0.010$ with four draws in $95$ seconds. Simulated maximum likelihood needs $800$ draws and $5300$ seconds for a comparable accuracy and coverage. The two methods that use conditional draws reach the same accuracy in a similar time, about a hundred times faster than simulated maximum likelihood. Moreover, at a fixed budget the cost of our estimator does not grow with $N$, and its intervals remain valid below one pass over the data, whereas both competitors need a full pass per step.

\begin{table}[t]
\centering
\small\setlength{\tabcolsep}{4pt}
\caption{Time against accuracy at $N=10^5$, with $50$ replications per row on the same data sets and pilot. Setting: window length $L_N$ or number of draws $R$. Time: median single-thread time of estimation and standard errors, excluding the pilot. RMSE: root mean squared error. Cover: coverage (\%) of the truth by the interval that includes the method's own computational error and, in parentheses, by its plain interval (statistical-only for ours, inverse Louis information for MCNR, outer product of the scores for SML, whose first interval uses the sandwich). Both average over the six coefficients ($\beta$) and the two log standard deviations ($\lambda$).}
\label{tab:mc-mnl-frontier}
\begin{tabular}{llrrrrr}
\toprule
Method & Setting & Time (s) & RMSE $\beta$ & RMSE $\lambda$ & Cover $\beta$ & Cover $\lambda$ \\
\midrule
Proposed & $L_N=500$ & 17 & 0.0246 & 0.0105 & 90 (53) & 94 (56) \\
Proposed & $L_N=2000$ & 25 & 0.0163 & 0.0066 & 95 (76) & 98 (70) \\
Proposed & $L_N=8000$ & 55 & 0.0126 & 0.0051 & 93 (87) & 96 (78) \\
\addlinespace
MCNR & $R=2$ & 67 & 0.0129 & 0.0058 & 94 (87) & 93 (79) \\
MCNR & $R=4$ & 95 & 0.0103 & 0.0046 & 95 (93) & 93 (86) \\
MCNR & $R=16$ & 261 & 0.0101 & 0.0039 & 94 (94) & 97 (95) \\
\addlinespace
SML & $R=50$ & 335 & 0.0893 & 0.0094 & 1 (1) & 56 (46) \\
SML & $R=200$ & 1325 & 0.0216 & 0.0054 & 69 (67) & 84 (73) \\
SML & $R=800$ & 5300 & 0.0105 & 0.0041 & 93 (93) & 93 (92) \\
\addlinespace
\bottomrule
\end{tabular}
\end{table}

\emph{Tuning.} We change one factor at a time from the base setting to see whether the coverage depends on the tuning (\Cref{tab:mc-mnl-sensitivity}). Under all changes, the finite-recursion interval covers $94\%$ to $96\%$ of the truth, whereas the statistical-only interval covers $64\%$ to $81\%$ at $N=10^5$, as in the base setting. The step exponent and the batch size change the root mean squared error by up to $20\%$, and the coverage remains the same. At $N=10^4$, where we compute the MLE, the calibration ratio lies between $0.73$ and $0.77$.

\begin{table}[t]
\centering
\small\setlength{\tabcolsep}{4pt}
\caption{Sensitivity to the tuning in the design of \Cref{subsec:mc-mnl}, with $500$ replications per row. Setting: the one factor changed from the base ($m_N=50$, $L_N=2000$, burn-in $2000$, step exponent $0.6$, $64$ transitions), with $m_NL_N$ fixed. S and F: coverage (\%) of the truth by the statistical-only and finite-recursion intervals. RMSE: root mean squared error. Both average over the six coefficients ($\beta$) and the two log standard deviations ($\lambda$). Calib.: median ratio of the variance of the estimate minus the MLE to its finite-recursion prediction, at $N=10^4$. Budget: mean burn-in contraction.}
\label{tab:mc-mnl-sensitivity}
\begin{tabular}{rlrrrrrrrr}
\toprule
$N$ & Setting & S $\beta$ & F $\beta$ & S $\lambda$ & F $\lambda$ & RMSE $\beta$ & RMSE $\lambda$ & Calib. & Budget \\
\midrule
$10^{4}$ & Base & 93 & 95 & 91 & 95 & 0.0308 & 0.0128 & 0.74 & 11.3 \\
 & Step scale x 0.5 & 93 & 95 & 92 & 96 & 0.0304 & 0.0125 & 0.77 & 7.3 \\
 & Step scale x 2 & 92 & 95 & 90 & 95 & 0.031 & 0.013 & 0.73 & 15.2 \\
$10^{5}$ & Base & 75 & 95 & 70 & 95 & 0.0174 & 0.0072 & -- & 11.2 \\
 & Step scale x 0.5 & 77 & 95 & 72 & 95 & 0.0166 & 0.0069 & -- & 7.3 \\
 & Step scale x 2 & 74 & 95 & 69 & 94 & 0.0177 & 0.0073 & -- & 15.2 \\
 & Step exponent 0.51 & 74 & 95 & 69 & 94 & 0.0177 & 0.0074 & -- & 15.6 \\
 & Step exponent 0.75 & 79 & 95 & 73 & 94 & 0.0157 & 0.0065 & -- & 5.5 \\
 & Burn-in 500 & 76 & 96 & 68 & 96 & 0.0166 & 0.0072 & -- & 4.0 \\
 & Burn-in 4000 & 76 & 94 & 68 & 95 & 0.0164 & 0.0071 & -- & 17.5 \\
 & Batch 10 & 74 & 95 & 68 & 95 & 0.0177 & 0.0074 & -- & 3.7 \\
 & Batch 200 & 81 & 95 & 73 & 95 & 0.0142 & 0.0065 & -- & 17.0 \\
 & 16 transitions & 76 & 96 & 64 & 95 & 0.0165 & 0.0075 & -- & 11.2 \\
\bottomrule
\end{tabular}
\end{table}

\emph{Misspecification.} To check the sandwich form, we add to the data-generating process a random coefficient on the attribute \texttt{wk} with standard deviation $2$, which the model omits (\Cref{tab:mc-mnl-misspec}). The target is the pseudo-true value, which we compute by quadrature maximum likelihood on $5\times10^6$ households. The sandwich standard error exceeds the information-based one by a factor of $1.74$ for \texttt{wk} and by at most $5\%$ for the other parameters. With the sandwich, the finite-recursion interval covers the pseudo-true value in $94\%$ to $97\%$ of the runs for all parameters and both sample sizes. With the inverse information, it covers \texttt{wk} in only $80\%$ and $86\%$ of the runs. Note that at $N=10^5$, i.e., one pass over the data, the statistical-only interval covers $64\%$ to $84\%$ even with the sandwich, as in \Cref{tab:mc-mnl}.

\begin{table}[t]
\centering
\small\setlength{\tabcolsep}{4pt}
\caption{Misspecified panel mixed logit, with $500$ replications per $N$. The data have a random coefficient with standard deviation $2.0$ on \texttt{wk}, which the model omits. Ratio: sandwich over information-based standard error at the pseudo-true value. Finite and Statistical: coverage (\%) of the pseudo-true value, computed by quadrature maximum likelihood on $5\times10^6$ households, by the finite-recursion and statistical-only intervals with the sandwich $\widehat J^{-1}\widehat\Omega\widehat J^{-1}$ (Sandwich) or with $\widehat J^{-1}$ (Information).}
\label{tab:mc-mnl-misspec}
\begin{tabular}{rlrrrrr}
\toprule
 & & & \multicolumn{2}{c}{Finite} & \multicolumn{2}{c}{Statistical} \\
\cmidrule(lr){4-5}\cmidrule(lr){6-7}
$N$ & Parameter & Ratio & Sandwich & Information & Sandwich & Information \\
\midrule
$10^{4}$ & \texttt{pf} & 1.04 & 94 & 93 & 93 & 92 \\
 & \texttt{cl} & 1.00 & 96 & 96 & 93 & 93 \\
 & \texttt{loc} & 1.00 & 95 & 95 & 94 & 94 \\
 & \texttt{wk} & 1.74 & 96 & 80 & 94 & 74 \\
 & \texttt{tod} & 1.04 & 95 & 94 & 92 & 91 \\
 & \texttt{seas} & 1.05 & 94 & 92 & 92 & 91 \\
 & \texttt{lnsd\_cl} & 1.02 & 96 & 96 & 94 & 92 \\
 & \texttt{lnsd\_tod} & 1.01 & 96 & 96 & 90 & 91 \\
\addlinespace
$10^{5}$ & \texttt{pf} & 1.04 & 97 & 97 & 84 & 83 \\
 & \texttt{cl} & 1.00 & 95 & 95 & 67 & 67 \\
 & \texttt{loc} & 1.00 & 96 & 96 & 82 & 83 \\
 & \texttt{wk} & 1.74 & 96 & 86 & 80 & 53 \\
 & \texttt{tod} & 1.04 & 94 & 94 & 65 & 62 \\
 & \texttt{seas} & 1.05 & 97 & 97 & 84 & 81 \\
 & \texttt{lnsd\_cl} & 1.02 & 96 & 96 & 75 & 74 \\
 & \texttt{lnsd\_tod} & 1.01 & 94 & 94 & 64 & 63 \\
\addlinespace
\bottomrule
\end{tabular}
\end{table}

\subsection{The random-intercept design}
\label{app:sup-benchmarks}

We use the logistic random-intercept design ($D=1$) of \Cref{sec:mc} to study the sampler bias and short averaging windows. In this design, quadrature gives the integrated MLE of each data set, and exact conditional draws are available. Hence we observe the computational error of each run directly. Section~\ref{sec:mc-results} studies the coupled estimate of the sampler bias and the bias-corrected estimator as the sampler bias grows with $N$, and Section~\ref{subsec:sup-anywindow} studies short averaging windows. We report exact and approximate draws separately.

\subsubsection{Data-generating process}
\label{subsec:mc-dgps}

The design has independent clusters, a binary cluster-level covariate $A_i$, a time trend and the parameterization $\lambda=\log\sigma$. Hence the parameter has dimension four. Set $T=8$, let $A_i\sim\operatorname{Bernoulli}(1/2)$, and use
$$
X_{ij}=(1,A_i,t_j)^{\trans},
\qquad
t_j=-1+2(j-1)/(T-1),\quad j=1,\ldots,T.
$$
Generate
\begin{align*}
U_i&\sim\mathcal N(0,\sigma_0^2),
&\sigma_0&=0.75,\nonumber\\
Y_{ij}\mid A_i,U_i
&\sim\operatorname{Bernoulli}
\left[\Lambda\{X_{ij}^{\trans}\beta_0+U_i\}\right],
&\beta_0&=(-0.75,0.80,-0.50)^{\trans}.
\end{align*}
The parameter is $\theta_*=(\beta_0^{\trans},\log 0.75)^{\trans}$. The exact Fisher information of this design has smallest eigenvalue $0.156$ and condition number $7$ (Section~\ref{subsec:sup-fisher}).

\paragraph{Exact draws and the benchmark.} For $D=1$, the conditional log density \eqref{eq:sup-mc-posterior} is strictly concave with analytic derivatives. Hence we obtain exact draws by adaptive rejection sampling, with independent random-number streams for observations, iterations and fresh-score replications. Writing $u=\exp(\lambda) z$,
\begin{equation}
p_\theta(y_i\mid x_i)=\int L_i(\beta,\exp(\lambda) z)\phi(z)\,\mathrm dz,
\label{eq:sup-standard-normal-integral}
\end{equation}
with $L_i$ the conditional response likelihood. The benchmark MLE integrates \eqref{eq:sup-standard-normal-integral} by Gauss--Hermite quadrature with $61$ nodes.

\subsubsection{Algorithm and budget}
\label{subsec:sup-bench-budget}

All runs use
$$
\gamma_k=\gamma_0(k+k_0)^{-0.60},
\qquad k_0=50,
\qquad
\gamma_0=\frac{0.50}{\max\{1,\lambda_{\max}(\widehat J_{\mathrm{pilot}})\}}.
$$
The pilot is a warm-up of the recursion on the full data, i.e., $2000$ updates of one observation each from $\theta=0$, with the sampler of the run and the projection onto
$$
\Theta=[-3,3]^3\times[\log(0.15),\log(1.50)].
$$
The pilot $\widetilde\theta_N$ is the average of the second half of the warm-up, and $\widehat J_{\mathrm{pilot}}$ is the observed information at the pilot on the first $200$ observations. We then project the run onto the trust region $\mathcal T_N=\Theta\cap\overline B(\widetilde\theta_N,1)$, centered at the pilot. We fix the pilot, the trust radius and the budget before the run starts. Under Assumptions~\ref{ass:main-geometry}, \ref{ass:main-pilot}, \ref{ass:main-schedule}, \ref{ass:main-scores} and~\ref{ass:main-bias}(a), the projection is asymptotically inactive on the retained window, and it may be active during the burn-in.

The burn-in has $b_N=2500$ iterations, and we average the $L_N$ iterations that follow. Note that two features of the design lie outside Assumption~\ref{ass:main-schedule}. First, the burn-in is fixed as $K_N$ grows. Second, $L_N$ is also fixed in Section~\ref{subsec:sup-anywindow}. These designs are therefore a stress test of the theorems at realistic budgets.

\paragraph{Approximate sampler.}
\label{subsec:mc-approx-sampler}
The approximate sampler is the independence sampler \eqref{eq:sup-mc-independence-proposal}, with $c\in\{1,2,3,4,6,8\}$ transitions in Section~\ref{sec:mc-results} and $c=32$ in Section~\ref{subsec:sup-anywindow}. The kernel leaves the conditional law invariant. However, a finite number of transitions yields a biased draw.

\subsubsection{The coupled estimate of the sampler bias and the bias-corrected estimator}
\label{sec:mc-results}

\paragraph{Design.} We vary the number of transitions $c$ to move the sampler bias from negligible to many standard errors. The experiment of \Cref{tab:mc-E2-shift-correction} and \Cref{tab:sup-E2-full} uses $N\in\{500,2000,8000,32000\}$, with $300$ data sets for each $N$ and the same data sets for all values of $c$. After the warm-up pilot, we fit each data set with one pass over the data ($m_N=5$, $L_N=N/5$, a burn-in of $2500$ iterations) and $c\in\{1,2,3,4,6,8\}$ transitions of the approximate sampler. After the run, we compute the coupled estimate of the sampler bias at $\bar\theta_N$ on all $N$ observations, with $\max(1,16000/N)$ coupled pairs per observation. Note that the estimate uses only the sampler of the run. The matrix $\widehat J$ is the observed information at the estimate, computed by quadrature. The benchmark is the quadrature MLE of each data set, which gives the errors of both the estimate and the bias-corrected estimate.

\begin{table}[t]
\centering
\small\setlength{\tabcolsep}{4pt}
\caption{Sampler bias and its correction in the design of \Cref{subsec:mc-approx}, for $\log\sigma$, by the number $c$ of transitions, with 300 replications per cell. $\widehat\delta$: median estimated standardized bias. Width: median ratio of the standard error to that at the largest $c$ on the same data set. Error: median of the estimate minus the MLE over the finite-recursion standard error, before (U) and after (C) the bias correction. Coverage (\%) of the truth by the nominal $95\%$ finite-recursion interval centered at the estimate (U) or at the bias-corrected estimate (C). With the warm-up and the burn-in, a run makes 30.0, 8.2, 2.8 and 1.5 passes in total. The Monte Carlo standard error of a coverage near $95\%$ is about 1.3 points. With $c\le2$ the sampler bias is several standard errors, beyond the range of \Cref{thm:main-feasible}(b).}
\label{tab:sup-E2-full}
\begin{tabular}{rrrrrrrr}
\toprule
$N$ & $c$ & $\widehat\delta$ & Width & \multicolumn{2}{c}{Error} & \multicolumn{2}{c}{Coverage} \\
\cmidrule(lr){5-6}\cmidrule(lr){7-8}
 & & & & U & C & U & C \\
\midrule
500 & 1 & 32.96 & 2.46 & -7.07 & -40.21 & 0 & 0 \\
 & 2 & 2.63 & 3.08 & -1.75 & -4.31 & 62 & 21 \\
 & 3 & -0.93 & 1.18 & -0.88 & 0.14 & 93 & 97 \\
 & 4 & -0.30 & 1.04 & -0.32 & -0.01 & 95 & 97 \\
 & 6 & -0.04 & 0.99 & 0.01 & 0.06 & 95 & 95 \\
 & 8 & -0.00 & 1.00 & -0.03 & -0.02 & 98 & 98 \\
\midrule
2000 & 1 & 33.96 & 3.71 & -7.36 & -41.30 & 0 & 0 \\
 & 2 & 3.80 & 4.67 & -2.44 & -6.01 & 35 & 0 \\
 & 3 & -1.44 & 1.14 & -1.26 & 0.15 & 76 & 95 \\
 & 4 & -0.50 & 1.04 & -0.53 & -0.05 & 95 & 97 \\
 & 6 & -0.06 & 1.01 & -0.07 & 0.00 & 97 & 97 \\
 & 8 & -0.00 & 1.00 & 0.05 & 0.05 & 93 & 93 \\
\midrule
8000 & 1 & 33.21 & 5.63 & -7.18 & -40.48 & 0 & 0 \\
 & 2 & 3.24 & 6.37 & -3.05 & -5.13 & 26 & 0 \\
 & 3 & -2.09 & 1.17 & -2.00 & 0.23 & 47 & 97 \\
 & 4 & -0.68 & 1.06 & -0.63 & 0.10 & 91 & 96 \\
 & 6 & -0.09 & 1.02 & -0.19 & -0.09 & 95 & 95 \\
 & 8 & -0.01 & 1.00 & 0.03 & 0.04 & 95 & 95 \\
\midrule
32000 & 1 & 27.49 & 11.37 & -5.99 & -33.47 & 0 & 0 \\
 & 2 & 2.03 & 13.36 & -3.35 & -3.29 & 37 & 4 \\
 & 3 & -3.37 & 1.21 & -3.06 & 0.19 & 11 & 97 \\
 & 4 & -1.16 & 1.06 & -1.10 & 0.05 & 80 & 95 \\
 & 6 & -0.14 & 1.01 & -0.27 & -0.13 & 96 & 96 \\
 & 8 & -0.02 & 1.00 & -0.00 & 0.02 & 97 & 98 \\
\bottomrule
\end{tabular}
\end{table}

\paragraph{Results.} \Cref{tab:sup-E2-full} adds the rows $c=1$, $2$ and $6$ to \Cref{tab:mc-E2-shift-correction}. Within the range of \Cref{thm:main-feasible}(b), the coupled estimate tracks the realized error. In particular, at $c=4$ the median estimated standardized bias of $\log\sigma$ goes from $-0.30$ to $-1.16$ as $N$ grows, against a median standardized error of $-0.32$ to $-1.10$. At $c=3$, the estimate reaches $-3.37$ against a realized error of $-3.06$, and the bias-corrected interval still covers $95\%$ to $97\%$. At $c\le2$, the bias lies beyond the range of \Cref{thm:main-feasible}(b), and the estimated standardized bias flags it, with values between $2$ and $34$.

\paragraph{The smallest adequate number of transitions.} We judge $c$ by the error, the coverage and the width together. Note that a wide interval can cover despite a large error. In particular, with one or two transitions the finite-recursion interval is $2.5$ to $13$ times wider than at $c=8$ (column Width of \Cref{tab:sup-E2-full}). We call $c$ adequate for $\log\sigma$ when three conditions hold. First, the absolute median standardized error is at most $0.3$, the standardized bias at which a nominal $95\%$ interval covers less than $94\%$ (\Cref{prop:sup-coverage}). Second, the coverage over all runs is at least $94\%$, i.e., within one Monte Carlo standard error ($1.3$ percentage points with $300$ runs) of the nominal level. Third, the interval is at most $1.1$ times as wide as at $c=8$. The width condition matters, since an interval $10\%$ wider than needed covers $97\%$ with zero error. A wider interval can thus owe its coverage to its width. Under these conditions, the smallest adequate $c$ is $6$ for the uncorrected estimator and $4$ for the bias-corrected estimator, for all values of $N$. With a width bound of $1.25$, or with no width bound, the bias-corrected estimator needs $3$ transitions for all $N$, whereas the uncorrected estimator still needs $6$. Hence the correction saves two of the six transitions at every sample size.

\subsubsection{Short averaging windows}
\label{subsec:sup-anywindow}

\Cref{thm:main-feasible}(c) allows an averaging window of any length, with exact or approximate draws. We check this result with $N=200$, a batch of $m_N=4$ observations, a burn-in of $2500$ iterations and windows $L_N\in\{1,10,100,1000\}$. Hence $b_N\ge0.7K_N$ in all runs. The benchmark is the quadrature MLE. The draws are exact or come from $32$ transitions of the approximate sampler, whose bias is negligible in this design. Each of the eight cells has $500$ replications. \Cref{tab:sup-anywindow} compares the variance of the observed computational error with the finite-recursion and the asymptotic predictions.

The asymptotic form $(m_NL_N)^{-1}V_C$ overstates this variance by a factor of more than $700$ for all coordinates when $L_N=1$, and by a factor between $1.4$ and $7.0$ when $L_N=1000$, as \Cref{thm:sup-any-window} predicts. A short window averages few iterates. However, each iterate inherits the noise that the recursion accumulates during the burn-in. Over all runs, the observed variance lies between $0.83$ and $1.40$ times its finite-recursion prediction for all coordinates, windows and samplers, and the finite-recursion interval covers the MLE in $93\%$ to $97\%$ of the runs. At $N=200$ and $m_N=4$, the statistical error dominates. Hence both intervals cover the truth at close to the nominal level, with $93.6\%$ to $97.8\%$ for the finite-recursion interval and $93.2\%$ to $96.0\%$ for the statistical-only one.

\begin{table}[ht]
\centering
\small\setlength{\tabcolsep}{4pt}
\caption{Short averaging windows in the logistic random-intercept design, with $N=200$, $T=8$, $m_N=4$, burn-in $2500$ and $500$ replications per row. Draws: exact, or approximate with $32$ transitions of the independence-$t_5$ sampler. A run makes $60$ to $80$ passes in total, warm-up included. Fin: variance of the estimate minus the MLE over its mean finite-recursion prediction. Asy: factor by which the asymptotic form $(m_NL_N)^{-1}V_C$ overstates that variance. Cover: coverage (\%) of the MLE by the estimate $\pm1.96$ finite-recursion computational standard errors. $\beta$: median over the three coefficients. $\lambda$: $\log\sigma$.}
\label{tab:sup-anywindow}
\begin{tabular}{llrrrrrr}
\toprule
 & & \multicolumn{3}{c}{$\beta$} & \multicolumn{3}{c}{$\lambda$} \\
\cmidrule(lr){3-5}\cmidrule(lr){6-8}
Draws & $L_N$ & Fin & Asy & Cover & Fin & Asy & Cover \\
\midrule
Exact & $1$ & $1.00$ & $1{,}197$ & $95$ & $1.02$ & $2{,}108$ & $96$ \\
 & $10$ & $1.05$ & $115$ & $95$ & $1.03$ & $179$ & $95$ \\
 & $100$ & $1.05$ & $12.9$ & $94$ & $1.24$ & $15.2$ & $93$ \\
 & $1000$ & $1.02$ & $2.36$ & $93$ & $1.23$ & $2.14$ & $94$ \\
\addlinespace
Approximate & $1$ & $1.02$ & $1{,}210$ & $96$ & $1.08$ & $7{,}042$ & $96$ \\
 & $10$ & $1.02$ & $116$ & $95$ & $1.40$ & $281$ & $95$ \\
 & $100$ & $0.95$ & $14$ & $95$ & $1.05$ & $16.5$ & $95$ \\
 & $1000$ & $1.03$ & $2.64$ & $95$ & $1.36$ & $7.03$ & $94$ \\
\bottomrule
\end{tabular}
\end{table}

\subsection{Random-coefficient designs}
\label{subsec:sup-rc}

We use designs with $D$ random coefficients, as in mixed-logit panels, to study how the dimension of the latent variable affects the computational error. Observation $i$ has $T$ responses with covariates $x_{ij}\in\R^D$, $x_{ij1}=1$ and $x_{ijd}\sim\mathcal N(0,1)$ for $d\ge2$, and latent coefficients $u_i\sim\mathcal N\{0,\operatorname{diag}(\sigma_1^2,\ldots,\sigma_D^2)\}$. The parameter is $\theta=(\beta^{\trans},\lambda^{\trans})^{\trans}$ with $\lambda_d=\log\sigma_d$, of dimension $2D$, and the truth is $\beta_d=(-1)^{d+1}/2$, $\sigma_d=1/2$. The complete-data score is $s_{\beta}=X_i^{\trans}\{y_i-\mu_i(u)\}$, $s_{\lambda_d}=-1+u_d^2/\sigma_d^2$, where $\mu_i(u)=X_i(\beta+u)$ for the Gaussian response and $\mu_{ij}(u)=\Lambda\{x_{ij}^{\trans}(\beta+u)\}$ for the logistic response. The complete-data Hessian has the block $-X_i^{\trans}\operatorname{diag}\{v_{ij}\}X_i$ for $\beta$, with $v_{ij}=1$ (Gaussian) or $\mu_{ij}(1-\mu_{ij})$ (logistic), the diagonal $-2u_d^2/\sigma_d^2$ for $\lambda$, and a zero cross block.

\paragraph{Gaussian response.} $y_{ij}=x_{ij}^{\trans}(\beta+u_i)+e_{ij}$ with $e_{ij}\sim\mathcal N(0,1)$ and $T=10$. The conditional law of $u_i$ given $y_i$ is Gaussian. Hence the exact draws, the score of an observation (Fisher's identity), the conditional covariance of the complete score and the observed information (Louis' identity) have closed forms. The sampler adds no bias, and the design isolates the error of the recursion. We compute the MLE by Newton's method with the exact information.

\paragraph{Logistic response.} $y_{ij}\mid u_i\sim\operatorname{Bernoulli}[\Lambda\{x_{ij}^{\trans}(\beta+u_i)\}]$ with $T=20$. This design uses approximate draws in up to ten latent dimensions. The integrated likelihood is a $D$-dimensional integral, and we use the true value as the benchmark. The draws come from the independence sampler \eqref{eq:sup-mc-independence-proposal} with $c=64$ transitions. The covariance plug-ins are the simulation-only estimators of Section~\ref{subsec:feasible} on $1500$ data points spread evenly over the sample, with $60$ draws of $32$ transitions per observation, and the fresh-score covariance (\Cref{rem:sup-fresh-covariance}) uses $n_H=100$ mini-batch scores of the sampler of the run.

\paragraph{Information of the designs.} \Cref{tab:sup-rc-information} reports the extreme eigenvalues of $J_*$ and the ratio $V_C/V_S$ of the computational to the statistical variance for $m_N/N\to0$ and $r_z=1$. The ratio increases with $D$ for both responses. It follows that a higher dimension requires more passes over the data.

\begin{table}[t]
\centering
\small\setlength{\tabcolsep}{4pt}
\caption{Information of the random-coefficient designs at the truth, from $4000$ simulated observations, with $\dim\theta=2D$. $\lambda_{\min}$, $\lambda_{\max}$ and cond.: extreme eigenvalues and condition number of $J_*$. $V_C/V_S$: range over the coefficient means ($\beta$) or log standard deviations ($\lambda$), with $m_N/N\to0$ and $r_z=1$. Gaussian values are exact and logistic values use simulation-only moments.}
\label{tab:sup-rc-information}
\begin{tabular}{lrrrrrrr}
\toprule
Response & $D$ & $T$ & $\lambda_{\min}$ & $\lambda_{\max}$ & cond. & $V_C/V_S$ ($\beta$) & $V_C/V_S$ ($\lambda$) \\
\midrule
Gaussian & 3 & 10 & 0.848 & 2.73 & 3.2 & 3.5--3.8 & 2.2--2.3 \\
Gaussian & 7 & 10 & 0.675 & 2.44 & 3.6 & 4.1--4.4 & 2.7--2.9 \\
Gaussian & 10 & 10 & 0.555 & 2.21 & 4.0 & 4.6--4.9 & 3.1--3.7 \\
\midrule
Logistic & 3 & 20 & 0.269 & 1.96 & 7.3 & 2.2--2.3 & 4.7--6.0 \\
Logistic & 7 & 20 & 0.145 & 1.68 & 11.5 & 2.6--2.8 & 7.4--8.3 \\
Logistic & 10 & 20 & 0.092 & 1.51 & 16.4 & 3.1--3.7 & 8.6--10.6 \\
\bottomrule
\end{tabular}
\end{table}

\subsubsection{Results}
\label{subsec:sup-rc-results}

Here we study whether the finite-recursion interval keeps its coverage below one pass over the data as the dimension of the latent variable grows. The Gaussian design has exact draws and a computable MLE, whereas the logistic design uses approximate draws in up to ten latent dimensions.

\emph{Implementation.} We use the step size $\gamma_k=\gamma_0(k+50)^{-0.6}$ with $\gamma_0=0.5/\max\{1,\lambda_{\max}(\widehat J_{\rm pilot})\}$ ($0.9$ in place of $0.5$ in the logistic design). In the Gaussian design, the pilot is the exact MLE on the first $N^{0.6}$ observations. In the logistic design, it is a pooled logistic regression for $\beta$ with $\sigma_d=0.3$, followed by $4000$ steps of the recursion, both on the first $N^{0.7}$ observations. We project the recursion onto a box and onto a ball of radius $1$ ($2$ in the logistic design) around the pilot, and we fix the budget before the run. The Gaussian design uses $m_N=50$, $L_N=2000$ and a burn-in of $2000$. Hence $\kappa_N=10^5/N$ equals $10$, $1$ and $0.1$ for $N=10^4,10^5,10^6$, respectively. The logistic design uses $m_N=20$, $L_N=2500$ and a burn-in of $20{,}000$, i.e., $\kappa_N=5\times10^4/N$ equals $5$ and $0.5$ for $N=10^4,10^5$, respectively. Including the burn-in, a run makes $45$ and $4.5$ passes in total. The \emph{calibration ratio} is the empirical variance of the computational error $\bar\theta_N-\widehat\theta_N$ divided by its finite-recursion prediction $\mathcal C_N(\widehat J,\widehat\Gamma)$. A ratio of $1$ means an exact prediction. The tables also report, in the column Budget, the burn-in contraction $\lambda_{\min}(\widehat J)\sum_{j\le a_N}\gamma_j$ of \Cref{subsec:main-assumption-discussion}.

\emph{Gaussian design} (\Cref{tab:mc-tall}). The finite-recursion interval covers $94\%$ to $96\%$ of the truth in all $18$ entries, from ten passes over the data down to a tenth of a pass. The statistical-only interval comes close to the nominal level only at ten passes. At $\kappa_N=10$, where the computational standard deviation is $57\%$ to $65\%$ of the statistical one, it covers the coefficient means in $90\%$ to $91\%$ of the runs. Its coverage falls to $61\%$ to $64\%$ at $\kappa_N=1$, and to $24\%$ to $26\%$ at $\kappa_N=0.1$, where the computational error is $4.1$ to $6.6$ times the statistical error. The median calibration ratio lies between $0.94$ and $1.05$ in all cells. Hence the covariance of \Cref{thm:main-distribution} describes the computational error in $20$ dimensions. At $N=10^6$, the recursion takes $0.3$, $0.5$ and $1.2$ seconds at $D=3,7,10$, respectively, against $7.3$, $22.7$ and $37.7$ seconds for the exact Newton MLE on the full sample, even though the Gaussian model has closed-form scores. From $N=10^4$ to $N=10^6$, the time of the recursion at a fixed budget grows by a factor of two to four, whereas that of the MLE grows roughly in proportion to $N$.

\begin{table}[t]
\centering
\small\setlength{\tabcolsep}{4pt}
\caption{Gaussian random-coefficient design with exact draws, $T=10$ and $500$ replications per row. $D$: number of random coefficients, so $\dim\theta=2D$. With $(m_N,L_N)=(50,2000)$ and burn-in $2000$, $\kappa_N=10^5/N$. Time: single-thread time of the recursion per replication. MLE: single-thread time of the Newton MLE on the full sample. SD ratio: median over the coordinates of the standard deviation of the estimate minus the MLE over that of the MLE minus the truth. Calib.: median ratio of the variance of the estimate minus the MLE to its finite-recursion prediction. Stat.\ and Finite: coverage (\%) of the truth by the statistical-only and finite-recursion intervals, averaged over the $D$ coefficient means ($\beta$) or the $D$ log standard deviations ($\lambda$).}
\label{tab:mc-tall}
\begin{tabular}{rrrrrrrrrrrrr}
\toprule
 & & & & & \multicolumn{4}{c}{$\beta$} & \multicolumn{4}{c}{$\lambda$} \\
\cmidrule(lr){6-9}\cmidrule(lr){10-13}
$D$ & $N$ & $\kappa_N$ & \stackhead{Time\\(s)} & \stackhead{MLE\\(s)} & \stackhead{SD\\ratio} & Calib. & Stat. & Finite & \stackhead{SD\\ratio} & Calib. & Stat. & Finite \\
\midrule
3 & $10^{4}$ & 10.0 & 0.1 & 0.1 & 0.57 & 0.97 & 90 & 95 & 0.39 & 0.94 & 93 & 95 \\
 & $10^{5}$ & 1.0 & 0.3 & 0.7 & 1.87 & 0.97 & 64 & 96 & 1.24 & 0.95 & 77 & 94 \\
 & $10^{6}$ & 0.1 & 0.3 & 7.3 & 5.73 & 0.99 & 26 & 95 & 4.1 & 0.98 & 35 & 95 \\
\midrule
7 & $10^{4}$ & 10.0 & 0.2 & 0.2 & 0.62 & 1.0 & 91 & 95 & 0.43 & 0.96 & 92 & 95 \\
 & $10^{5}$ & 1.0 & 0.4 & 2.2 & 2.01 & 1.05 & 61 & 94 & 1.39 & 0.99 & 74 & 95 \\
 & $10^{6}$ & 0.1 & 0.5 & 22.7 & 6.19 & 0.98 & 25 & 95 & 4.5 & 1.05 & 32 & 95 \\
\midrule
10 & $10^{4}$ & 10.0 & 0.3 & 0.5 & 0.65 & 1.02 & 90 & 95 & 0.48 & 1.01 & 92 & 95 \\
 & $10^{5}$ & 1.0 & 0.5 & 3.8 & 2.1 & 1.0 & 61 & 95 & 1.57 & 1.01 & 71 & 95 \\
 & $10^{6}$ & 0.1 & 1.2 & 37.7 & 6.57 & 0.98 & 24 & 95 & 4.83 & 0.98 & 30 & 95 \\
\bottomrule
\end{tabular}
\end{table}

\emph{Logistic design} (\Cref{tab:mc-tall-lrc}). With simulation-only plug-ins and the plug-in $\widehat\Omega$ of \Cref{subsec:feasible}, the finite-recursion interval covers $94\%$ to $96\%$ of the truth in all cells. Moreover, $|\bar z|\le0.06$ and the standardized errors have standard deviation $0.98$ to $1.00$. Hence the sampler bias is negligible at this accuracy. The statistical-only interval covers $89\%$ to $93\%$ at $\kappa_N=5$, and $57\%$ to $67\%$ at $\kappa_N=0.5$, where the finite-recursion standard error is $2.1$ to $2.5$ times as large.

\begin{table}[t]
\centering
\small\setlength{\tabcolsep}{4pt}
\caption{Logistic random-coefficient design with approximate draws ($64$ transitions), $T=20$ and $500$ replications per row, with the truth as the benchmark. $D$: number of random coefficients, so $\dim\theta=2D$. With $(m_N,L_N)=(20,2500)$ and burn-in $20000$, $\kappa_N=5\times10^4/N$. Budget: mean burn-in contraction. Time: single-thread time of the recursion per replication. Stat.\ and Finite: coverage (\%) of the truth by the statistical-only and finite-recursion intervals, averaged over the $D$ coefficient means ($\beta$) or the $D$ log standard deviations ($\lambda$). Ratio: median ratio of the finite-recursion to the statistical-only standard error. $\bar z$: mean of the estimate minus the truth over the finite-recursion standard error.}
\label{tab:mc-tall-lrc}
\begin{tabular}{rrrrrrrrrrrrr}
\toprule
 & & & & & \multicolumn{4}{c}{$\beta$} & \multicolumn{4}{c}{$\lambda$} \\
\cmidrule(lr){6-9}\cmidrule(lr){10-13}
$D$ & $N$ & $\kappa_N$ & Budget & \stackhead{Time\\(s)} & Stat. & Finite & Ratio & $\bar z$ & Stat. & Finite & Ratio & $\bar z$ \\
\midrule
3 & $10^{4}$ & 5.0 & 14.3 & 36 & 93 & 96 & 1.15 & -0.03 & 89 & 94 & 1.19 & -0.03 \\
 & $10^{5}$ & 0.5 & 14.5 & 38 & 64 & 95 & 2.08 & -0.0 & 60 & 95 & 2.31 & -0.02 \\
\midrule
7 & $10^{4}$ & 5.0 & 7.4 & 47 & 92 & 95 & 1.15 & -0.04 & 90 & 96 & 1.21 & -0.02 \\
 & $10^{5}$ & 0.5 & 7.7 & 49 & 64 & 95 & 2.05 & 0.03 & 58 & 96 & 2.42 & -0.04 \\
\midrule
10 & $10^{4}$ & 5.0 & 4.8 & 52 & 92 & 95 & 1.15 & -0.03 & 90 & 96 & 1.23 & -0.06 \\
 & $10^{5}$ & 0.5 & 4.9 & 51 & 67 & 95 & 2.05 & -0.0 & 57 & 95 & 2.48 & -0.04 \\
\bottomrule
\end{tabular}
\end{table}

\section{The IPIP application: details}
\label{app:sup-ipip}

In this section, we describe the data from the International Personality Item Pool (IPIP), the model, the implementation, the sampler diagnostics and the cost of the application of \Cref{sec:application}. These details allow one to reproduce the run. Exact draws and quadrature are infeasible for this model. Hence all results below use the approximate sampler.

\subsection{Data}
\label{subsec:sup-ipip-data}

The data are the IPIP Big-Five factor markers \citep{goldberg1992}, collected online between 2016 and 2018 by the Open-Source Psychometrics Project. The file is available at the address below, and the second line gives its SHA-256 checksum.
\begin{center}
\small\url{https://openpsychometrics.org/_rawdata/IPIP-FFM-data-8Nov2018.zip}\\
\texttt{d19ca933d974c371a48896c7dce61c005780953c21fe88bb9a95382d8ef22904}
\end{center}
The file has $1{,}015{,}341$ records of $50$ items, ten for each of the five scales. Each item is rated from $1$ to $5$ and comes with its response time. The data remain at their source, and the replication archive contains the download command, the checksum and the cleaning script \texttt{scripts/prepare\_ipip.py}.

We keep a record when all $50$ items are answered, the record is the only one from its IP address, the test took between $100$ seconds and one hour, and the answers vary. This leaves $N=592{,}359$ persons. We treat response times outside $0.3$ to $60$ seconds as missing, i.e., $246{,}794$ of the $29.6$ million times ($0.8\%$). Persons with missing times remain in the sample, and $502{,}953$ persons have all $50$ times. A looser rule, which keeps all IP addresses and requires at least $45$ answered items, keeps $987{,}471$ persons. \Cref{subsec:sup-ipip-loose} reports the run on this sample.

\subsection{Model}
\label{subsec:sup-ipip-model}

We use the model of \Cref{sec:application}. We order the thresholds by writing $b_{j,1}=\tilde b_{j,1}$ and $b_{j,t}=b_{j,t-1}+\exp(\tilde b_{j,t})$, and we parameterize $\omega_j$ by $\log\omega_j$. The traits have unit variances, which fixes their scale. The acquiescence intercept has a free standard deviation, whereas the speed has a free standard deviation and free covariances with the traits. The model has $250$ item parameters ($a_j$ and $\tilde b_{j,1},\ldots,\tilde b_{j,4}$), $100$ time parameters ($\beta_j$, $\log\omega_j$) and $17$ covariance parameters ($10$ trait correlations, the two log standard deviations and $5$ trait--speed covariances), i.e., $d=367$ in total. We use a single speed, since the person means of the log times on the five scales have correlations between $0.76$ and $0.77$ for all pairs of scales. We allow for misspecification. Hence the target is the pseudo-true value, and the statistical variance is the sandwich form $V_S$.

\subsection{Implementation}
\label{subsec:sup-ipip-implementation}

\paragraph{Sampler.} The conditional sampler is the independence sampler \eqref{eq:sup-mc-independence-proposal}, restarted at the conditional mode of $z_i$, with $c=32$ transitions.

\paragraph{Pilot.} The pilot starts from moments of the data and runs a short preconditioned recursion on the first $20{,}000$ persons, with $3000$ iterations of $20$ persons each. It gives the starting value, the step scale and the preconditioner. The preconditioner is the inverse of the information estimated from $2000$ persons with $40$ draws each, with its eigenvalues floored. For the reported runs, we require a pilot acceptance rate of at least $0.3$ and at most $5\%$ of projected pilot updates. The steps are $\gamma_k=\gamma_0(k+k_0)^{-0.6}$ with $\gamma_0=0.267$ and $k_0=13{,}653$ in the preconditioned coordinates of Remark~\ref{rem:sup-preconditioner}.

\paragraph{Budgets.} All runs use $m_N=100$ persons per iteration and the same burn-in of $17{,}000$ iterations ($2.9$ passes over the data). We chose the burn-in after the pilot, so that the burn-in contraction $\lambda_{\min}\sum_{k\le17{,}000}\gamma_k$, computed with the pilot's estimate of the information, is at least $4.5$. Its value is $4.59$, and it lies between $5.57$ and $5.61$ in all runs when computed with the information at the estimate. The windows are $L_N=592$, $5924$ and $59{,}236$, i.e., $\kappa_N=0.1$, $1$ and $10$, and the runs make $2.97$, $3.87$ and $12.87$ passes in total, respectively. The identity-based plug-ins of Proposition~\ref{prop:sup-plugin} use $10{,}000$ persons evenly spaced over the file, with $60$ draws per person from the sampler with $64$ transitions. Note that this proposition covers exact draws. At $32$ transitions, the estimated standardized bias is already below $0.1$ (\Cref{tab:sup-ipip-shiftcurve}). Hence draws with $64$ transitions behave as exact draws at the scale of the standard errors. The estimate of the sampler bias, the sampler-bias curve and the corrections use two coupled pairs per person on all persons.

\subsection{Sampler diagnostics}
\label{subsec:sup-ipip-sampler}

The theory requires a sampler that is geometrically ergodic uniformly over persons (\Cref{prop:main-mcmc}), and the bias estimate requires coupled chains that meet quickly (\Cref{prop:main-bias-diagnostic}). We check both conditions for the independence sampler on all persons. At the estimate of the run at $10$ passes, we ran, for each person, a chain of $256$ transitions from the mode, $256$ draws from the proposal and two coupled chains. The median acceptance rate over persons is $0.34$. The rate lies between $0.26$ and $0.42$ for $98\%$ of the persons, and the smallest rate is $0.19$. The coupled chains meet after $1$, $5$ and $14$ transitions at the median, the $90\%$ quantile and the $99\%$ quantile, respectively, and after at most $46$ transitions, with mean $1.99$. The importance weights lead to the same conclusion. The largest of the $256$ importance weights of a person, divided by their mean, estimates the bound $\overline w$ of \Cref{lem:sup-imh-conditions} from below. Its median is $4.5$, and its maximum over persons is $7.87$. Hence the estimated bound $1-1/\overline w$ on the geometric rate of the independence sampler \citep{mengersentweedie1996} is at most $0.88$. This estimate is optimistic, since a maximum over $256$ draws understates $\overline w$. The median effective-sample-size fraction of the weights is $0.38$.

The validation set must be large at this sample size. With $1000$ persons and two coupled pairs each, one of the $2000$ pairs had not met after $32$ transitions at the estimate of the run at $10$ passes. This pair alone moves the estimated standardized bias by up to $2.09$, whereas the estimate on all persons is below $0.1$ in absolute value. Hence, as \Cref{prop:main-bias-diagnostic} requires, the validation set must grow with $\min(N,m_NL_N)$, and we use all persons.

\Cref{tab:sup-ipip-shiftcurve} gives the estimated standardized bias on all persons as a function of the number of transitions, from $c=1$ to $32$.

\subsection{Cost}
\label{subsec:sup-ipip-cost}

The bias correction already works with $16$ transitions (\Cref{sec:application}). We use $c=32$, since the transitions are a small part of the cost. On one thread, at the estimate of the run at $10$ passes and on $2000$ persons, a person-visit costs $0.71$, $0.76$ and $0.93$ milliseconds with one, $16$ and $64$ transitions, respectively. Most of this cost is the search for the conditional mode ($0.70$ milliseconds), and the transitions account for $14\%$ of a visit at $c=32$. Hence halving $c$ saves little in this application.

\subsection{Covariance parameters and runs with fewer transitions}
\label{subsec:sup-ipip-tables}

\Cref{tab:app-ipip-covariance} gives the covariance parameters of the run at ten passes. The conclusions on the covariance structure in \Cref{sec:application} rest on this table. \Cref{tab:sup-ipip-correction} compares runs at one pass with fewer transitions than the run of \Cref{sec:application} against a reference run with $64$ transitions. The shares of parameters reported in \Cref{sec:application} come from this table.

\begin{table}[t]
\centering
\small\setlength{\tabcolsep}{4pt}
\caption{Covariance parameters from the run at $10$ passes. Conventional and Total: standard errors without and with the computational error. Ratio: Total over Conventional. Std.\ bias: estimated standardized bias at $c=32$, from coupled chains on all persons. Traits: E extraversion, N neuroticism, A agreeableness, C conscientiousness, O openness. Speed enters the log response times with a negative sign, so a positive covariance means faster answers from persons high on the trait.}
\label{tab:app-ipip-covariance}
\begin{tabular}{lrrrrr}
\toprule
Parameter & Estimate & Conventional s.e. & Total s.e. & Ratio & Std.\ bias \\
\midrule
\multicolumn{6}{l}{\emph{Trait correlations}} \\
E, N & -0.2519 & 0.0016 & 0.0017 & 1.070 & -0.05 \\
E, A & 0.3678 & 0.0017 & 0.0019 & 1.076 & 0.05 \\
E, C & 0.0960 & 0.0017 & 0.0018 & 1.062 & 0.02 \\
E, O & 0.2191 & 0.0017 & 0.0018 & 1.070 & 0.02 \\
N, A & -0.0275 & 0.0019 & 0.0020 & 1.062 & -0.02 \\
N, C & -0.3078 & 0.0017 & 0.0018 & 1.072 & -0.05 \\
N, O & -0.1275 & 0.0018 & 0.0019 & 1.067 & -0.02 \\
A, C & 0.1404 & 0.0018 & 0.0019 & 1.064 & 0.04 \\
A, O & 0.1411 & 0.0018 & 0.0019 & 1.068 & 0.03 \\
C, O & 0.0570 & 0.0019 & 0.0020 & 1.066 & 0.02 \\
\midrule
\multicolumn{6}{l}{\emph{Covariances of the traits with speed}} \\
E & -0.0007 & 0.0005 & 0.0005 & 1.056 & 0.00 \\
N & 0.0249 & 0.0005 & 0.0005 & 1.058 & 0.00 \\
A & 0.0033 & 0.0005 & 0.0005 & 1.058 & 0.02 \\
C & -0.0105 & 0.0005 & 0.0005 & 1.060 & 0.00 \\
O & 0.0327 & 0.0005 & 0.0006 & 1.061 & 0.00 \\
\midrule
\multicolumn{6}{l}{\emph{Log standard deviations}} \\
Acquiescence & -1.1954 & 0.0025 & 0.0028 & 1.134 & -0.07 \\
Speed & -1.0974 & 0.0011 & 0.0012 & 1.052 & 0.00 \\
\bottomrule
\end{tabular}
\end{table}

\begin{table}[t]
\centering
\small\setlength{\tabcolsep}{4pt}
\caption{Runs at one pass over the data with $c$ transitions, against a reference run with $64$. $\max|\widehat\delta|$: largest estimated standardized bias over the $367$ parameters, in standard errors of these runs. U and C: percentage of parameters whose difference from the reference exceeds $1.96$ computational standard errors of the difference, before and after the correction. All: every parameter. Loadings, Trait corr.\ and Acq.\ s.d.: the three groups with the largest sampler bias.}
\label{tab:sup-ipip-correction}
\begin{tabular}{rrrrrrrrrr}
\toprule
 & & \multicolumn{2}{c}{All} & \multicolumn{2}{c}{Loadings} & \multicolumn{2}{c}{Trait corr.} & \multicolumn{2}{c}{Acq.\ s.d.} \\
\cmidrule(lr){3-4}\cmidrule(lr){5-6}\cmidrule(lr){7-8}\cmidrule(lr){9-10}
$c$ & $\max|\widehat\delta|$ & U & C & U & C & U & C & U & C \\
\midrule
12 & 10.04 & 24 & 6 & 100 & 16 & 90 & 30 & 100 & 0 \\
16 & 3.58 & 14 & 5 & 58 & 6 & 40 & 0 & 100 & 0 \\
20 & 1.24 & 4 & 4 & 2 & 2 & 0 & 10 & 0 & 0 \\
24 & 0.44 & 3 & 3 & 0 & 2 & 0 & 0 & 0 & 0 \\
\bottomrule
\end{tabular}
\end{table}

\subsection{A looser cleaning rule}
\label{subsec:sup-ipip-loose}

The looser rule of \Cref{subsec:sup-ipip-data} keeps $987{,}471$ persons, including all persons of the strict sample, and $0.33\%$ of the responses are missing. We run the estimator at one pass with the settings of the reported runs (\texttt{config/ipip\_robust\_loose.toml}). The run passes the pilot gate and has a burn-in contraction of $4.96$ ($4.81$ at the estimate), an inactive projection and an acceptance rate of $0.327$. The two samples differ and the standard errors are small. Hence the estimates move by $5.74$ total standard errors of the strict run at the median over the $367$ parameters, and by at most $22.44$. The conclusions of \Cref{sec:application} hold. Each trait correlation moves by at most $0.015$, and each interval for a covariance parameter keeps its conclusion about zero. Moreover, the median ratio of the total to the conventional standard error is $1.39$, against $1.35$ in the strict sample, and it lies between $1.35$ and $2.44$ across parameter groups, against $1.31$ to $2.29$.

\end{document}